\pdfoutput=1
\documentclass[acmsmall,11pt,screen,nonacm,natbib=false]{acmart}
\setcopyright{none}
\usepackage{amsmath,mathtools,array,booktabs,enumitem,bm}
\usepackage{microtype}
\microtypesetup{protrusion=false}
\usepackage{xurl,bookmark}
\hypersetup{pdftitle={Linear Quantum Memory for Low-Weight Pauli Estimation}}
\makeatletter
\patchcmd{\@mkabstract}
 {\phantomsection\addcontentsline{toc}{section}{\abstractname}}
 {}{}{\errmessage{Could not suppress the title-page contents entry}}
\renewcommand{\l@section}{\@tocline{1}{1pt}{1pc}{2pc}{\normalsize\sffamily\bfseries}}
\renewcommand{\l@subsection}{\@tocline{2}{0pt}{1pc}{3pc}{\normalsize}}
\renewcommand{\l@paragraph}[2]{}
\makeatother

\newtheorem{theorem}{Theorem}
\newtheorem{lemma}[theorem]{Lemma}
\newtheorem{proposition}[theorem]{Proposition}
\newtheorem{corollary}[theorem]{Corollary}
\theoremstyle{definition}

\newtheorem{remark}[theorem]{Remark}

\DeclareMathOperator{\Tr}{Tr}
\DeclareMathOperator{\rank}{rank}
\DeclareMathOperator{\supp}{supp}
\DeclareMathOperator{\Var}{Var}
\DeclareMathOperator{\wt}{wt}
\DeclareMathOperator{\Ad}{Ad}

\newcommand{\eps}{\varepsilon}
\newcommand{\E}{\mathbb{E}}
\newcommand{\cP}{\mathcal{P}}

\newcommand{\cH}{\mathcal{H}}
\newcommand{\cK}{\mathcal{K}}
\newcommand{\cD}{\mathcal{D}}

\newcommand{\ket}[1]{\lvert#1\rangle}
\newcommand{\bra}[1]{\langle#1\rvert}
\newcommand{\norm}[1]{\lVert#1\rVert}
\newcommand{\Rea}{\operatorname{Re}}
\newcommand{\binomnw}{\binom{n}{w}}
\newcommand{\Phiball}{\Phi_{\mathrm{ball}}}

\title[Linear Quantum Memory for Low-Weight Pauli Estimation]{Linear Quantum Memory for Low-Weight Pauli Estimation}
\author{Ye Tao}
\email{y.tao@cqu.edu.au}
\affiliation{%
  \institution{Central Queensland University}
  \city{Rockhampton}
  \country{Australia}}
\author{Hong Shen}
\email{h.shen@cqu.edu.au}
\affiliation{%
  \institution{Central Queensland University}
  \city{Rockhampton}
  \country{Australia}}

\date{}
\begin{abstract}
When we estimate all $M = 3^w\binomnw$ weight-$w$ Pauli expectations of an $n$-qubit state to additive error $\eps$, single-copy classical shadows require $\Theta(3^w \ln M / \eps^2)$ copies, whereas storing a full $n$-qubit copy enables Bell sampling and drops the cost to $O(\ln M / \eps^4)$. Between these two extremes, much less has been known about how many qubits of quantum memory are actually needed to gain a constant-factor or polynomial advantage when $w = O(\ln n)$. We first introduce \emph{partial Bell sampling}, a two-copy reset protocol with $k$ memory qubits that stores a random $k$-qubit subset from one copy, Bell-measures it against the next copy, and measures the remaining qubits of both copies in the same random local basis. Matching these local bases is the decisive step: it yields copy complexity $O\bigl(3^w \ln M / (G(k)\eps^4)\bigr)$ with $G(k) \approx (1 + 2k/n)^w$, unlocking constant-factor savings at $k = \Theta\bigl(\frac{n}{w}\ln\frac{1}{\eps}\bigr)$ and polynomial savings at linear memory $k = \Theta(n)$. In the two-copy reset model, we prove a \emph{noisy Hausdorff--Young inequality} for Pauli expansions, $\E_\Sigma \lvert\langle T, \Sigma T \Sigma\rangle_n\rvert^2 \le \norm{T}_{p(q)}^4$, which delivers a matching lower bound $\Omega\bigl(3^w \min\{\eps^{-2}, \eps^{-4}G(k)^{-1}\}\bigr)$ and settles two-copy reset complexity up to $\ln M$. For indefinitely persistent quantum memory with arbitrary adaptive instruments and unlimited classical storage, prior resolvent methods hit a hard per-access Gram wall at $2^k \approx \binomnw$. We bypass this wall by combining an undamped midpoint backward potential with a purified Schatten-$L_1$ transfer bound and a sharp quantum spectral-ball profile bound. For $w = \Theta(\ln n)$ and every fixed or polynomially small $\eps$, any sublinear persistent memory $k = o(n)$ still requires at least $3^w n^{-o(1)}/\eps^2$ copies, showing that polynomial savings require linear quantum memory $k = \Theta(n)$. We also obtain explicit constant-factor lower bounds up to $k \asymp (n\ln w)/w^2$ and show via Hamming-ball memory states that this scale marks the exact geometric limit of single-step linear-profile bounds.
\end{abstract}

\begin{document}
\raggedbottom
\hypersetup{pageanchor=false}
\maketitle
\thispagestyle{empty}
\clearpage
\hypersetup{pageanchor=true}
\pagenumbering{roman}
\setcounter{tocdepth}{2}
\pdfbookmark[1]{Contents}{contents}
\begingroup
\hypersetup{linkcolor=black}
\renewcommand{\addcontentsline}[3]{}
\tableofcontents
\endgroup
\clearpage
\pagenumbering{arabic}

\section{Introduction}
\label{sec:intro}

Quantum memory is an expensive commodity. Storing a quantum state coherently across successive experimental rounds lets a learner perform entangled multi-copy measurements, which can drastically cut the number of copies needed to learn properties of an unknown state~\cite{huang2021bounds,cchl2021,huang2022experiments}. In practice, however, an experimental platform or an adversary in a bounded-storage protocol~\cite{dfss2008,kww2012} rarely holds many full copies of an $n$-qubit system at once. A concrete design problem therefore arises across device benchmarking~\cite{eisert2020} and quantum learning theory: given a memory of $k < n$ qubits, we want to know where quantum storage first begins to beat single-copy measurements, and where it begins to yield a polynomial reduction in sample complexity.

The family of all $M = 3^w\binomnw$ Pauli observables of weight $w$ on $n$ qubits provides a clean laboratory for studying this transition. At the two endpoints, the picture is settled. With no quantum memory ($k = 0$), classical shadows estimate every weight-$w$ expectation $\mu_P = \Tr(P\rho)$ to additive error $\eps$ using $O(3^w \ln M / \eps^2)$ copies~\cite{hkp2020,elben2023}. With a full copy of memory ($k = n$), Bell sampling on pairs of copies extracts all magnitudes $\lvert\mu_P\rvert$ in $O(\ln M / \eps^4)$ copies~\cite{huang2021bounds,cchl2021,king2025}, and a single-copy post-stage recovers the signs~\cite{cgy2024}. For the set of \emph{all} $4^n$ Pauli strings, Chen, Gong, and Ye~\cite{cgy2024} showed that memory helps only near full capacity, $k = n - O(\ln n)$. Low-weight strings behave differently: because each string touches only $w \ll n$ qubits, even a partial memory can capture a non-trivial fraction of its support.

On the lower-bound side, persistent quantum memory—where a $k$-qubit register stays coherent for the entire adaptive experiment—has proved stubborn once $k$ grows beyond polylogarithmic size. In earlier work~\cite{structural}, we introduced a backward-resolvent method that charges each arriving copy by a rank-$K$ observable profile $\zeta(K)$ (with $K = 2^k$) plus a per-access ``Gram'' correction $(2K - 2)/M$. For logarithmic weight $w = \Theta(\ln n)$, that bound gives $\Omega(3^w/\eps^2)$ up to $k \lesssim w\log_2 n$ qubits; past that point, the Gram term overtakes $3^{-w}$ and the bound collapses. A companion forward relative-entropy method (\emph{Quantum Memory Fano}~\cite{qmfano}) captured the full $\Theta(3^w\ln M/\eps^2)$ rate, including the $\ln M$ factor, for polynomial memory dimensions $k = O(\ln n)$. Between $k = \Theta(\ln^2 n)$ and $k = \Theta(n)$—a vast region where the memory dimension $K = 2^k$ dwarfs $M$—it remained open whether indefinite coherence could unlock a polynomial copy saving well below linear memory.

\paragraph{How the upper bound guides the threshold.}
To locate the transition, it helps to start by trying to build the simplest protocol using $k < n$ qubits of memory. A naive idea is to store a random $k$-subset of qubits from copy~A, Bell-measure those $k$ qubits against copy~B, and measure the remaining $n - k$ qubits of each copy in independent random Pauli bases. That approach disappoints: a weight-$w$ string benefits only when most of its support lands inside the stored subset, delaying even a constant-factor gain until $k = \Theta(n)$.

A small change transforms the scaling. Instead of choosing independent bases on the unstored $n - k$ qubits, we measure the unstored qubits of \emph{both} copy~A and copy~B in the \emph{same} random local Pauli basis. Every weight-$w$ string having $J$ sites inside the stored subset now matches on its remaining $w - J$ sites with probability $3^{-(w - J)}$ rather than $3^{-w}$, because matching one copy automatically matches the other. Averaging over the random subset gives an effective speedup $G(k) \approx (1 + 2k/n)^w$, reducing the copy cost of this \emph{partial Bell sampling} protocol $\Pi_k$ (Theorem~\ref{thm:upper}) to
\begin{equation}
 N \;=\; O\!\left(\frac{3^w \ln M}{G(k)\,\eps^4}\right).
\end{equation}
This single formula exposes two distinct thresholds for $w = \Theta(\ln n)$ (Corollary~\ref{cor:regimes}). Constant-factor savings over classical shadows begin as soon as $\eps^2 G(k) \gg 1$, which occurs at $k = \Theta\bigl(\frac{n}{w}\ln\frac{1}{\eps}\bigr)$. By contrast, a polynomial saving over $3^w$ requires linear memory $k = \Theta(n)$; for example, storing half the system ($k = n/2$) drops the exponent from $\log_2 3 \approx 1.585$ to $\log_2(3/2) \approx 0.585$.

\paragraph{Settling the two-copy reset model via a noisy Hausdorff--Young inequality.}
Because partial Bell sampling clears its memory after every pair of copies, a natural first test is whether any adaptive protocol in the \emph{two-copy reset model} can do better. Adapting our backward-potential framework to classical-only memory between pairs yields a self-contained lower bound governed by the \emph{squared} rank-$2^k$ profile $\zeta_{\mathrm{sq}}(2^k)$ (Proposition~\ref{prop:reset}). Evaluating $\zeta_{\mathrm{sq}}(2^k)$ turns out to require bounding the second moment $\E\lvert\langle T, \Sigma T\Sigma\rangle_n\rvert^2$ under i.i.d.\ Pauli noise $\nu_q^{\otimes n}$. Standard qubit hypercontractivity~\cite{montanaro2010,king2014} controls only the first moment, while composing it with the Pauli Hausdorff--Young inequality loses factors exponential in $n$.

We resolve this directly by proving a new \emph{noisy Hausdorff--Young (NHY)} inequality (Theorem~\ref{thm:nhy}): for every $n$-qubit operator $T$ and every noise rate $q \in [0, 1]$,
\begin{equation}
 \E_{\Sigma \sim \nu_q^{\otimes n}}\bigl\lvert\langle T, \Sigma T\Sigma\rangle_n\bigr\rvert^2
 \;\le\; \norm{T}_{p(q)}^4,
\end{equation}
where $p(q) = 4/\bigl(2 - \log_2(1 - q/2)\bigr) \in [4/3, 2]$. The proof is elementary: a sharp one-bit two-point inequality lifts to all $n$ qubits via polar Cauchy--Schwarz and King's $2\times 2$ block norm compression~\cite{king2003}, interpolating with constant~$1$ between Parseval's identity ($q = 0$) and the noncommutative Hausdorff--Young inequality ($q = 1$)~\cite{werner1984,fulsche2025}. Passing from Pauli noise to weight-$w$ strings via a moment-generating function bounds $\zeta_{\mathrm{sq}}(2^k) \le (1 + o(1))G(k)/3^w$ (Corollary~\ref{cor:c2-proved}), settling the two-copy reset copy complexity up to $\ln M$ across the entire memory range (Theorem~\ref{thm:reset-settled}):
\begin{equation}
 N^*_{\mathrm{reset}}(k) \;=\; \widetilde{\Theta}\!\left(3^w \min\!\left\{\frac{1}{\eps^2},\;\frac{1}{\eps^4 G(k)}\right\}\right).
\end{equation}

\paragraph{Breaking the Gram barrier for indefinitely persistent memory.}
Moving from two-copy resets to \emph{indefinitely persistent} memory is far more delicate. As we prove analytically in Proposition~\ref{prop:gram-tight}, weak coherent coupling between a pure memory and $K - 1$ Pauli strings genuinely saturates half of the per-access Gram charge $(2K - 2)/M$ in the backward-resolvent bound of~\cite{structural}. Any analysis that inverts the storage loss operator on the native memory subspace therefore gets stuck at $K \sim \binomnw$.

The idea that breaks this impasse is simple in hindsight: we keep the backward-potential structure of~\cite{structural}, but change two steps. First, we write the one-step increment using the \emph{midpoint} between the null pullback and the true pullback; this absorbs the quadratic signal term automatically, eliminating both pre-step damping and any blowup as $\theta \to 1$. Second, when we split the child observable into a fresh piece and a memory-transfer piece, we bound the transfer pairing \emph{before} completing the square—never inverting a resolvent. Rewriting that pairing through the canonical purification turns it into a Schatten-$L_1$ Pauli coefficient of a tripartite state. Weighting by the reference marginal and applying Ball--Carlen--Lieb uniform convexity~\cite{bcl1994} replaces the exploding $(K - 1)/M$ Gram charge by a hypercontractive transfer coefficient $\alpha_* \le (34\max(k, w)/n)^{w/2}$ that decays superpolynomially in $n$ across all $k = o(n)$ (Theorem~\ref{thm:weak-c3}):
\begin{equation}
 s \;\le\; \theta\sqrt{\frac{c_s N \zeta}{3^w}} + \frac{N\theta\alpha_*}{2\cdot 3^w},
 \qquad c_s \le 1.
\end{equation}

To turn this bound into an explicit memory threshold all the way up to $k = o(n)$, we need a sharp ceiling on the rank-$K^2$ Pauli-KMS profile $\zeta = Z_{K^2}/\beta$ without the $\sqrt{w}$ losses of crude moment bounds. We prove a \emph{quantum spectral-ball inequality} (SPEC-BALL, Theorem~\ref{thm:spec-ball}) by combining Maclaurin Krawtchouk domination with King's depolarizing $p \to 2$ multiplicativity~\cite{king2014} and exact Legendre duality, obtaining
\begin{equation}
 \zeta \;\le\; \exp\!\left(\frac{6w^2}{n - w}\right)\Phiball\!\left(\min\!\left\{\frac{2k}{n},\,1\right\}\right) + 2,
\end{equation}
where $\Phiball(x) = \bigl(1 + 4\sqrt{p(x)(1 - p(x))}\bigr)^w$ and $p(x) = h_2^{-1}(x)$.

Putting Theorems~\ref{thm:weak-c3} and~\ref{thm:spec-ball} together settles the polynomial-saving threshold for persistent quantum memory (Corollary~\ref{cor:linear-memory}). For $w = \Theta(\ln n)$ and every fixed or polynomially small $\eps$, any sublinear persistent memory $k = o(n)$ requires at least $3^w n^{-o(1)}/\eps^2$ copies: \emph{polynomial copy savings require linear quantum memory $k = \Theta(n)$}. Below $k \asymp (n\ln w)/w^2$ qubits (with $n \ge 100w^2$ and $\eps \ge \alpha_*/6$), we obtain the explicit constant-factor lower bound $N^* \ge 3^w/(246\,\eps^2)$, and for any fixed constant weight $w \ge 1$, sublinear memory $k = o(n)$ still requires $\Omega(3^w/\eps^2)$ copies at fixed accuracy $\eps$. Finally, constructing Hamming-ball and truncated-product memory states (Proposition~\ref{prop:ball}) shows that $3^w\zeta(2^k)$ matches $\Phiball(k/n)$ exponentially and doubles already at $k \asymp (n\ln w)/w^2$, pinpointing the exact geometric boundary of single-step linear-profile bounds.

\paragraph{Organization.}
Section~\ref{sec:results} specifies the models (Fig.~\ref{fig:models}), notation, complexity overview (Table~\ref{tab:summary} and Fig.~\ref{fig:overview}), formal theorem statements, explicit finite-size curves (Fig.~\ref{fig:tradeoff}), and external dependencies. Section~\ref{sec:upper} analyzes partial Bell sampling. Section~\ref{sec:reset} proves the two-copy reset lower bound and the noisy Hausdorff--Young inequality. Section~\ref{sec:persistent} proves Theorems~\ref{thm:weak-c3} and~\ref{thm:spec-ball} and Corollary~\ref{cor:linear-memory}. Section~\ref{sec:barriers} establishes Gram-barrier saturation and the Hamming-ball sharpness of $\Phiball$. Section~\ref{sec:discussion} discusses related work, operational implications, and open problems. Appendix~\ref{app:numerics} summarizes our numerical verification suite.

\section{Models and main results}
\label{sec:results}

\subsection{Problem setting and memory models}
\label{subsec:models}

Let $n \ge 1$ and $1 \le w \le n$ be integers, and write $D := 2^n$. Denote by $\cP_{n,w}$ the set of all $n$-qubit Pauli strings in $\{I, X, Y, Z\}^{\otimes n}$ of exact weight $w$ (having $w$ non-identity tensor factors). Writing
\begin{equation}
 \beta := \binomnw, \qquad M := \lvert\cP_{n,w}\rvert = 3^w\beta,
 \label{eq:params}
\end{equation}
every $P \in \cP_{n,w}$ is a traceless Hermitian reflection ($P^2 = I_D$, $\Tr P = 0$) satisfying the trace-orthogonality relation $\Tr(PQ)/D = \mathbf{1}_{P=Q}$. Given independent copies of an unknown $n$-qubit density matrix $\rho$, write $\mu_P := \Tr(P\rho)$. The \emph{simultaneous estimation task} at accuracy $\eps \in (0, 1/2)$ and failure probability $\delta \in (0, 1/2)$ requires outputting classical estimates $\{\hat\mu_P\}_{P \in \cP_{n,w}}$ such that
\begin{equation}
 \Pr_\rho\!\left\{\max_{P \in \cP_{n,w}} \lvert\hat\mu_P - \mu_P\rvert \le \eps\right\} \ge 1 - \delta
 \qquad \text{for every density matrix } \rho.
 \label{eq:est-goal}
\end{equation}
Taking $\delta = 1/3$ as the standard benchmark, we write $N^*(n,w,k,\eps)$ and $N^*_{\mathrm{reset}}(n,w,k,\eps)$ for the minimax worst-case copy counts in the persistent and two-copy reset models below.

Lower bounds proceed through the standard \emph{composite hypothesis-testing task} at signal bias $\theta \in (0, 1]$. Under the null hypothesis, all $N$ arriving copies are the maximally mixed state $\tau := I_D/D$. Under the alternative, a string $G \in \cP_{n,w}$ and a sign $z \in \{-1, +1\}$ are drawn uniformly at random \emph{once} for the whole run, and all $N$ copies are $\rho_{G,z} := (I_D + z\theta G)/D$. A protocol outputs one common binary decision bit $T \in \{0, 1\}$, attaining \emph{distinguishing advantage}
\begin{equation}
 s := \frac{1}{2M}\sum_{G \in \cP_{n,w}}\sum_{z = \pm 1} \Pr_{\rho_{G,z}}(T = 1) - \Pr_\tau(T = 1) \in [0, 1]
 \label{eq:advantage}
\end{equation}
(after relabeling $T$ if necessary). Any estimator satisfying~\eqref{eq:est-goal} with $\delta = 1/3$ achieves advantage $s \ge 1/3$ at every bias $\theta \in (2\eps, 1]$. Indeed, outputting $T = 1$ whenever some estimate satisfies $\lvert\hat\mu_P\rvert > \eps$ triggers with probability at most $1/3$ under $\tau$ (where all expectations vanish), and with probability at least $2/3$ under $\rho_{G,z}$ (where $\lvert\mu_G\rvert = \theta > 2\eps$).

\begin{figure*}[t]
\centering
\includegraphics[width=\textwidth]{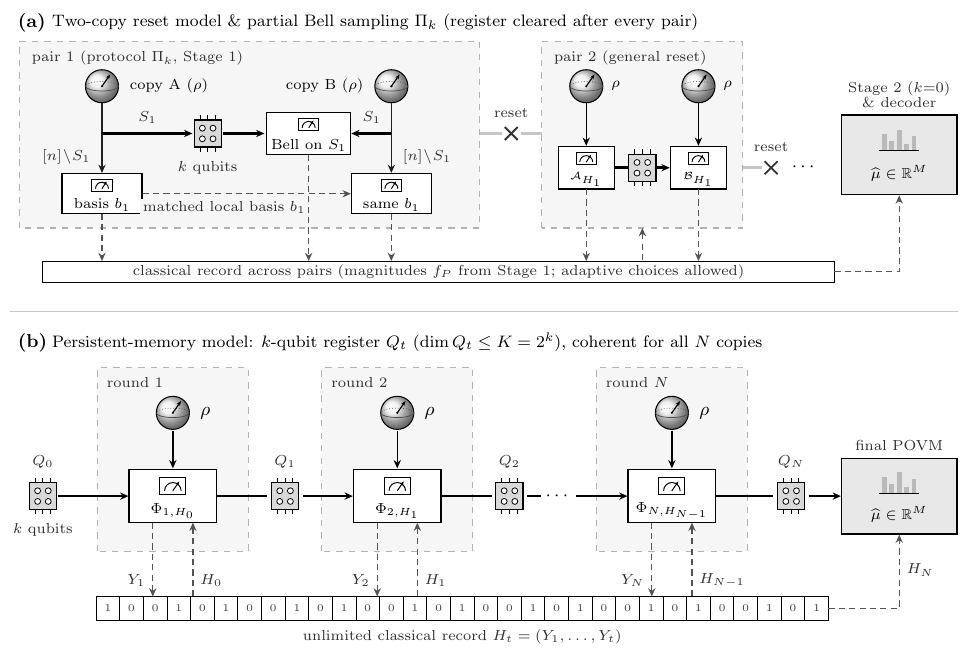}
\caption{The two sequential quantum-memory models and our upper-bound protocol. \textbf{(a)}~Two-copy reset model and partial Bell sampling $\Pi_k$ (Theorem~\ref{thm:upper}): in each pair, $\Pi_k$ stores a random $k$-subset $S_t$ of copy~A in the quantum register (chip icon) for transverse Bell measurement against copy~B, while measuring the unstored $n - k$ qubits of both copies in the \emph{same} random local Pauli basis $b_t$; the quantum register resets ($\times$) between pairs, while arbitrary classical adaptivity is allowed across pairs and Stage~2 recovers signs with zero memory. \textbf{(b)}~Persistent-memory model: an unbroken $k$-qubit register $Q_t$ ($\dim Q_t \le K = 2^k$, thick line) remains coherent across all $N$ adaptive rounds $\Phi_{t,H_{t-1}}$, steered by an unlimited classical record $H_t$ (dashed lines).}
\Description{Two-panel grayscale schematic diagram. Panel (a) shows the two-copy reset model and partial Bell sampling: copy A splits into k stored qubits sent through a memory chip to a Bell measurement against copy B, and n minus k unstored qubits measured in the same local Pauli basis b1 on both copies, followed by a quantum reset between pairs and a memoryless Stage 2 decoder. Panel (b) shows the persistent-memory model with an unbroken quantum register Q0 through QN passing through rounds 1, 2, up to N with fresh copies of rho, adaptive classical tape H_t, and final POVM decoder.}
\label{fig:models}
\end{figure*}

We consider two sequential access models parameterized by $k \ge 0$ qubits of quantum memory (Hilbert space dimension $K := 2^k$), illustrated in Fig.~\ref{fig:models}:
\begin{enumerate}[leftmargin=1.4em]
\item \textbf{Persistent-memory model} (Fig.~\ref{fig:models}(b)). Before the first arrival, the learner prepares a register $Q_0$ of dimension at most $K$ in a fixed state independent of $\rho$, with empty classical record $H_0$. In round $t \in \{1, \dots, N\}$, given the complete classical record $H_{t-1} = h$, a fresh copy of $\rho$ arrives and the learner applies an arbitrary quantum instrument $\Phi_{t,h} : \mathcal{L}(Q_{t-1} \otimes \mathbb{C}^D) \to \mathcal{L}(Y_t \otimes Q_t)$, producing a classical outcome $Y_t$ (appended to $H_t = (H_{t-1}, Y_t)$) and an updated register $Q_t$ of dimension at most $K$. After $N$ rounds, a final POVM on $Q_N$ conditioned on $H_N$ yields the output. Classical memory, classical computation, outcome alphabets, and coherence lifetime are all unrestricted.
\item \textbf{Two-copy reset model}~\cite{cgy2024} (Fig.~\ref{fig:models}(a)). The same sequential model with the restriction that the $k$-qubit register is cleared after every second copy. Equivalently, the learner executes $T = \lfloor N/2 \rfloor$ adaptive rounds on pairs $\rho \otimes \rho$, each using a two-copy POVM implementable via a $k$-qubit wire from the first copy to the second, plus an optional unpaired single-copy measurement if $N$ is odd.
\end{enumerate}
Since every two-copy reset protocol is a persistent-memory protocol, upper bounds carry over from the reset model to the persistent model, and lower bounds carry over in reverse.

\subsection{Profiles and geometric quantities}
\label{subsec:profiles}

Three deterministic quantities of $\cP_{n,w}$ organize all upper and lower bounds in this paper. First, for $0 \le k \le n$, define the \emph{partial-Bell gain function}
\begin{equation}
 G(k) := G_{n,w}(k) := \sum_{b=0}^w \binom{w}{b} 2^b \frac{(k)_b}{(n)_b}
 = \E_S\!\bigl[3^{\lvert\supp(P)\cap S\rvert}\bigr],
 \label{eq:G}
\end{equation}
where $S$ is a uniformly random $k$-subset of $[n]$, $P \in \cP_{n,w}$ is arbitrary, and $(x)_b := x(x-1)\cdots(x-b+1)$ is the falling factorial ($(x)_0 := 1$). Lemma~\ref{lem:G} verifies $G(0) = 1$, $G(n) = 3^w$, and $G(k) \approx (1 + 2k/n)^w$ for $w^2 = o(n)$.

Second, following~\cite{structural}, define for integer $1 \le L \le D$ the \emph{linear} and \emph{squared} rank-$L$ Pauli-KMS profiles
\begin{align}
 \zeta(L) &:= \sup_{\substack{T \succeq 0,\; \Tr(T^2) = 1 \\ \rank(T) \le L}}
 \frac{1}{M}\sum_{P \in \cP_{n,w}} \Tr(TPTP),
 \label{eq:def-zeta}\\
 \zeta_{\mathrm{sq}}(L) &:= \sup_{\substack{T \succeq 0,\; \Tr(T^2) = 1 \\ \rank(T) \le L}}
 \frac{1}{M}\sum_{P \in \cP_{n,w}} \bigl[\Tr(TPTP)\bigr]^2.
 \label{eq:def-zeta-sq}
\end{align}
Writing $T = \sigma^{1/2}$ for an $n$-qubit density matrix $\sigma$ of rank at most $L$ gives the equivalent KMS-sum normalization
\begin{equation}
 Z_L := M\,\zeta(L) = \sup_{\substack{\sigma \succeq 0,\; \Tr(\sigma) = 1 \\ \rank(\sigma) \le L}}
 \sum_{P \in \cP_{n,w}} \Tr\bigl(\sigma^{1/2} P \sigma^{1/2} P\bigr),
 \qquad
 \zeta := \frac{Z_{K^2}}{\beta} = 3^w \zeta(K^2) \ge 1.
 \label{eq:def-ZL}
\end{equation}
For $L \ge D$ the rank cap is vacuous, so $\zeta(L) = \zeta_{\mathrm{sq}}(L) = 1$.

Third, let $h_2(p) := -p\log_2 p - (1-p)\log_2(1-p)$ be the binary entropy in bits ($p \in [0, 1]$, $0\log_2 0 := 0$), let $p(x) := h_2^{-1}(x) \in [0, 1/2]$ be its inverse on $x \in [0, 1]$, and define the \emph{spectral-ball profile function}
\begin{equation}
 u(x) := 1 + 4\sqrt{p(x)\bigl(1 - p(x)\bigr)},
 \qquad
 \Phiball(x) := u(x)^w,
 \qquad x \in [0, 1].
 \label{eq:def-phiball}
\end{equation}
Note that $\Phiball(0) = 1$, $\Phiball(1) = 3^w$, and for small $x \to 0$ we have $p(x) \sim x/\log_2(1/x)$, so $\Phiball(x)$ stays bounded up to $x \asymp (\ln w)/w^2$ and satisfies $\Phiball(x) = n^{o(1)}$ whenever $w = O(\ln n)$ and $x = o(1)$.

\subsection{Main theorems}
\label{subsec:main-theorems}

\begin{figure*}[t]
\centering
\includegraphics[width=\textwidth]{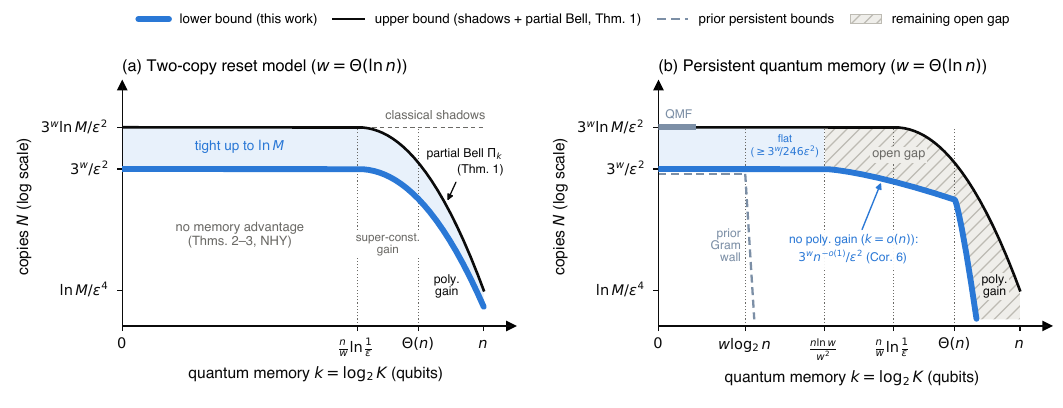}
\caption{Schematic overview of copy complexity versus quantum memory $k = \log_2 K$ for weight-$w$ Pauli estimation at logarithmic weight $w = \Theta(\ln n)$ and fixed accuracy $\eps$ (vertical levels are ordered, not to scale). \textbf{(a)}~Two-copy reset model: the upper bound (solid black) combines classical shadows~\cite{hkp2020} with partial Bell sampling $\Pi_k$ (Theorem~\ref{thm:upper}), while our noisy Hausdorff--Young lower bound (thick blue, Theorems~\ref{thm:nhy} and~\ref{thm:reset-settled}) tracks it across all $0 \le k \le n$ up to the $\ln M$ ribbon, pinning down the onset of memory advantage at $k = \Theta\bigl(\frac{n}{w}\ln\frac{1}{\eps}\bigr)$ and polynomial savings at $k = \Theta(n)$. \textbf{(b)}~Indefinitely persistent memory: prior bounds gave the tight $\Theta(3^w\ln M/\eps^2)$ rate for $k = O(\ln n)$ (QMF~\cite{qmfano}) and hit the Gram wall at $k \approx w\log_2 n$~\cite{structural} (dashed gray). Theorems~\ref{thm:weak-c3} and~\ref{thm:spec-ball} (thick blue) break the Gram wall, staying flat at $\ge 3^w/(246\,\eps^2)$ through $k \asymp (n\ln w)/w^2$ and remaining at $3^w n^{-o(1)}/\eps^2$ across all sublinear memory $k = o(n)$ (Corollary~\ref{cor:linear-memory}), proving that polynomial savings require linear memory $k = \Theta(n)$; the hatched region marks the remaining open gap.}
\Description{Two-panel schematic plot of log copies N versus quantum memory k from 0 to n for logarithmic weight w = Theta(ln n). Panel (a) shows the two-copy reset model settled up to ln M across all k, with onset at (n/w)ln(1/epsilon) and polynomial gain at Theta(n). Panel (b) shows persistent quantum memory, extending past the prior Gram wall at w log2 n to stay flat through (n ln w)/w^2 and subpolynomially close to 3^w/epsilon^2 for all k = o(n), with a hatched open gap above the blue curve past (n ln w)/w^2.}
\label{fig:overview}
\end{figure*}

\begin{figure*}[t]
\centering
\includegraphics[width=0.92\textwidth]{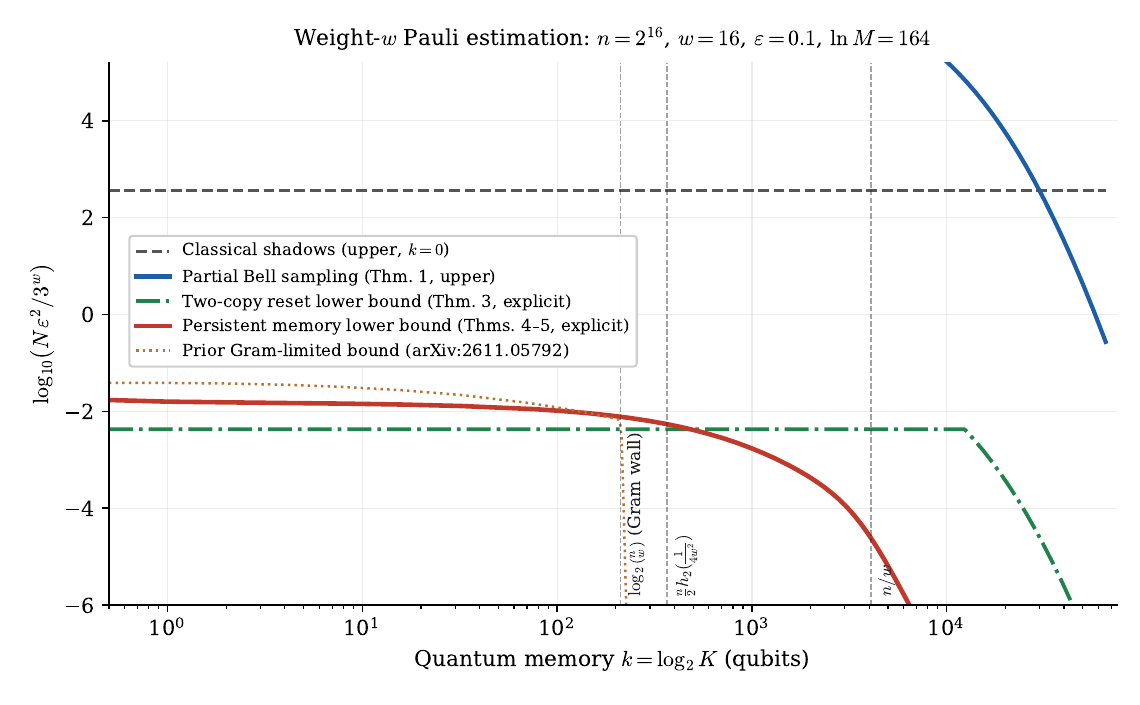}
\caption{Explicit copy-complexity bounds versus quantum memory $k = \log_2 K$ (qubits), normalized by the memoryless single-event scale $3^w/\eps^2$, for $n = 2^{16}$, $w = 16$, and $\eps = 0.1$ ($\ln M \approx 164$; note $n = 65536 \ge 100w^2 = 25600$, and $k = 0$ is plotted at $0.5$ on the logarithmic axis). Every curve is computed directly from the exact explicit formulas proved in this manuscript (with the prior Gram-limited curve from~\cite{structural} shown for comparison): classical shadows (dashed gray), partial Bell sampling (solid blue, Theorem~\ref{thm:upper}), the self-contained two-copy reset lower bound (dash-dotted green, Theorem~\ref{thm:reset-settled} eq.~\eqref{eq:reset-explicit}), our unconditional persistent-memory lower bound (solid red, Theorems~\ref{thm:weak-c3} and~\ref{thm:spec-ball} via Corollary~\ref{cor:linear-memory} eq.~\eqref{eq:est-explicit}), and the prior Gram-limited bound of~\cite{structural} (dotted brown). At small $k$, the two-copy reset display~\eqref{eq:reset-explicit} lies below the persistent curve by a factor of about $4$ solely because of the clean $\min$ split in~\eqref{eq:reset-explicit}; past the Gram wall $\log_2\binomnw \approx 212$, the persistent lower bound stays flat through $\frac{n}{2}h_2(1/(4w^2)) \approx 366$ qubits and remains subpolynomially close to $3^w/\eps^2$ throughout $k = o(n)$, while the two-copy reset lower bound tracks partial Bell sampling all the way to $k \sim n/w$.}
\Description{Log-log plot of normalized copy complexity log10(N epsilon squared divided by 3 to the w) versus quantum memory k in qubits from 0 to 65536 for n=65536, w=16, epsilon=0.1. Five curves compare classical shadows, partial Bell sampling, the two-copy reset lower bound, the new persistent-memory lower bound extending far beyond the Gram wall at 212 qubits, and the prior Gram-limited bound dropping steeply at 212 qubits.}
\label{fig:tradeoff}
\end{figure*}

Table~\ref{tab:summary} and Fig.~\ref{fig:overview} summarize the asymptotic copy-complexity regimes across memory scales for $w = \Theta(\ln n)$, while Fig.~\ref{fig:tradeoff} plots the exact non-asymptotic bounds at $n = 2^{16}$, $w = 16$, and $\eps = 0.1$. We now state the five main theorems and their operational corollary.

\begin{table*}[t]
\caption{Copy complexity of estimating all $M = 3^w\binomnw$ weight-$w$ Pauli expectations to additive error $\eps$ with $k$ qubits of quantum memory ($K = 2^k$), emphasizing the logarithmic-weight regime $w = \Theta(\ln n)$ at fixed or polynomially small $\eps$. Here $G(k) \approx (1+2k/n)^w$ and $\Phiball(x) = \bigl(1 + 4\sqrt{p(x)(1-p(x))}\bigr)^w$ with $p(x) = h_2^{-1}(x)$.}
\label{tab:summary}
\centering\scriptsize
\renewcommand{\arraystretch}{1.35}
\begin{tabular*}{\textwidth}{@{\extracolsep{\fill}}llll@{}}
\toprule
Model & Memory $k$ (qubits) & Copy complexity $N^*$ & Source \\
\midrule
Memoryless & $k = 0$ & $\Theta(3^w \ln M / \eps^2)$ & Shadows~\cite{hkp2020} \\
2-copy reset (UB) & $0 \le k \le n$ & $O\bigl(3^w \ln M \min\{\eps^{-2},\eps^{-4}G(k)^{-1}\}\bigr)$ & Thm.~\ref{thm:upper}, Cor.~\ref{cor:regimes} \\
2-copy reset (LB) & $0 \le k \le n$ & $\Omega\bigl(3^w \min\{\eps^{-2},\eps^{-4}G(k)^{-1}\}\bigr)$ & Thms.~\ref{thm:nhy},~\ref{thm:reset-settled} \\
Persistent~\cite{qmfano} & $k = O(\ln n)$ & $\Theta(3^w \ln M / \eps^2)$ & Q.\ Memory Fano~\cite{qmfano} \\
Persistent~\cite{structural} & $k \le \log_2\binomnw$ & $\Omega(3^w / \eps^2)$ (Gram wall) & Structural~\cite{structural} \\
Persistent (ours) & $k \le \frac{n}{2}h_2(\frac{1}{4w^2}) \asymp \frac{n\ln w}{w^2}$ & $\ge 3^w/(246\,\eps^2)$ ($n \ge 100w^2$, $\eps \ge \alpha_*/6$) & Thms.~\ref{thm:weak-c3},~\ref{thm:spec-ball}, Cor.~\ref{cor:linear-memory} \\
Persistent (ours) & $k = o(n)$ & $\ge 3^w n^{-o(1)}/\eps^2$ (no poly.\ gain) & Cor.~\ref{cor:linear-memory}(a) \\
Persistent (ours) & $k = \lfloor\beta_0 n\rfloor$ ($\beta_0 \in (0,1]$) & $O\bigl(3^w \ln M / [(1+2\beta_0)^w\eps^4]\bigr)$ & Cor.~\ref{cor:regimes}(2) \\
\bottomrule
\end{tabular*}
\end{table*}

\begin{theorem}[Upper bound: partial Bell sampling]
\label{thm:upper}
For all integers $n \ge 1$, $1 \le w \le n$, $0 \le k \le n$, and all $\eps \in (0, 1]$, $\delta \in (0, 1)$, the two-copy reset protocol $\Pi_k$ of Section~\ref{sec:upper} uses $k$ qubits of quantum memory—each stored state persisting for a single round—and at most
\begin{equation}
 N \;\le\; 702\,\frac{3^w}{G(k)}\frac{\ln(4M/\delta)}{\eps^4} + 3
 \label{eq:upper-bound}
\end{equation}
copies to estimate all $\mu_P$ ($P \in \cP_{n,w}$) simultaneously to additive error $\eps$ with probability at least $1 - \delta$. Stage~1 (estimating all magnitudes $\lvert\mu_P\rvert$) is non-adaptive and uses only single-qubit Pauli measurements and $k$ two-qubit Bell measurements; Stage~2 (recovering signs) uses single-copy measurements without quantum memory.
\end{theorem}

On $n$ qubits, define the normalized trace inner product $\langle A, B\rangle_n := 2^{-n}\Tr(A^\dagger B)$, the normalized Schatten $p$-norm $\norm{T}_p := (2^{-n}\Tr\lvert T\rvert^p)^{1/p}$, and the i.i.d.\ Pauli noise distribution $\nu_q^{\otimes n}$ ($q \in [0, 1]$), where each qubit independently receives $I$ with probability $1 - 3q/4$ and each of $X, Y, Z$ with probability $q/4$.

\begin{theorem}[Noisy Hausdorff--Young inequality]
\label{thm:nhy}
For every $n \ge 1$, every linear operator $T$ on $(\mathbb{C}^2)^{\otimes n}$, and every $q \in [0, 1]$,
\begin{equation}
 \begin{gathered}
 \E_{\Sigma \sim \nu_q^{\otimes n}}\bigl\lvert\langle T, \Sigma T\Sigma\rangle_n\bigr\rvert^2
 \;\le\; \norm{T}_{p(q)}^4, \\
 \vartheta(q) := -\log_2\!\left(1 - \frac{q}{2}\right) \in [0, 1],
 \qquad
 p(q) := \frac{4}{2 + \vartheta(q)} \in \left[\frac{4}{3}, 2\right].
 \end{gathered}
 \label{eq:nhy}
\end{equation}
\end{theorem}

\begin{theorem}[Two-copy reset complexity settled up to $\ln M$]
\label{thm:reset-settled}
Let $n \ge 100w^2$, $0 \le k \le n$, and $0 < \eps < 1/2$. Every adaptive protocol in the two-copy reset model with $k$ memory qubits that estimates all $\mu_P$ ($P \in \cP_{n,w}$) to error $\eps$ with probability at least $2/3$ satisfies
\begin{equation}
 N^*_{\mathrm{reset}}(n, w, k, \eps)
 \;\ge\;
 \frac{3^w}{84}\min\!\left\{\frac{1}{2.78\,\eps^2},\;\frac{(n)_w}{\eps^4\bigl(n + 2k + \sqrt{8nw}\bigr)^w}\right\}.
 \label{eq:reset-explicit}
\end{equation}
In particular, for every fixed $C > 0$, $1 \le w \le C\ln n$, $\eps \in (0, 1/2)$, and all sufficiently large $n$,
\begin{equation}
 \frac{3^w}{234}\min\!\left\{\frac{1}{\eps^2},\;\frac{1}{\eps^4 G(k)}\right\}
 \;\le\; N^*_{\mathrm{reset}}(n,w,k,\eps)
 \;\le\; C'\,3^w \ln M \min\!\left\{\frac{1}{\eps^2},\;\frac{1}{\eps^4 G(k)}\right\}
 \label{eq:reset-settled}
\end{equation}
for an absolute constant $C' > 0$. The exact threshold for memory advantage in the two-copy reset model is therefore $k = \Theta\bigl(\frac{n}{w}\ln\frac{1}{\eps}\bigr)$, and partial Bell sampling is optimal up to $\ln M$.
\end{theorem}

\begin{theorem}[Unconditional persistent-memory lower bound]
\label{thm:weak-c3}
Let $n \ge 1$, $1 \le w \le n$, $k \ge 0$, $K = 2^k$, and $\theta \in (0, 1]$. Define $\zeta := Z_{K^2}/\beta = 3^w\zeta(K^2)$ and the hypercontractive transfer coefficient
\begin{equation}
 \alpha_* \;:=\; \left[\frac{3^w}{\beta}\inf_{1 < p \le 2}\left(\frac{3}{p^2 - 1}\right)^{\!w}\bigl(K^{4(p-1)/p} - 1\bigr)\right]^{\!1/2},
 \label{eq:def-alpha-star}
\end{equation}
which vanishes at $k = 0$ and for every $k \ge 1$ satisfies
\begin{equation}
 \alpha_* \;\le\; \max\!\left\{\left(\frac{3\sqrt{e}\,w}{n}\right)^{\!w/2},\;\left(\frac{18 e\ln 2\cdot k}{n}\right)^{\!w/2}\right\}
 \;\le\; \left(\frac{34\max(k, w)}{n}\right)^{\!w/2}.
 \label{eq:alpha-star-ub}
\end{equation}
Then every $N$-copy adaptive persistent-memory protocol with $k$ qubits of quantum memory achieving distinguishing advantage $s \in [0, 1]$ in~\eqref{eq:advantage} satisfies
\begin{equation}
 s \;\le\; \theta\sqrt{\frac{c_s N \zeta}{3^w}} + \frac{N\theta\alpha_*}{2\cdot 3^w}
 \qquad\text{and}\qquad
 N \;\ge\; \frac{s^2 \cdot 3^w}{\theta^2\bigl(c_s\,\zeta + s\alpha_*/\theta\bigr)},
 \label{eq:weak-c3}
\end{equation}
where $c_s := \frac{1}{4}\bigl[1 + 4s - (2s - 1)_+^2\bigr] \in [\frac{1}{4}, 1]$ (in particular $c_{1/3} = \frac{7}{12}$ and $c_s \le 1$ universally). The same bound holds for the mean individual terminal trace distance when the final POVM is allowed to depend on $(G, z)$.
\end{theorem}

Writing $S_{1/2}(\rho) := 2\log_2 \Tr(\rho^{1/2})$ for the quantum R\'enyi-$1/2$ entropy in bits (which obeys $S_{1/2}(\rho) \le \log_2\rank(\rho)$), the next theorem provides the sharp ceiling on $\zeta$.

\begin{theorem}[Quantum spectral-ball inequality (SPEC-BALL)]
\label{thm:spec-ball}
For every integer $w \ge 1$, every $n \ge 100w^2$, every ancilla dimension $d_A \ge 1$, and every bipartite density matrix $\rho$ on $\mathbb{C}^{d_A} \otimes (\mathbb{C}^2)^{\otimes n}$,
\begin{equation}
 \begin{aligned}
 \sum_{P \in \cP_{n,w}} \Tr\!\Bigl(\rho^{1/2}(I_{d_A} \otimes P)\rho^{1/2}(I_{d_A} \otimes P)\Bigr)
 &\;\le\; \exp\!\left(\frac{6w^2}{n - w}\right)\beta\,\Phiball\!\left(\min\!\left\{\frac{S_{1/2}(\rho)}{n},\,1\right\}\right) + 2\beta \\
 &\;\le\; 2.78\,\beta\,\Phiball\!\left(\min\!\left\{\frac{S_{1/2}(\rho)}{n},\,1\right\}\right).
 \end{aligned}
 \label{eq:spec-ball}
\end{equation}
In particular, setting $d_A = 1$ and $\rank(\sigma) \le K^2 = 2^{2k}$ yields
\begin{equation}
 \zeta = \frac{Z_{K^2}}{\beta} \;\le\; \exp\!\left(\frac{6w^2}{n - w}\right)\Phiball\!\left(\min\!\left\{\frac{2k}{n},\,1\right\}\right) + 2.
 \label{eq:zeta-spec-ball}
\end{equation}
\end{theorem}

\begin{corollary}[Linear quantum memory is necessary for polynomial savings]
\label{cor:linear-memory}
For all $n \ge 100w^2$, $k \ge 0$, and $\eps \in (0, 1/2)$, every adaptive persistent-memory protocol achieving~\eqref{eq:est-goal} with $\delta = 1/3$ satisfies
\begin{equation}
 N^*(n, w, k, \eps) \;\ge\; \frac{3^w}{36\,\eps^2\bigl(\frac{7}{12}\zeta + \frac{\alpha_*}{6\eps}\bigr)}.
 \label{eq:est-explicit}
\end{equation}
Consequently:
\begin{enumerate}[label=\textup{(\alph*)},leftmargin=1.8em]
\item \textbf{Linear-memory threshold for polynomial savings.} Fix $0 < c \le C$ and let $w = w(n)$ satisfy $c\ln n \le w \le C\ln n$. For every sublinear memory $k = o(n)$ and every accuracy $\eps \in (0, 1/2)$ with $\eps \ge \alpha_*/6$ (which covers every fixed $\eps > 0$ and every polynomially small $\eps = n^{-O(1)}$, since $\alpha_* \le (34\max(k, w)/n)^{w/2} = (o(1))^{\Omega(\ln n)} = n^{-\omega(1)}$),
\begin{equation}
 N^*(n, w, k, \eps) \;\ge\; \frac{3^w\,n^{-o(1)}}{\eps^2}.
 \label{eq:no-poly-saving}
\end{equation}
Conversely, linear memory $k = \lfloor\beta_0 n\rfloor$ ($\beta_0 \in (0, 1]$) achieves a polynomial saving $N^* = O\bigl(3^w \ln M / [(1+2\beta_0)^w \eps^4]\bigr)$ via Theorem~\ref{thm:upper}. (Under the weaker growth assumption $w \to \infty$ with $w \le C\ln n$, one still has $\alpha_* = o(1)$ and~\eqref{eq:no-poly-saving} for every fixed $\eps \in (0, 1/2)$ and every $\eps \ge \alpha_*/6$.)
\item \textbf{Explicit constant-factor lower bound up to $k \asymp (n\ln w)/w^2$.} Whenever $n \ge 100w^2$, $k \le \frac{n}{2}h_2\bigl(1/(4w^2)\bigr)$, and $\eps \ge \alpha_*/6$, we have $\zeta < 10$ and
\begin{equation}
 N^*(n, w, k, \eps) \;\ge\; \frac{3^w}{246\,\eps^2}.
 \label{eq:explicit-const}
\end{equation}
\item \textbf{Constant weight $w \ge 1$.} For any fixed integer $w \ge 1$, any $k = o(n)$, and any fixed $\eps \in (0, 1/2)$ (indeed any $\eps \gtrsim (\max(k,w)/n)^{w/2}$), $N^*(n, w, k, \eps) = \Omega(3^w/\eps^2)$.
\end{enumerate}
\end{corollary}

\subsection{Scope, constants, and external dependencies}
\label{subsec:scope}

\paragraph{Boundaries of the results.}
Three boundaries define the scope of Corollary~\ref{cor:linear-memory} and motivate the open questions in Section~\ref{sec:discussion}. First, our persistent lower bound comes from a single-event testing reduction and does not include the simultaneous $\ln M$ factor of classical shadows; at $k = o(n)$ and $w = \Theta(\ln n)$, $\ln M = O(\ln^2 n)$ is absorbed into $n^{o(1)}$, whereas for $k = O(\ln n)$ the full $\Theta(3^w\ln M/\eps^2)$ rate is already established in~\cite{qmfano}. Second, between $k \asymp (n\ln w)/w^2$ and the onset $k \asymp \frac{n}{w}\ln\frac{1}{\eps}$ of partial Bell sampling, Theorem~\ref{thm:spec-ball} loses the factor $\Phiball(2k/n)$, which Proposition~\ref{prop:ball} confirms is unavoidable for any bound through the linear profile $\zeta(K^2)$. Third, at fixed $n, w, k$ in the infinitesimal-bias regime $\eps \ll \alpha_*$ (for instance $\eps \to 0$ at fixed constant $w$), the second denominator term $\alpha_*/(6\eps)$ dominates and the bound degrades from $\eps^{-2}$ to $\eps^{-1}$.

\paragraph{Imported external results.}
Every theorem in this manuscript is proved with explicit constants using standard quantum information theory~\cite{watrous2018} and exactly three external operator-inequality theorems from the refereed mathematics literature:
\begin{itemize}[leftmargin=1.4em,nosep]
\item \emph{King's $2\times 2$ block norm compression}~\cite[Theorem~1(a)]{king2003}: for $1 \le p \le 2$, compressing a positive semidefinite $2\times 2$ block matrix to the $2\times 2$ matrix of its block Schatten $p$-norms cannot increase the $p$-norm (used in Theorem~\ref{thm:nhy}).
\item \emph{Ball--Carlen--Lieb sharp uniform convexity}~\cite[Theorem~1]{bcl1994}: the sharp Schatten-$p$ parallelogram lower bound for $1 < p \le 2$ (used in Theorem~\ref{thm:weak-c3}).
\item \emph{King's multiplicativity for unital qubit channels}~\cite[Theorem~3]{king2014}: multiplicativity of the $p \to q$ superoperator norm ($1 \le p \le 2 \le q$) under tensoring with a unital qubit channel (used to tensorize Theorem~\ref{thm:spec-ball}; the diagonal/classical case is completely self-contained).
\end{itemize}
All remaining ingredients—including the adaptive two-copy reset lower bound (Proposition~\ref{prop:reset}), KMS contraction (Lemma~\ref{lem:kms-contraction}), Lieb affinity monotonicity~\cite{lieb1973}, the Edmonds--Rota stabilizer warmup~\cite{oxley2011}, and the barrier proofs—are derived locally where they are used.

\section{Upper bound: partial Bell sampling}
\label{sec:upper}

To build an effective protocol with $k < n$ qubits of quantum memory (Fig.~\ref{fig:models}(a)), we start from two-copy Bell sampling and keep as much of its variance reduction as a $k$-qubit buffer allows. On each pair of copies, the protocol stores a uniformly random $k$-subset $S_t \subseteq [n]$ of copy~A and Bell-measures those $k$ qubits against copy~B, capturing all three Pauli axes simultaneously inside $S_t$. The key design choice concerns the remaining $n - k$ qubits: instead of measuring them independently on copy~A and copy~B, we measure both copies in the \emph{same} random local Pauli basis. Every weight-$w$ string then matches on its unstored sites whenever that single shared basis agrees with it, paying a variance factor of $3^{w-J}$ instead of $3^w$ when $J$ sites of its support land inside $S_t$.

We first pin down the size of the resulting gain function $G(k)$ from~\eqref{eq:G}.

\begin{lemma}[Size of the partial-Bell gain $G(k)$]
\label{lem:G}
For all integers $n \ge 1$, $1 \le w \le n$, and $1 \le k \le n$,
\begin{equation}
 \left(1 + \frac{2k}{n}\right)^{\!w}\!\left(1 - \frac{w}{n} - \frac{2w^2 k}{n^2}\right)
 \;\le\; G(k)
 \;\le\; \left(1 + \frac{2k}{n}\right)^{\!w},
 \label{eq:G-bounds}
\end{equation}
with endpoint values $G(0) = 1$ and $G(n) = 3^w$.
\end{lemma}

\begin{proof}
Fix any string $P \in \cP_{n,w}$ and draw a uniformly random $k$-subset $S \subseteq [n]$. Write $J := \lvert\supp(P) \cap S\rvert$ for the overlap and set $x := 2k/n$.

\emph{Step~1 (Combinatorial formula).}
Writing $3^{\mathbf{1}\{i \in S\}} = 1 + 2\cdot\mathbf{1}\{i \in S\}$ on each site of $\supp(P)$ and expanding the product over subsets $B \subseteq \supp(P)$ gives
\begin{align*}
 \E_S[3^J]
 &= \E_S\!\left[\prod_{i \in \supp(P)} \bigl(1 + 2\cdot\mathbf{1}\{i \in S\}\bigr)\right] \\
 &= \sum_{B \subseteq \supp(P)} 2^{\lvert B\rvert}\,\Pr(B \subseteq S) \\
 &= \sum_{b=0}^w \binom{w}{b} 2^b \frac{(k)_b}{(n)_b} \\
 &= G(k).
\end{align*}
Here the second line swaps sum and expectation, and the third uses $\Pr(B \subseteq S) = (k)_b/(n)_b$ for any $b$-subset $B$. Evaluating at $k = 0$ and $k = n$ immediately gives $G(0) = 1$ and $G(n) = 3^w$.

\emph{Step~2 (Upper bound).}
Because $k \le n$, each factor satisfies $(k - i)/(n - i) \le k/n$, so $(k)_b/(n)_b \le (k/n)^b$ for every $b$ (including $b > k$, where $(k)_b = 0$). Hence
\begin{align*}
 G(k)
 &\le \sum_{b=0}^w \binom{w}{b} \left(\frac{2k}{n}\right)^{\!b} \\
 &= \left(1 + \frac{2k}{n}\right)^{\!w}.
\end{align*}

\emph{Step~3 (Lower bound).}
In the opposite direction, $(k - i)/(n - i) \ge (k - i)/n$. Using the elementary product bound $\prod_{i=0}^{b-1}(1 - a_i) \ge 1 - \sum_{i=0}^{b-1} a_i$, we get
\begin{align*}
 \frac{(k)_b}{(n)_b}
 &\ge \left(\frac{k}{n}\right)^{\!b}\prod_{i=0}^{b-1}\left(1 - \frac{i}{k}\right) \\
 &\ge \left(\frac{k}{n}\right)^{\!b}\!\left(1 - \frac{b(b-1)}{2k}\right) \\
 &\ge \left(\frac{k}{n}\right)^{\!b}\!\left(1 - \frac{b^2}{2k}\right).
\end{align*}
This bound holds even for $b > k$, since the right-hand side is then negative. Substituting it into $G(k)$ and using the binomial second-moment identity
\[
 \sum_{b=0}^w \binom{w}{b} x^b b^2
 \;=\; wx(1+x)^{w-1} + w(w-1)x^2(1+x)^{w-2}
\]
gives
\begin{align*}
 G(k)
 &\ge \sum_{b=0}^w \binom{w}{b} x^b - \frac{1}{2k}\sum_{b=0}^w \binom{w}{b} x^b b^2 \\
 &= (1 + x)^w - \frac{wx(1+x)^{w-1} + w(w-1)x^2(1+x)^{w-2}}{2k} \\
 &\ge (1 + x)^w\left(1 - \frac{wx + w^2 x^2}{2k}\right) \\
 &= \left(1 + \frac{2k}{n}\right)^{\!w}\!\left(1 - \frac{w}{n} - \frac{2w^2 k}{n^2}\right),
\end{align*}
where the third line uses $w - 1 \le w$ and $(1 + x)^{-1} \le 1$, and the last substitutes $x = 2k/n$.
\end{proof}

\paragraph{Protocol $\Pi_k$, Stage~1 (magnitudes).}
Repeat independently for $t = 1, \dots, T_1$ pairs of copies:
\begin{enumerate}[leftmargin=1.6em,nosep]
\item Draw a uniformly random $k$-subset $S_t \subseteq [n]$ and independent uniformly random Pauli bases $b_{t,i} \in \{X, Y, Z\}$ for every $i \notin S_t$.
\item \emph{Copy~A:} Measure each qubit $i \notin S_t$ in basis $b_{t,i}$ to obtain outcome $a_{t,i} \in \{-1, +1\}$, and store the remaining $k$ qubits in $S_t$ in quantum memory.
\item \emph{Copy~B:} Measure each qubit $i \notin S_t$ in the \emph{same} basis $b_{t,i}$ to obtain outcome $a'_{t,i} \in \{-1, +1\}$. Perform a two-qubit Bell measurement between each stored qubit $i \in S_t$ of copy~A and qubit $i$ of copy~B, obtaining the simultaneous eigenvalues $e_{t,i,X}, e_{t,i,Z}$ of $X \otimes X$ and $Z \otimes Z$, and set $e_{t,i,Y} := -e_{t,i,X} e_{t,i,Z}$ (the eigenvalue of $Y \otimes Y$). Empty the memory.
\item For each $P \in \cP_{n,w}$, let $J_t(P) := \lvert\supp(P) \cap S_t\rvert$ and let $E_{t,P}$ be the indicator that $b_{t,i} = P_i$ on every unstored site $i \in \supp(P)\setminus S_t$. Form the unweighted and reweighted estimators
\begin{equation}
 \begin{aligned}
 X_{t,P} &:= 3^{w - J_t(P)}\,E_{t,P}
 \prod_{i \in \supp(P)\setminus S_t} a_{t,i} a'_{t,i}
 \prod_{i \in \supp(P)\cap S_t} e_{t,i,P_i}, \\
 Z_{t,P} &:= \frac{3^{J_t(P)}}{G(k)}\,X_{t,P}.
 \end{aligned}
 \label{eq:pbell-est}
\end{equation}
\end{enumerate}
Average over the $T_1$ pairs to form $\widehat{\mu^2_P} := T_1^{-1}\sum_{t=1}^{T_1} Z_{t,P}$, and output the magnitude estimates $f_P := \sqrt{\max(0, \widehat{\mu^2_P})}$.

\paragraph{Protocol $\Pi_k$, Stage~2 (signs, following~\cite[Theorem~2]{cgy2024}).}
From the classical magnitudes $\{f_P\}$, find any $n$-qubit density matrix $\sigma$ satisfying $\bigl\lvert\lvert\Tr(P\sigma)\rvert - f_P\bigr\rvert \le \eps/3$ for all $P \in \cP_{n,w}$ (if none exists—which happens only when Stage~1 fails—output $\hat\mu_P := 0$ for all $P$). On each of $T_2$ fresh single copies of $\rho$, measure the single-copy POVM
\begin{equation}
 \mathcal{M}_\sigma := \bigl\{M_Q := 2^{-n} Q\sigma^{\mathsf{T}} Q\bigr\}_{Q \in \{I,X,Y,Z\}^{\otimes n}}.
 \label{eq:sign-povm}
\end{equation}
Given the observed outcomes $Q_1, \dots, Q_{T_2}$, define for each $P \in \cP_{n,w}$ the Bell sign $\lambda_P(Q) := (-1)^{y(P)}\omega(P, Q)$, where $y(P)$ counts the $Y$ factors in $P$ and $PQP = \omega(P, Q)Q$. Compute the empirical mean $g_P := T_2^{-1}\sum_{r=1}^{T_2} \lambda_P(Q_r)$, and output $\hat\mu_P := 0$ if $f_P \le 2\eps/3$, or $\hat\mu_P := g_P / \Tr(P\sigma)$ otherwise.

\begin{proof}[Proof of Theorem~\ref{thm:upper}]
Choose the round counts
\begin{equation}
 \begin{aligned}
 T_1 &:= \left\lceil \frac{270\cdot 3^w}{G(k)}\frac{\ln(4M/\delta)}{\eps^4} \right\rceil, \\
 T_2 &:= \left\lceil \frac{162\ln(4M/\delta)}{\eps^4} \right\rceil.
 \end{aligned}
 \label{eq:T1-T2}
\end{equation}
Because $G(k) \le 3^w$, we have $1 \le 3^w/G(k)$, so the total copy count is
\begin{align*}
 N
 &= 2T_1 + T_2 \\
 &\le \left(\frac{540\cdot 3^w}{G(k)} + 162\right)\frac{\ln(4M/\delta)}{\eps^4} + 3 \\
 &\le 702\,\frac{3^w}{G(k)}\frac{\ln(4M/\delta)}{\eps^4} + 3.
\end{align*}
We analyze Stage~1 and Stage~2 in four short blocks.

\emph{Step~1 (Stage~1: moments and range).}
Fix $P \in \cP_{n,w}$ and round $t$, and condition on the stored subset $S_t$. Measuring copy~A's unstored qubits before copy~B arrives acts on disjoint subsystems and leaves the joint distribution unchanged. Whenever the random local bases match $P$ outside $S_t$—an event of probability $3^{-(w - J_t(P))}$—the product of eigenvalues in~\eqref{eq:pbell-est} is a $\pm 1$ measurement of $P \otimes P$ on $\rho \otimes \rho$, whose expectation is $\mu_P^2$. Therefore, conditioned on $S_t$,
\begin{align*}
 \E[X_{t,P} \mid S_t]
 &= 3^{w - J_t(P)} \cdot 3^{-(w - J_t(P))}\,\mu_P^2 \\
 &= \mu_P^2,
\end{align*}
and similarly
\begin{align*}
 \E[X_{t,P}^2 \mid S_t]
 &= 3^{2(w - J_t(P))} \cdot 3^{-(w - J_t(P))} \\
 &= 3^{w - J_t(P)}.
\end{align*}
Now average $Z_{t,P} = \frac{3^{J_t(P)}}{G(k)}X_{t,P}$ over $S_t$, using $\E_{S_t}[3^{J_t(P)}] = G(k)$:
\begin{align*}
 \E[Z_{t,P}]
 &= \frac{\E_{S_t}[3^{J_t(P)}]}{G(k)}\,\mu_P^2 \\
 &= \mu_P^2,
\end{align*}
and
\begin{align*}
 \E[Z_{t,P}^2]
 &= \frac{3^w}{G(k)^2}\,\E_{S_t}\!\bigl[3^{J_t(P)}\bigr] \\
 &= \frac{3^w}{G(k)}.
\end{align*}
Notice also that $Z_{t,P}$ always takes magnitude at most $V := 3^w/G(k) \ge 1$. Hence the centered variable $Z_{t,P} - \mu_P^2$ has variance at most $V$ and range at most $2V$.

\emph{Step~2 (Stage~1: concentration).}
Recall Bernstein's inequality: for i.i.d.\ mean-zero variables $W_1, \dots, W_{T_1}$ with variance at most $V$ and $\lvert W_t\rvert \le B_0$,
\[
 \Pr\!\left(\left\lvert\frac{1}{T_1}\sum_{t=1}^{T_1} W_t\right\rvert \ge \eta\right)
 \;\le\; 2\exp\!\left(-\frac{T_1 \eta^2 / 2}{V + B_0\eta/3}\right).
\]
Applying this to $W_t := Z_{t,P} - \mu_P^2$ with $B_0 = 2V$ and $\eta := \eps^2/9 \le 1$, and noting $1 + 2\eta/3 \le 5/3$, gives
\begin{align*}
 \Pr\!\left(\bigl\lvert\widehat{\mu^2_P} - \mu_P^2\bigr\rvert \ge \frac{\eps^2}{9}\right)
 &\le 2\exp\!\left(-\frac{T_1 \eta^2 / 2}{V(1 + 2\eta/3)}\right) \\
 &\le 2\exp\!\left(-\frac{3 T_1 \eta^2}{10 V}\right) \\
 &= 2\exp\!\left(-\frac{T_1 \eps^4 G(k)}{270\cdot 3^w}\right) \\
 &\le \frac{\delta}{2M},
\end{align*}
where the last step substitutes $T_1$ from~\eqref{eq:T1-T2}. By a union bound over all $M$ strings, the event $\mathcal{E}_1$ that every $\widehat{\mu^2_P}$ is within $\eps^2/9$ of $\mu_P^2$ holds with probability at least $1 - \delta/2$. On $\mathcal{E}_1$, clipping at zero can only move closer to $\mu_P^2 \ge 0$, so every string satisfies
\begin{align*}
 \bigl\lvert f_P - \lvert\mu_P\rvert\bigr\rvert
 &\le \sqrt{\lvert\widehat{\mu^2_P} - \mu_P^2\rvert} \\
 &\le \frac{\eps}{3}.
\end{align*}

\emph{Step~3 (Stage~2: POVM validity and expectation).}
Condition on $\mathcal{E}_1$, so the true state $\rho$ itself witnesses that a consistent density matrix $\sigma$ exists. Each $M_Q$ in~\eqref{eq:sign-povm} is positive semidefinite, and the Pauli twirl $\frac{1}{4^n}\sum_Q Q\sigma^{\mathsf{T}}Q = 2^{-n}\Tr(\sigma^{\mathsf{T}})I_D$ yields $\sum_Q M_Q = I_D$, confirming that $\mathcal{M}_\sigma$ is a valid POVM.

Let $\ket{\Psi_I} := 2^{-n/2}\sum_x \ket{x}\otimes\ket{x}$ and $\ket{\Psi_Q} := (I \otimes Q)\ket{\Psi_I}$ be the $n$-qubit Bell basis. Using the transpose identity $(I \otimes M)\ket{\Psi_I} = (M^{\mathsf{T}} \otimes I)\ket{\Psi_I}$ and $P^{\mathsf{T}} = (-1)^{y(P)}P$, a direct check shows that $\mathcal{M}_\sigma$ simulates a Bell measurement on $\sigma \otimes \rho$:
\begin{align*}
 \langle\Psi_Q\vert(\sigma \otimes \rho)\vert\Psi_Q\rangle
 &= 2^{-n}\Tr\bigl(\sigma^{\mathsf{T}} Q\rho Q\bigr) \\
 &= \Tr(M_Q \rho) \\
 &= \Pr(Q),
\end{align*}
while the Bell states are eigenstates of $P \otimes P$:
\begin{align*}
 (P \otimes P)\ket{\Psi_Q}
 &= (I \otimes PQP^{\mathsf{T}})\ket{\Psi_I} \\
 &= (-1)^{y(P)}\omega(P, Q)\ket{\Psi_Q} \\
 &= \lambda_P(Q)\ket{\Psi_Q}.
\end{align*}
Averaging $\lambda_P(Q_r)$ over the outcome $Q_r$ therefore yields
\begin{align*}
 \E[\lambda_P(Q_r)]
 &= \sum_Q \lambda_P(Q)\,\langle\Psi_Q\vert(\sigma \otimes \rho)\vert\Psi_Q\rangle \\
 &= \Tr\!\Bigl((P \otimes P)(\sigma \otimes \rho)\Bigr) \\
 &= \Tr(P\sigma)\,\mu_P.
\end{align*}

\emph{Step~4 (Stage~2: concentration and final error).}
Each $\lambda_P(Q_r)$ lies in $[-1, 1]$, so Hoeffding's inequality at deviation $\eps^2/9$ gives
\begin{align*}
 \Pr\!\left(\bigl\lvert g_P - \Tr(P\sigma)\mu_P\bigr\rvert \ge \frac{\eps^2}{9}\right)
 &\le 2\exp\!\left(-\frac{T_2 \eps^4}{162}\right) \\
 &\le \frac{\delta}{2M},
\end{align*}
by~\eqref{eq:T1-T2}. Taking a union bound over all $M$ strings, the event $\mathcal{E}_2$ that every $g_P$ is within $\eps^2/9$ of $\Tr(P\sigma)\mu_P$ holds with probability at least $1 - \delta/2$, so $\Pr(\mathcal{E}_1 \cap \mathcal{E}_2) \ge 1 - \delta$.

On $\mathcal{E}_1 \cap \mathcal{E}_2$, consider any $P \in \cP_{n,w}$:
\begin{itemize}[leftmargin=1.4em,nosep]
\item If $f_P \le 2\eps/3$, then $\hat\mu_P = 0$, and the triangle inequality gives $\lvert\mu_P\rvert \le f_P + \eps/3 \le \eps$.
\item If $f_P > 2\eps/3$, then $\lvert\Tr(P\sigma)\rvert \ge f_P - \eps/3 > \eps/3$, whence
\begin{align*}
 \lvert\hat\mu_P - \mu_P\rvert
 &= \frac{\lvert g_P - \Tr(P\sigma)\mu_P\rvert}{\lvert\Tr(P\sigma)\rvert} \\
 &< \frac{\eps^2/9}{\eps/3} \\
 &= \frac{\eps}{3}
 \;<\; \eps. \qedhere
\end{align*}
\end{itemize}
\end{proof}

\begin{corollary}[Memory thresholds of partial Bell sampling]
\label{cor:regimes}
Let $N_{\mathrm{sh}} := \lceil\frac{13}{6}\,3^w\eps^{-2}\ln(6M)\rceil$ be the classical-shadow copy count for $\eps \le 1/8$ and $\delta = 1/3$~\cite{hkp2020,structural}. At $\delta = 1/3$, Theorem~\ref{thm:upper} satisfies the copy-ratio bound $N_{\mathrm{sh}}/N \ge c\,\eps^2 G(k)$ for an absolute constant $c > 0$ (specifically $c = 1/500$ whenever $M \ge 2$ and $\eps \in (0, 1]$). By Lemma~\ref{lem:G}, for $w^2 = o(n)$:
\begin{enumerate}[label=\textup{(\arabic*)},leftmargin=1.8em,nosep]
\item \emph{Onset of constant-factor savings:} At $k = \lfloor\alpha n / w\rfloor$, $G(k) = e^{2\alpha - O(\alpha^2/w)}$. Constant-factor gains over classical shadows begin at $k \approx \frac{n}{2w}\ln(C/\eps^2)$, and no gain occurs for $k = o(n/w)$.
\item \emph{Linear memory for polynomial savings:} At $k = \lfloor\beta_0 n\rfloor$ ($\beta_0 \in (0, 1]$) and $w = \lceil\log_2 n\rceil$, $G(k) = (1 - o(1))(1 + 2\beta_0)^w = \Theta\bigl(n^{\log_2(1+2\beta_0)}\bigr)$, giving a polynomial saving of order $\eps^2 n^{\log_2(1+2\beta_0)}$. For example, $k = \lfloor n/2\rfloor$ reduces the cost from $\Theta(n^{\log_2 3}\ln M / \eps^2)$ to $O(n^{\log_2(3/2)}\ln M / \eps^4)$.
\end{enumerate}
\end{corollary}

\begin{proof}
At $\delta = 1/3$ and $M \ge 2$, we have $\ln(12M)/\ln(6M) \le \ln(24)/\ln(12) < 1.28$. Since $G(k) \le 3^w$ and $\eps \le 1$, the main term in~\eqref{eq:upper-bound} exceeds $\ln(24) > 3$, so absorbing the additive $+3$ increases the constant from $702$ to $703$. Dividing $N_{\mathrm{sh}}$ by $N$ then yields
\begin{align*}
 \frac{N_{\mathrm{sh}}}{N}
 &\ge \frac{13/6}{703 \cdot 1.28}\,\eps^2 G(k) \\
 &> \frac{1}{500}\,\eps^2 G(k).
\end{align*}
Claims~(1) and~(2) follow directly from substituting $k = \lfloor\alpha n/w\rfloor$ and $k = \lfloor\beta_0 n\rfloor$ into Lemma~\ref{lem:G}.
\end{proof}

\begin{remark}[Role of matched bases and experimental cost]
\label{rem:pbell-scope}
Two practical observations distinguish $\Pi_k$ from nearby constructions. First, matching the random local bases across copy~A and copy~B is what brings the constant-factor threshold down to $k = \Theta\bigl(\frac{n}{w}\ln\frac{1}{\eps}\bigr)$. Measuring the unstored qubits independently on copy~A and copy~B matches an unstored site on both copies only with probability $1/9$ rather than $1/3$, yielding a partial-match cost of order $9^w(1 + 8k/n)^{-w}\ln M/\eps^4$ (which beats $3^w$ only once $k > n/4 = \Theta(n)$; discarding unstored sites altogether gives $(n/k)^w\ln M/\eps^4$, beating $3^w$ only for $k > n/3$). Likewise, the fixed-block protocol of Chen, Gong, and Ye~\cite[Theorem~14]{cgy2024} targets all $4^n$ Paulis at cost $O(n 2^{n-k}/\eps^4)$ and improves on classical shadows for weight-$w$ Paulis only at $k = n - O(\ln n)$.

Second, Stage~1 and Stage~2 have very different experimental footprints. Stage~1 uses $k$ qubits stored for a single round together with single-qubit Pauli measurements and $k$ transverse two-qubit Bell measurements; it is non-adaptive, shallow, and already suffices on its own to estimate all magnitudes $\lvert\mu_P\rvert$ and to solve the hypothesis-testing task~\eqref{eq:advantage}. Stage~2 uses zero quantum memory between copies, yet—as an information-theoretic sign-recovery routine imported from~\cite{cgy2024}—requires a classically expensive search for $\sigma$ and an entangled $n$-qubit single-copy measurement $\mathcal{M}_\sigma$.
\end{remark}

\section{The two-copy reset model and noisy Hausdorff--Young}
\label{sec:reset}

When the quantum register is cleared after every pair of copies, the lower-bound problem splits cleanly in two. First, because only classical history carries over between pairs, we can reduce any adaptive two-copy reset protocol to a single static functional of rank-$2^k$ operators: the squared profile $\zeta_{\mathrm{sq}}(2^k)$. Second, we have to evaluate $\zeta_{\mathrm{sq}}(2^k)$ tightly enough to match the partial-Bell gain $G(k) \approx (1 + 2k/n)^w$. Testing stabilizer-code memories first shows that subcube projectors saturate the Pauli-noise second moment $(1 - q/2)^{n-k}$; our noisy Hausdorff--Young inequality (Theorem~\ref{thm:nhy}) lifts that exact bound to arbitrary quantum states and settles the two-copy reset complexity up to $\ln M$.

\subsection{Self-contained adaptive lower bound in the two-copy reset model}
\label{subsec:reset-reduction}

In the two-copy reset model~\cite{cgy2024}, a $k$-qubit wire from copy~A to copy~B restricts every rank-one POVM element on two copies to Schmidt rank at most $K = 2^k$. Our first lemma translates that Schmidt-rank constraint directly into the squared profile $\zeta_{\mathrm{sq}}(K)$.

\begin{lemma}[Schmidt-rank bound on two-copy Pauli expectations]
\label{lem:cs}
For any matrix $\Phi \in \mathbb{C}^{D\times D}$ with $\norm{\Phi}_{\mathrm{F}} = 1$ and any Hermitian unitary $P \in \mathbb{C}^{D\times D}$,
\begin{equation}
 \bigl\lvert\Tr(\Phi^\dagger P\Phi P)\bigr\rvert^2
 \;\le\; \Tr(\lvert\Phi\rvert P\lvert\Phi\rvert P)\,\Tr(\lvert\Phi^\dagger\rvert P\lvert\Phi^\dagger\rvert P).
 \label{eq:cs-phi}
\end{equation}
Consequently, for any unit vector $\ket{\psi} \in \mathbb{C}^D \otimes \mathbb{C}^D$ of Schmidt rank at most $K$,
\begin{equation}
 \frac{1}{M}\sum_{P \in \cP_{n,w}} \langle\psi\vert(P \otimes P)\vert\psi\rangle^2
 \;\le\; \zeta_{\mathrm{sq}}(K).
 \label{eq:schmidt-sq}
\end{equation}
\end{lemma}

\begin{proof}
Write the polar decomposition $\Phi = U\lvert\Phi\rvert$ with $U$ unitary, so that $\lvert\Phi^\dagger\rvert = U\lvert\Phi\rvert U^\dagger$. Introduce the Hermitian matrices
\begin{align*}
 A &:= \lvert\Phi\rvert^{1/2} U^\dagger P U \lvert\Phi\rvert^{1/2}, \\
 B &:= \lvert\Phi\rvert^{1/2} P \lvert\Phi\rvert^{1/2}.
\end{align*}

\emph{Step~1 (Pointwise Cauchy--Schwarz).}
By cyclicity of the trace and Hilbert--Schmidt Cauchy--Schwarz,
\begin{align*}
 \bigl\lvert\Tr(\Phi^\dagger P\Phi P)\bigr\rvert^2
 &= \bigl\lvert\Tr\bigl(\lvert\Phi\rvert U^\dagger P U \lvert\Phi\rvert P\bigr)\bigr\rvert^2 \\
 &= \bigl\lvert\Tr(AB)\bigr\rvert^2 \\
 &\le \Tr(A^2)\,\Tr(B^2) \\
 &= \Tr\bigl(U\lvert\Phi\rvert U^\dagger P U\lvert\Phi\rvert U^\dagger P\bigr)\,\Tr\bigl(\lvert\Phi\rvert P\lvert\Phi\rvert P\bigr) \\
 &= \Tr\bigl(\lvert\Phi^\dagger\rvert P\lvert\Phi^\dagger\rvert P\bigr)\,\Tr\bigl(\lvert\Phi\rvert P\lvert\Phi\rvert P\bigr),
\end{align*}
which establishes~\eqref{eq:cs-phi}.

\emph{Step~2 (Averaging over $\cP_{n,w}$).}
Write $\ket{\psi} = \sum_{a,b} \Phi_{ab}\ket{a}\otimes\ket{b}$. Both $\lvert\Phi\rvert$ and $\lvert\Phi^\dagger\rvert$ are positive semidefinite with unit Frobenius norm and rank at most $K$, so both are feasible for $\zeta_{\mathrm{sq}}(K)$. Because $P^{\mathsf{T}} = (-1)^{y(P)}P$, expanding in the computational basis gives
\begin{align*}
 \langle\psi\vert(P\otimes P)\vert\psi\rangle
 &= \Tr\bigl(\Phi^\dagger P \Phi P^{\mathsf{T}}\bigr) \\
 &= (-1)^{y(P)}\Tr\bigl(\Phi^\dagger P \Phi P\bigr).
\end{align*}
Squaring, applying~\eqref{eq:cs-phi}, and applying Cauchy--Schwarz over $P \in \cP_{n,w}$ yields
\begin{align*}
 \frac{1}{M}\sum_{P \in \cP_{n,w}} \langle\psi\vert(P \otimes P)\vert\psi\rangle^2
 &\le \frac{1}{M}\sum_{P \in \cP_{n,w}} \Tr\bigl(\lvert\Phi\rvert P\lvert\Phi\rvert P\bigr)\,\Tr\bigl(\lvert\Phi^\dagger\rvert P\lvert\Phi^\dagger\rvert P\bigr) \\
 &\le \left(\frac{1}{M}\sum_{P \in \cP_{n,w}} \Tr(\lvert\Phi\rvert P\lvert\Phi\rvert P)^2\right)^{\!1/2}
 \left(\frac{1}{M}\sum_{P \in \cP_{n,w}} \Tr(\lvert\Phi^\dagger\rvert P\lvert\Phi^\dagger\rvert P)^2\right)^{\!1/2} \\
 &\le \zeta_{\mathrm{sq}}(K). \qedhere
\end{align*}
\end{proof}

Rather than importing an external two-copy testing lemma with uncomputed constants, we next derive an explicit adaptive lower bound in the two-copy reset model by specializing the backward-potential method of Section~\ref{sec:persistent} to classical transcripts.

\begin{proposition}[Self-contained adaptive two-copy reset lower bound]
\label{prop:reset}
Every $N$-copy adaptive protocol in the two-copy reset model with $k$ memory qubits ($K = 2^k$) that achieves distinguishing advantage $s \in [0, 1]$ at bias $\theta \in (0, 1]$ in~\eqref{eq:advantage} satisfies
\begin{equation}
 s^2 \;\le\; c_s\,N\left(2\theta^2\zeta(1) + \frac{1}{2}\theta^4\zeta_{\mathrm{sq}}(2^k)\right),
 \label{eq:reset-testing}
\end{equation}
where $c_s := \frac{1}{4}\bigl[1 + 4s - (2s - 1)_+^2\bigr] \le 1$. Consequently, for simultaneous estimation to error $\eps \in (0, 1/2)$ with probability at least $2/3$,
\begin{equation}
 N^*_{\mathrm{reset}}(n, w, k, \eps)
 \;\ge\; \frac{1}{42\bigl(\eps^2\zeta(1) + \eps^4\zeta_{\mathrm{sq}}(2^k)\bigr)}
 \;\ge\; \frac{1}{84}\min\!\left\{\frac{1}{\eps^2\zeta(1)},\;\frac{1}{\eps^4\zeta_{\mathrm{sq}}(2^k)}\right\}.
 \label{eq:reset-est}
\end{equation}
\end{proposition}

\begin{proof}
Group the $N$ copies into $T := \lfloor N/2\rfloor$ sequential pairs plus an optional final unpaired copy when $N$ is odd, for $R := \lceil N/2\rceil$ rounds in total. For each hypothesis $\lambda = (P, z)$ and round $t \in \{0, \dots, R\}$, let $p_0(h)$ and $q_\lambda(h)$ denote the probability of observing classical transcript $h$ under $\tau$ and $\rho_\lambda$.

Given the final randomized decision $F(h) \in [0, 1]$, set $H_{\lambda,R}(h) := 2F(h) - 1$ and pull it backward under the true conditional law:
\[
 H_{\lambda,t-1}(h) \;:=\; \sum_y q_\lambda(y \mid h)\,H_{\lambda,t}(hy)
 \qquad (t = R, \dots, 1).
\]
Every $H_{\lambda,t}(h)$ stays in $[-1, 1]$. For any parameter $\gamma > 0$, define the backward-regularized potential
\[
 S_t \;:=\; \E_\lambda \sum_h \left[\bigl(q_\lambda(h) - p_0(h)\bigr)H_{\lambda,t}(h) - \frac{\gamma}{2}\,p_0(h)\,H_{\lambda,t}(h)^2\right].
\]

\emph{Step~1 (Rank-one Schmidt structure of pair rounds).}
In each pair round, copy~A passes through a $k$-qubit wire to copy~B before the register resets. Refining every measurement outcome to rank one yields an effective two-copy POVM $\{w_{y|h}\ket{\psi_{y|h}}\bra{\psi_{y|h}}\}$ in which every $\ket{\psi_{y|h}}$ has Schmidt rank at most $K = 2^k$.

\emph{Step~2 (Endpoint lower bound).}
At $t = R$, the linear term equals $2(\bar p_{\mathrm{alt}} - p_{\mathrm{null}}) = 2s$ while $H_{\lambda,R}(h)^2 \le 1$, so
\[
 S_R \;\ge\; 2s - \frac{\gamma}{2}.
\]
At $t = 0$, the empty history satisfies $q_\lambda(\emptyset) = p_0(\emptyset) = 1$, and telescoping the backward recursion yields $\E_\lambda[H_{\lambda,0}(\emptyset)] = 2\bar p_{\mathrm{alt}} - 1 \ge 2s - 1$. By Jensen's inequality,
\begin{align*}
 \E_\lambda\bigl[H_{\lambda,0}(\emptyset)^2\bigr]
 &\ge \bigl(\E_\lambda[H_{\lambda,0}(\emptyset)]\bigr)^2 \\
 &\ge (2s - 1)_+^2,
\end{align*}
so $S_0 \le -\frac{\gamma}{2}(2s - 1)_+^2$. Subtracting gives
\begin{equation}
 S_R - S_0 \;\ge\; 2s - \frac{\gamma}{2}\bigl[1 - (2s-1)_+^2\bigr].
 \label{eq:reset-endpoints}
\end{equation}

\emph{Step~3 (One-round increment via $\chi^2$-divergence).}
Fix a round $t$, hypothesis $\lambda$, and history $h$ with $p_0(h) > 0$. Drop $h$ from the notation: write $p_y$ and $q_y = p_y(1 + \Delta_\lambda(y))$ for the conditional outcome probabilities, $H_y$ for the child score, and define
\begin{align*}
 Y &:= \sum_y p_y H_y, \\
 Z &:= \sum_y p_y \Delta_\lambda(y) H_y, \\
 J &:= H_{\lambda,t-1}(h) = Y + Z.
\end{align*}
In $S_t - S_{t-1}$, the $q_\lambda(h)$ terms cancel identically by definition of $H_{\lambda,t-1}(h)$. The remaining contribution at $(h, \lambda)$ is $p_0(h)\,d_{\lambda,h}$, where
\begin{align*}
 d_{\lambda,h}
 &:= (J - Y) + \frac{\gamma}{2}\!\left(J^2 - \sum_y p_y H_y^2\right) \\
 &= Z + \frac{\gamma}{2}\bigl(J^2 - Y^2\bigr) - \frac{\gamma}{2}\sum_y p_y(H_y - Y)^2 \\
 &= \left(1 + \frac{\gamma}{2}(Y + J)\right)\!Z - \frac{\gamma}{2}\,\delta.
\end{align*}
Here we added and subtracted $\frac{\gamma}{2}Y^2$ and set $\delta := \sum_y p_y(H_y - Y)^2 \ge 0$. Since $\sum_y p_y\Delta_\lambda(y) = 0$, we can center $H_y$ and apply Cauchy--Schwarz:
\begin{align*}
 \lvert Z\rvert
 &= \left\lvert\sum_y p_y\Delta_\lambda(y)(H_y - Y)\right\rvert \\
 &\le \left(\sum_y p_y\Delta_\lambda(y)^2\right)^{\!1/2}\!\left(\sum_y p_y(H_y - Y)^2\right)^{\!1/2} \\
 &= \sqrt{\chi^2\bigl(q_\lambda(\cdot\mid h)\,\|\,p_0(\cdot\mid h)\bigr)\,\delta}.
\end{align*}
Because $\lvert Y\rvert, \lvert J\rvert \le 1$, the prefactor obeys $\bigl\lvert 1 + \frac{\gamma}{2}(Y + J)\bigr\rvert \le 1 + \gamma$. Completing the square in $\sqrt{\delta}$ yields
\begin{align*}
 d_{\lambda,h}
 &\le (1 + \gamma)\sqrt{\chi^2\bigl(q_\lambda(\cdot\mid h)\,\|\,p_0(\cdot\mid h)\bigr)\,\delta} - \frac{\gamma}{2}\,\delta \\
 &\le \frac{(1 + \gamma)^2}{2\gamma}\,\chi^2\!\bigl(q_\lambda(\cdot\mid h)\,\|\,p_0(\cdot\mid h)\bigr).
\end{align*}

\emph{Step~4 (Mean $\chi^2$-divergence per round).}
In a pair round, let $\rho_{1,y}$ and $\rho_{2,y}$ be the single-copy marginals of $\ket{\psi_{y|h}}\bra{\psi_{y|h}}$. Expanding $\rho_{P,z}^{\otimes 2}$ gives the likelihood ratio shift
\[
 \Delta_{P,z}(y)
 \;=\; z\theta\bigl(\Tr(P\rho_{1,y}) + \Tr(P\rho_{2,y})\bigr) + \theta^2\langle\psi_{y|h}\vert(P \otimes P)\vert\psi_{y|h}\rangle.
\]
Squaring and averaging over the uniform sign $z \in \{-1, +1\}$ cancels the cross term:
\begin{align*}
 \E_z\bigl[\Delta_{P,z}(y)^2\bigr]
 &= \theta^2\bigl(\Tr(P\rho_{1,y}) + \Tr(P\rho_{2,y})\bigr)^2 + \theta^4\langle\psi_{y|h}\vert(P \otimes P)\vert\psi_{y|h}\rangle^2 \\
 &\le 2\theta^2\Tr(P\rho_{1,y})^2 + 2\theta^2\Tr(P\rho_{2,y})^2 + \theta^4\langle\psi_{y|h}\vert(P \otimes P)\vert\psi_{y|h}\rangle^2.
\end{align*}
By convexity of $u \mapsto u^2$ over a spectral decomposition, every density matrix $\rho$ satisfies $\frac{1}{M}\sum_P \Tr(P\rho)^2 \le \zeta(1)$. Combining this with Lemma~\ref{lem:cs} and averaging over $y$ gives
\[
 \E_\lambda\,\chi^2\!\bigl(q_\lambda(\cdot\mid h)\,\|\,p_0(\cdot\mid h)\bigr)
 \;\le\; 4\theta^2\zeta(1) + \theta^4\zeta_{\mathrm{sq}}(2^k).
\]
For an unpaired final copy (when $N$ is odd), the same computation gives $\E_\lambda\,\chi^2 \le \theta^2\zeta(1)$, which is at most half of the pair bound above.

\emph{Step~5 (Assembly and optimization over $\gamma$).}
Summing over all histories and all $R$ rounds and comparing with~\eqref{eq:reset-endpoints} yields
\[
 2s - \frac{\gamma}{2}\bigl[1 - (2s - 1)_+^2\bigr]
 \;\le\; \frac{(1 + \gamma)^2}{2\gamma}\,D_*,
\]
where
\[
 D_* \;:=\; N\left(2\theta^2\zeta(1) + \frac{1}{2}\theta^4\zeta_{\mathrm{sq}}(2^k)\right).
\]
Multiply both sides by $2\gamma/(1 + \gamma)^2$ and set $x := \gamma/(1 + \gamma) \in (0, 1)$. Using $2\gamma/(1+\gamma)^2 = 2x(1-x)$ and $\gamma^2/(1+\gamma)^2 = x^2$, the inequality simplifies to
\[
 4s x - 4c_s x^2 \;\le\; D_*
 \qquad \forall\, x \in (0, 1).
\]
For $s > 0$, one checks on $[0, 1/2]$ and $[1/2, 1]$ that $4c_s \ge 4s$, so $x^* := s/(2c_s)$ lies in $(0, 1/2]$. Evaluating at $x = x^*$ gives $s^2/c_s \le D_*$, proving~\eqref{eq:reset-testing}.

For simultaneous estimation with $\delta = 1/3$, Section~\ref{subsec:models} yields $s \ge 1/3$ at every bias $\theta \in (2\eps, 1]$. Substituting $s = 1/3$ (where $c_{1/3} = 7/12$) into~\eqref{eq:reset-testing} and letting $\theta \downarrow 2\eps$ gives
\begin{align*}
 \frac{1}{9}
 &\le \frac{7}{12}\,N\bigl(8\eps^2\zeta(1) + 8\eps^4\zeta_{\mathrm{sq}}(2^k)\bigr) \\
 &= \frac{14}{3}\,N\bigl(\eps^2\zeta(1) + \eps^4\zeta_{\mathrm{sq}}(2^k)\bigr).
\end{align*}
Rearranging gives~\eqref{eq:reset-est}.
\end{proof}

\subsection{Warmup: stabilizer-code memories via Edmonds--Rota}
\label{subsec:stabilizer-warmup}

Before tackling arbitrary rank-$2^k$ operators in Theorem~\ref{thm:nhy}, it is instructive to test our conjecture on stabilizer codes—the natural family of highly entangled $k$-qubit subspaces. A single matroid argument shows that no stabilizer code can beat a trivial $k$-qubit subcube under i.i.d.\ Pauli noise, identifying the exact target $(1 - q/2)^{n-k}$ that the general operator inequality must hit.

\begin{proposition}[Stabilizer-code memories are no better than subcubes]
\label{prop:codes}
Let $\mathcal{S}$ be an $n$-qubit stabilizer group with $n - k$ independent generators, set $T := \Pi_{\mathcal{S}}/2^{k/2}$ (so $T \succeq 0$, $\Tr(T^2) = 1$, $\rank(T) = 2^k$), and let $\Sigma \sim \nu_q^{\otimes n}$ ($q \in [0, 1]$). Then
\begin{equation}
 \E_{\Sigma \sim \nu_q^{\otimes n}}\bigl[\Tr(T\Sigma T\Sigma)^2\bigr]
 = \Pr\bigl[\Sigma \in N(\mathcal{S})\bigr]
 \;\le\; \left(1 - \frac{q}{2}\right)^{\!n - k},
 \label{eq:stab-noise}
\end{equation}
with equality for the subcube stabilizer $\mathcal{S} = \langle Z_i : i \notin F\rangle$ ($\lvert F\rvert = k$). Consequently,
\begin{equation}
 \frac{1}{M}\sum_{P \in \cP_{n,w}} \Tr(TPTP)^2
 \;\le\; \frac{(n + 2k + \sqrt{8nw})^w}{3^w(n)_w}
 = (1 + o(1))\,\frac{G(k)}{3^w}
 \qquad (w^3 = o(n)).
 \label{eq:stab-wt}
\end{equation}
\end{proposition}

\begin{proof}
Let $N(\mathcal{S})$ denote the Pauli centralizer of $\mathcal{S}$, and write $\Pi_{\mathcal{S}} = 2^{-(n-k)}\sum_{S \in \mathcal{S}} S$. We prove~\eqref{eq:stab-noise};~\eqref{eq:stab-wt} then follows from Corollary~\ref{cor:c2-proved} below.

\emph{Step~1 (Reduction to a random subset $R$).}
Conjugating $\Pi_{\mathcal{S}}$ by any Pauli $\Sigma$ yields
\begin{align*}
 \Pi_{\mathcal{S}}(\Sigma\Pi_{\mathcal{S}}\Sigma)
 &= 2^{-2(n-k)}\sum_{S, S' \in \mathcal{S}} \omega(\Sigma, S')\,S S' \\
 &= \left(2^{-(n-k)}\sum_{S' \in \mathcal{S}} \omega(\Sigma, S')\right)\Pi_{\mathcal{S}} \\
 &= \mathbf{1}\{\Sigma \in N(\mathcal{S})\}\,\Pi_{\mathcal{S}},
\end{align*}
since $\omega(\Sigma, \cdot)$ is a character on $\mathcal{S}$. Taking the trace and dividing by $2^k$ gives $\Tr(T\Sigma T\Sigma) = \mathbf{1}\{\Sigma \in N(\mathcal{S})\}$.

Sampling $\Sigma \sim \nu_q^{\otimes n}$ is equivalent to drawing a random subset $R \subseteq [n]$ by including each qubit independently with probability $q$, picking $\Sigma_i$ uniformly from $\{I, X, Y, Z\}$ for $i \in R$, and setting $\Sigma_i = I$ outside $R$. Conditioned on $R$, commutation with $\mathcal{S}$ imposes $f(R) := \dim_{\mathbb{F}_2}(\mathcal{S}|_R)$ independent binary linear constraints on $\Sigma$, so $\Pr[\Sigma \in N(\mathcal{S}) \mid R] = 2^{-f(R)}$.

\emph{Step~2 (Submodular lower bound via Edmonds--Rota).}
The dimension function $f : 2^{[n]} \to \mathbb{Z}_{\ge 0}$ is normalized, monotone, and submodular. Because any abelian Pauli subgroup supported on $R^c$ has dimension at most $\lvert R^c\rvert$,
\[
 f(R) \;=\; (n - k) - \dim_{\mathbb{F}_2}(\mathcal{S}_{R^c}) \;\ge\; (n - k) - \lvert R^c\rvert.
\]
Recall the Edmonds--Rota theorem~\cite[Section~11.1]{oxley2011}: for any normalized, monotone, integer-valued submodular function $f$ on $[n]$, the family
\[
 \mathcal{I}_f \;:=\; \bigl\{I \subseteq [n] : \lvert J\rvert \le f(J)\;\forall\, J \subseteq I\bigr\}
\]
forms the independent sets of a matroid of rank $\min_{U \subseteq [n]}\bigl(f(U) + n - \lvert U\rvert\bigr)$. Here $f(U) + \lvert U^c\rvert \ge n - k$ for every $U$, so we may pick an independent set $A \in \mathcal{I}_f$ of size $n - k$. For every $R \subseteq [n]$, independence and monotonicity give $\lvert A \cap R\rvert \le f(A \cap R) \le f(R)$. Averaging over $R$ yields
\begin{align*}
 \E_{\Sigma \sim \nu_q^{\otimes n}}\bigl[\Tr(T\Sigma T\Sigma)^2\bigr]
 &= \E_R\bigl[2^{-f(R)}\bigr] \\
 &\le \E_R\bigl[2^{-\lvert A \cap R\rvert}\bigr] \\
 &= \left(1 - \frac{q}{2}\right)^{\!n - k}.
\end{align*}
The subcube stabilizer $\mathcal{S} = \langle Z_i : i \notin F\rangle$ has $f(R) = \lvert R \setminus F\rvert$, achieving equality.
\end{proof}

\subsection{Proof of the noisy Hausdorff--Young inequality (Theorem~\ref{thm:nhy})}
\label{subsec:nhy-proof}

To lift~\eqref{eq:stab-noise} from stabilizer projectors to arbitrary operators $T$ on $(\mathbb{C}^2)^{\otimes n}$, we now prove Theorem~\ref{thm:nhy}. Write $\hat T(Q) := \langle Q, T\rangle_n$ for the Pauli coefficients of $T$, and define the quadratic and bilinear noise forms
\begin{equation}
 \begin{aligned}
 \mathcal{Q}_q(X) &:= \E_{\Sigma \sim \nu_q^{\otimes n}}\bigl\lvert\langle X, \Sigma X\Sigma\rangle_n\bigr\rvert^2, \\
 \mathcal{B}_q(X, Y) &:= \E_{\Sigma \sim \nu_q^{\otimes n}}\bigl\lvert\langle X, \Sigma Y\Sigma\rangle_n\bigr\rvert^2.
 \end{aligned}
 \label{eq:def-QB}
\end{equation}
Throughout this subsection, set $\vartheta(q) := -\log_2(1 - q/2)$, $\beta_q := 1 - q/2$, $p(q) := 4/(2 + \vartheta(q))$, and $z_q := 1 - q$. Note that every non-identity single-qubit Pauli $\tau$ satisfies $\E_{\sigma \sim \nu_q}[\omega(\tau, \sigma)] = z_q$.

\begin{remark}[Relation to existing inequalities]
At $q = 0$, Theorem~\ref{thm:nhy} reduces to Parseval's identity with equality. At $q = 1$, $\Sigma$ is uniform over all $4^n$ Paulis and $\mathcal{Q}_1(T) = \sum_Q \lvert\hat T(Q)\rvert^4 \le \norm{T}_{4/3}^4$, recovering the noncommutative Hausdorff--Young inequality for Pauli expansions~\cite{werner1984,fulsche2025}. Although $p(q)$ is the Riesz--Thorin interpolant of those two endpoints, the constant-$1$ bound~\eqref{eq:nhy} follows neither by interpolating in $q$ nor by composing qubit hypercontractivity~\cite{montanaro2010,king2014} with Hausdorff--Young—both shortcuts lose exponential factors in $n$ or $k$. Instead, we follow the two-point-inequality plus King $2\times 2$ block norm-compression strategy of~\cite{montanaro2010,king2003} in four short lemmas.
\end{remark}

\begin{lemma}[Bilinearization via positive kernel factorization]
\label{lem:bilin}
For all operators $X, Y$ on $(\mathbb{C}^2)^{\otimes n}$ and all $q \in [0, 1]$, $\mathcal{B}_q(X, Y) \le \sqrt{\mathcal{Q}_q(X)\,\mathcal{Q}_q(Y)}$.
\end{lemma}

\begin{proof}
Set $w(Q) := \overline{\hat X(Q)}\hat Y(Q)$, and let $d(Q, Q')$ count the qubits where $Q$ and $Q'$ differ.

\emph{Step~1 (Pauli expansion).}
By Pauli orthogonality, $\langle X, \Sigma Y\Sigma\rangle_n = \sum_Q w(Q)\omega(Q, \Sigma)$. Squaring and averaging over $\Sigma \sim \nu_q^{\otimes n}$ gives
\begin{align*}
 \mathcal{B}_q(X, Y)
 &= \sum_{Q, Q'} w(Q)\overline{w(Q')}\,\E_{\Sigma \sim \nu_q^{\otimes n}}\!\bigl[\omega(QQ', \Sigma)\bigr] \\
 &= \sum_{Q, Q'} w(Q)\overline{w(Q')}\,z_q^{d(Q, Q')},
\end{align*}
because qubits where $Q_i \ne Q'_i$ each contribute a factor of $z_q$.

\emph{Step~2 (Nonnegative kernel factorization).}
Let $J_4$ be the $4\times 4$ all-ones matrix, and set
\[
 L_1 \;:=\; \sqrt{1 - z_q}\,I_4 + c J_4,
 \qquad
 c \;:=\; \frac{\sqrt{1 + 3z_q} - \sqrt{1 - z_q}}{4} \;\ge\; 0.
\]
Using $J_4^2 = 4J_4$, direct multiplication confirms
\begin{align*}
 L_1^2
 &= (1 - z_q)I_4 + 2c\bigl(\sqrt{1 - z_q} + 2c\bigr)J_4 \\
 &= (1 - z_q)I_4 + z_q J_4.
\end{align*}
Thus $L := L_1^{\otimes n}$ has nonnegative entries and satisfies $(L^2)_{Q,Q'} = z_q^{d(Q,Q')}$, so $\mathcal{B}_q(X, Y) = \norm{Lw}_2^2$. Since $\lvert w(Q)\rvert = \lvert\hat X(Q)\rvert\lvert\hat Y(Q)\rvert$, Cauchy--Schwarz at each row $R$ gives
\begin{align*}
 \bigl\lvert(Lw)(R)\bigr\rvert
 &\le \sum_Q L_{RQ}\lvert\hat X(Q)\rvert\lvert\hat Y(Q)\rvert \\
 &\le \Bigl(\bigl(L\lvert\hat X\rvert^2\bigr)(R)\Bigr)^{\!1/2}\Bigl(\bigl(L\lvert\hat Y\rvert^2\bigr)(R)\Bigr)^{\!1/2}.
\end{align*}
Squaring, summing over $R$, and applying Cauchy--Schwarz once more yields
\begin{align*}
 \mathcal{B}_q(X, Y)
 &= \sum_R \bigl\lvert(Lw)(R)\bigr\rvert^2 \\
 &\le \norm{L\lvert\hat X\rvert^2}_2\,\norm{L\lvert\hat Y\rvert^2}_2 \\
 &= \sqrt{\mathcal{Q}_q(X)\,\mathcal{Q}_q(Y)}. \qedhere
\end{align*}
\end{proof}

\begin{lemma}[Sharp two-point inequality]
\label{lem:twopoint}
For every $a \ge 2$ and every $u \ge 0$, $(1 + u)^a \ge 1 + u^a + (2^a - 2)u^{a/2}$. Equivalently, for all $f_0, f_1 \ge 0$, $\vartheta \in [0, 1]$, $\beta_q = 2^{-\vartheta}$, and $p = 4/(2 + \vartheta)$,
\begin{equation}
 \beta_q (f_0^2 + f_1^2)^2 + 4(1 - \beta_q)f_0^2 f_1^2
 \;\le\; 4\left(\frac{f_0^p + f_1^p}{2}\right)^{\!4/p}.
 \label{eq:twopoint}
\end{equation}
\end{lemma}

\begin{proof}
We establish the first inequality by calculus and then deduce~\eqref{eq:twopoint} by homogeneity.

\emph{Step~1 (Proof of $(1 + u)^a \ge 1 + u^a + (2^a - 2)u^{a/2}$).}
The case $u = 0$ is trivial, and symmetry under $u \mapsto u^{-1}$ lets us take $u = e^{2x}$ with $x \ge 0$. Dividing by $e^{ax}$ converts the target to $\psi(x) \ge \psi(0)$, where
\[
 \psi(x) \;:=\; (2\cosh x)^a - 2\cosh(ax).
\]
Differentiating gives $\psi'(x) = 2a\bigl[(2\cosh x)^{a-1}\sinh x - \sinh(ax)\bigr]$. Setting $y := e^{-2x} \in (0, 1]$, we have $\psi'(x) \ge 0$ if and only if $(1 + y)^{a-1}(1 - y) \ge 1 - y^a$. For $y \in (0, 1)$, take logarithms and define
\[
 K(a) \;:=\; (a - 1)\ln(1 + y) + \ln(1 - y) - \ln(1 - y^a).
\]
Then $K(2) = 0$, and the derivative
\[
 K'(a) \;=\; \ln(1 + y) - \frac{\ln(1/y)}{y^{-a} - 1}
\]
is strictly increasing in $a$. At $a = 2$, applying $\ln(1 + y) \ge y - y^2/2$ and $\ln(1/y) \le 1/y - 1$ gives
\begin{align*}
 (1 - y^2)K'(2)
 &= (1 - y^2)\ln(1 + y) - y^2\ln(1/y) \\
 &\ge (1 - y^2)\!\left(y - \frac{y^2}{2}\right) - y^2\!\left(\frac{1}{y} - 1\right) \\
 &= \frac{1}{2}y^2(1 - y)^2 \;\ge\; 0.
\end{align*}
Thus $K'(a) \ge 0$ for all $a \ge 2$, which implies $K(a) \ge 0$, $\psi'(x) \ge 0$, and $\psi(x) \ge \psi(0)$.

\emph{Step~2 (Deduction of~\eqref{eq:twopoint}).}
If $f_0 = 0$ or $f_1 = 0$, both sides of~\eqref{eq:twopoint} equal $2^{-\vartheta}(f_0^4 + f_1^4)$. For $f_0, f_1 > 0$, scale by homogeneity so that $f_0 = e^t$ and $f_1 = e^{-t}$, and set $v := pt$ and $a := 4/p = 2 + \vartheta \ge 2$. Since $\beta_q = 2^{2-a}$ and $2t = av/2$, the identity $2\cosh^2(av/2) = \cosh(av) + 1$ rewrites the left-hand side of~\eqref{eq:twopoint} as
\begin{align*}
 \beta_q (f_0^2 + f_1^2)^2 + 4(1 - \beta_q)f_0^2 f_1^2
 &= 4\cdot 2^{2-a}\cosh^2(av/2) + 4(1 - 2^{2-a}) \\
 &= 2^{2-a}\bigl[2\cosh(av) + 2^a - 2\bigr].
\end{align*}
Meanwhile, the right-hand side is $4(\cosh v)^a = 2^{2-a}(2\cosh v)^a$. Dividing by $2^{2-a}$ reduces~\eqref{eq:twopoint} to Step~1.
\end{proof}

\begin{lemma}[One-qubit Hermitian case]
\label{lem:onequbit}
Inequality~\eqref{eq:nhy} holds for every Hermitian $2\times 2$ matrix $T$.
\end{lemma}

\begin{proof}
Write $T = t_0 I + \vec{t}\cdot\vec{\sigma}$ with $t_0 \in \mathbb{R}$ and $\vec{t} = (t_X, t_Y, t_Z) \in \mathbb{R}^3$.

\emph{Step~1 (Reduction to a Pauli axis).}
Direct calculation gives
\begin{align*}
 g_I &:= \langle T, T\rangle_1 = t_0^2 + \lvert\vec{t}\rvert^2, \\
 g_\sigma &:= \langle T, \sigma T\sigma\rangle_1 = t_0^2 - \lvert\vec{t}\rvert^2 + 2t_\sigma^2
 \qquad (\sigma \in \{X, Y, Z\}).
\end{align*}
Hence
\[
 \mathcal{Q}_q(T)
 \;=\; \left(1 - \frac{3q}{4}\right)g_I^2 + \frac{q}{4}\sum_{\sigma \in \{X, Y, Z\}} g_\sigma^2
\]
is convex in $(t_X^2, t_Y^2, t_Z^2)$ on the simplex $\sum_\sigma t_\sigma^2 = \lvert\vec{t}\rvert^2$, while the eigenvalues $t_0 \pm \lvert\vec{t}\rvert$ of $T$—and thus $\norm{T}_{p(q)}$—depend only on $t_0$ and $\lvert\vec{t}\rvert$. The maximum is therefore attained on a coordinate axis, where $T$ is diagonal in a Pauli eigenbasis.

\emph{Step~2 (Diagonal evaluation).}
Taking $T = \mathrm{diag}(f_0, f_1)$, we have $g_I = g_Z = \frac{1}{2}(f_0^2 + f_1^2)$ and $g_X = g_Y = f_0 f_1$. Substituting these into $\mathcal{Q}_q(T)$ gives
\begin{align*}
 \mathcal{Q}_q(T)
 &= \left(1 - \frac{q}{2}\right)\!\left(\frac{f_0^2 + f_1^2}{2}\right)^{\!2} + \frac{q}{2}\,f_0^2 f_1^2 \\
 &= \frac{1}{4}\Bigl[\beta_q(f_0^2 + f_1^2)^2 + 4(1 - \beta_q)f_0^2 f_1^2\Bigr].
\end{align*}
Because this depends only on $f_0^2$ and $f_1^2$, replacing $f_0, f_1$ by $\lvert f_0\rvert, \lvert f_1\rvert$ leaves both $\mathcal{Q}_q(T)$ and $\norm{T}_{p(q)}$ unchanged. Dividing~\eqref{eq:twopoint} by $4$ completes the proof.
\end{proof}

\begin{lemma}[Polar Cauchy--Schwarz reduction to PSD operators]
\label{lem:polar}
For all operators $X, Y$ on $(\mathbb{C}^2)^{\otimes n}$ and every Pauli $\Sigma$,
\[
 \bigl\lvert\langle X, \Sigma Y\Sigma\rangle_n\bigr\rvert^2
 \;\le\; \langle\lvert X^\dagger\rvert, \Sigma\lvert Y^\dagger\rvert\Sigma\rangle_n\,\langle\lvert X\rvert, \Sigma\lvert Y\rvert\Sigma\rangle_n,
\]
with both factors on the right nonnegative. Consequently, if~\eqref{eq:nhy} holds for all positive semidefinite operators on $n$ qubits, then $\mathcal{B}_q(X, Y) \le \norm{X}_{p(q)}^2\norm{Y}_{p(q)}^2$ for all operators $X, Y$ on $n$ qubits, and in particular~\eqref{eq:nhy} holds for all operators on $n$ qubits.
\end{lemma}

\begin{proof}
Write the polar decompositions $X = \lvert X^\dagger\rvert^{1/2} U \lvert X\rvert^{1/2}$ and $Y = \lvert Y^\dagger\rvert^{1/2} V \lvert Y\rvert^{1/2}$ with unitaries $U, V$, and set $p := p(q)$.

\emph{Step~1 (Pointwise inequality).}
Define
\begin{align*}
 A &:= \lvert X^\dagger\rvert^{1/2}\Sigma\lvert Y^\dagger\rvert^{1/2}, \\
 B &:= V\lvert Y\rvert^{1/2}\Sigma\lvert X\rvert^{1/2} U^\dagger.
\end{align*}
By cyclicity of the trace and Hilbert--Schmidt Cauchy--Schwarz,
\begin{align*}
 \bigl\lvert\Tr(X^\dagger \Sigma Y \Sigma)\bigr\rvert^2
 &= \bigl\lvert\Tr(AB)\bigr\rvert^2 \\
 &\le \Tr(A^\dagger A)\,\Tr(B^\dagger B) \\
 &= \Tr\bigl(\lvert X^\dagger\rvert \Sigma \lvert Y^\dagger\rvert \Sigma\bigr)\,\Tr\bigl(\lvert X\rvert \Sigma \lvert Y\rvert \Sigma\bigr).
\end{align*}
Both factors are traces of products of PSD matrices and hence nonnegative. Dividing by $2^{2n}$ yields the pointwise bound.

\emph{Step~2 (Reduction to PSD operators).}
Averaging over $\Sigma \sim \nu_q^{\otimes n}$ and applying Cauchy--Schwarz gives
\begin{align*}
 \mathcal{B}_q(X, Y)
 &\le \mathcal{B}_q\bigl(\lvert X^\dagger\rvert, \lvert Y^\dagger\rvert\bigr)^{1/2}\,\mathcal{B}_q\bigl(\lvert X\rvert, \lvert Y\rvert\bigr)^{1/2} \\
 &\le \mathcal{Q}_q(\lvert X^\dagger\rvert)^{1/4}\mathcal{Q}_q(\lvert Y^\dagger\rvert)^{1/4}\mathcal{Q}_q(\lvert X\rvert)^{1/4}\mathcal{Q}_q(\lvert Y\rvert)^{1/4} \\
 &\le \norm{\lvert X^\dagger\rvert}_p\norm{\lvert Y^\dagger\rvert}_p\norm{\lvert X\rvert}_p\norm{\lvert Y\rvert}_p \\
 &= \norm{X}_p^2\norm{Y}_p^2.
\end{align*}
The second line uses Lemma~\ref{lem:bilin}, the third invokes~\eqref{eq:nhy} for PSD operators, and the last uses $\norm{\lvert X^\dagger\rvert}_p = \norm{\lvert X\rvert}_p = \norm{X}_p$. Setting $Y = X$ yields~\eqref{eq:nhy} for all $X$.
\end{proof}

We now assemble the induction on $n$ for Theorem~\ref{thm:nhy}.

\begin{proof}[Proof of Theorem~\ref{thm:nhy}]
We induct on $n \ge 1$. By Lemma~\ref{lem:polar}, it suffices to consider $T \succeq 0$. The base case $n = 1$ is Lemma~\ref{lem:onequbit}. Assume $n \ge 2$ and that~\eqref{eq:nhy} holds on $n - 1$ qubits. Set $p := p(q)$ and partition $T$ along the first qubit:
\[
 T \;=\; \begin{pmatrix} A & C \\ C^\dagger & B \end{pmatrix}.
\]
Let $a_0 := \norm{A}_p$, $b_0 := \norm{B}_p$, and $c_0 := \norm{C}_p$ be the normalized $(n - 1)$-qubit Schatten norms of the blocks, and define the $2\times 2$ real symmetric compression
\[
 M_0 \;:=\; \begin{pmatrix} a_0 & c_0 \\ c_0 & b_0 \end{pmatrix}.
\]

\emph{Step~1 (First-qubit block decomposition).}
Factor $\Sigma = \sigma \otimes \Sigma'$ with $\sigma \sim \nu_q$ independent of $\Sigma' \sim \nu_q^{\otimes(n-1)}$. For $r, s \in \{0, 1\}$ (with $\bar 0 = 1, \bar 1 = 0$), introduce the $(n - 1)$-qubit random inner products
\begin{align*}
 \kappa_{rs} &:= \langle T_{rs}, \Sigma' T_{rs}\Sigma'\rangle_{n-1}, \\
 \lambda_{rs} &:= \langle T_{rs}, \Sigma' T_{\bar r\bar s}\Sigma'\rangle_{n-1},
\end{align*}
and write $g_\tau := \langle T, (\tau \otimes \Sigma')T(\tau \otimes \Sigma')\rangle_n$ for $\tau \in \{I, X, Y, Z\}$. Block multiplication gives
\begin{align*}
 g_I &= \tfrac{1}{2}(\kappa_{00} + \kappa_{01} + \kappa_{10} + \kappa_{11}), \\
 g_Z &= \tfrac{1}{2}(\kappa_{00} - \kappa_{01} - \kappa_{10} + \kappa_{11}), \\
 g_X &= \tfrac{1}{2}(\lambda_{00} + \lambda_{01} + \lambda_{10} + \lambda_{11}), \\
 g_Y &= \tfrac{1}{2}(\lambda_{00} - \lambda_{01} - \lambda_{10} + \lambda_{11}).
\end{align*}
By the parallelogram law,
\begin{align*}
 \lvert g_I\rvert^2 + \lvert g_Z\rvert^2 &= \tfrac{1}{2}\bigl(\lvert\kappa_{00} + \kappa_{11}\rvert^2 + \lvert\kappa_{01} + \kappa_{10}\rvert^2\bigr), \\
 \lvert g_X\rvert^2 + \lvert g_Y\rvert^2 &= \tfrac{1}{2}\bigl(\lvert\lambda_{00} + \lambda_{11}\rvert^2 + \lvert\lambda_{01} + \lambda_{10}\rvert^2\bigr).
\end{align*}
Averaging over $\sigma \sim \nu_q$ therefore yields
\[
 \mathcal{Q}_q(T)
 \;=\; (1 - q)\E_{\Sigma'}\!\bigl[\lvert g_I\rvert^2\bigr]
 + \frac{q}{4}\E_{\Sigma'}\!\bigl[\lvert g_I\rvert^2 + \lvert g_Z\rvert^2 + \lvert g_X\rvert^2 + \lvert g_Y\rvert^2\bigr].
\]

\emph{Step~2 (Induction and reduction to $M_0$).}
By the induction hypothesis and Lemma~\ref{lem:polar} on $n - 1$ qubits, the $L^2(\Sigma')$ norms of $\kappa_{00}, \kappa_{11}, \kappa_{01}, \kappa_{10}$ are bounded by $a_0^2, b_0^2, c_0^2, c_0^2$, while those of $\lambda_{00}, \lambda_{11}, \lambda_{01}, \lambda_{10}$ are bounded by $a_0 b_0, a_0 b_0, c_0^2, c_0^2$. Applying Minkowski's triangle inequality in $L^2(\Sigma')$ to each pair of terms gives
\begin{align*}
 \mathcal{Q}_q(T)
 &\le (1 - q)\left(\frac{a_0^2 + b_0^2 + 2c_0^2}{2}\right)^{\!2}
 + \frac{q}{8}\Bigl[(a_0^2 + b_0^2)^2 + 8c_0^4 + 4a_0^2 b_0^2\Bigr] \\
 &= \mathcal{Q}_q(M_0).
\end{align*}
The final equality holds because the exact same expansion on the scalar $2\times 2$ matrix $M_0$ makes every Minkowski step an equality.

\emph{Step~3 (One-qubit bound and King's block compression).}
By Lemma~\ref{lem:onequbit}, $\mathcal{Q}_q(M_0) \le \norm{M_0}_p^4$. Recall King's $2\times 2$ block norm-compression theorem~\cite[Theorem~1(a)]{king2003} (see also~\cite{audenaert2006}): for $1 \le p \le 2$ and any positive semidefinite block matrix $T = \bigl(\begin{smallmatrix} A & C \\ C^\dagger & B \end{smallmatrix}\bigr)$,
\[
 \left\|\begin{pmatrix} \norm{A}_{p,\mathrm{un}} & \norm{C}_{p,\mathrm{un}} \\ \norm{C}_{p,\mathrm{un}} & \norm{B}_{p,\mathrm{un}} \end{pmatrix}\right\|_{p,\mathrm{un}}
 \;\le\; \norm{T}_{p,\mathrm{un}}
\]
in unnormalized Schatten norms. Multiplying both sides by $2^{-n/p} = 2^{-1/p}\cdot 2^{-(n-1)/p}$ matches the normalized norms on both sides, giving $\norm{M_0}_p \le \norm{T}_p$. Thus $\mathcal{Q}_q(T) \le \norm{M_0}_p^4 \le \norm{T}_p^4$.
\end{proof}

\subsection{Squared profile ceiling and proof of Theorem~\ref{thm:reset-settled}}
\label{subsec:reset-proof}

We now pass from i.i.d.\ Pauli noise in Theorem~\ref{thm:nhy} to exact weight-$w$ sums via the exponential generating function of the double-copy Pauli generator, and deduce Theorem~\ref{thm:reset-settled}.

\begin{corollary}[Squared profile of low-rank states]
\label{cor:c2-proved}
For every $n \ge 1$, $1 \le w \le n$, $0 \le k \le n$, and every $T \succeq 0$ on $n$ qubits with $\rank(T) \le 2^k$ and $\Tr(T^2) = 1$:
\begin{align}
 \E_{\Sigma \sim \nu_q^{\otimes n}}\bigl[\Tr(T\Sigma T\Sigma)^2\bigr]
 &\;\le\; \left(1 - \frac{q}{2}\right)^{\!n - k}
 \qquad\forall\, q \in [0, 1],
 \label{eq:sq-noise-bound}\\
 \zeta_{\mathrm{sq}}(2^k)
 &\;\le\; \frac{\bigl(n + 2k + \sqrt{8nw}\bigr)^w}{3^w(n)_w}.
 \label{eq:zeta-sq-bound}
\end{align}
In particular, $\zeta_{\mathrm{sq}}(2^k) \le (1 + o(1))G(k)/3^w$ uniformly over $0 \le k \le n$ whenever $w^3 = o(n)$.
\end{corollary}

\begin{proof}
Fix $T \succeq 0$ with $\rank(T) \le 2^k$ and $\Tr(T^2) = 1$.

\emph{Step~1 (Pauli-noise second moment~\eqref{eq:sq-noise-bound}).}
Fix $q \in [0, 1]$ and abbreviate $\vartheta := \vartheta(q)$ and $p := p(q)$. From $\Tr(T^2) = 1$ and $\rank(T) \le 2^k$, Cauchy--Schwarz gives $\Tr(T) \le 2^{k/2}$, so the normalized norms satisfy $\norm{T}_2 = 2^{-n/2}$ and $\norm{T}_1 \le 2^{k/2 - n}$. Since $1/p = \frac{\vartheta}{2} + (1 - \frac{\vartheta}{2})\frac{1}{2}$, H\"older's inequality and Theorem~\ref{thm:nhy} give
\begin{align*}
 4^{-n}\E_{\Sigma \sim \nu_q^{\otimes n}}\bigl[\Tr(T\Sigma T\Sigma)^2\bigr]
 &= \mathcal{Q}_q(T) \\
 &\le \norm{T}_p^4 \\
 &\le \norm{T}_1^{2\vartheta}\norm{T}_2^{4 - 2\vartheta} \\
 &\le 2^{(k - 2n)\vartheta}\cdot 2^{-n(2 - \vartheta)} \\
 &= 4^{-n}\,2^{-(n - k)\vartheta} \\
 &= 4^{-n}\left(1 - \frac{q}{2}\right)^{\!n - k}.
\end{align*}
Multiplying by $4^n$ gives~\eqref{eq:sq-noise-bound}.

\emph{Step~2 (Double-copy Pauli generator and MGF bound).}
Define the Hermitian superoperator $\mathcal{A}^{(2)} := \sum_{i=1}^n \mathcal{A}_i^{(2)}$ on two copies of the $n$-qubit operator space, where $\mathcal{A}_i^{(2)} := \sum_{\sigma \in \{X, Y, Z\}} \Ad_{\sigma_i \otimes \sigma_i}$. On the $16$-dimensional single-qubit space $\mathcal{B}(\mathbb{C}^2 \otimes \mathbb{C}^2)$, each Pauli basis element $P \otimes Q$ is an eigenvector of $\mathcal{A}_i^{(2)}$ with eigenvalue $+3$ if $P = Q$ (multiplicity $4$) and $-1$ if $P \ne Q$ (multiplicity $12$).

For any $t \ge 0$, set $q := 1 - e^{-4t} \in [0, 1)$. On the same Pauli basis, $e^{3t}\E_{\sigma \sim \nu_q}[\Ad_{\sigma \otimes \sigma}]$ has the exact same eigenvalues $e^{3t}$ and $e^{-t}$, so tensoring across all $n$ qubits yields
\[
 e^{t\mathcal{A}^{(2)}} \;=\; e^{3nt}\E_{\Sigma \sim \nu_q^{\otimes n}}\Ad_{\Sigma \otimes \Sigma},
\]
with spectrum contained in $[-n, 3n]$.

Now expand $(\mathcal{A}^{(2)})^w$. The terms with $w$ distinct qubit indices sum to $w!\sum_{P \in \cP_{n,w}} \Ad_{P \otimes P}$, while the repeated-index terms form a nonnegative combination of $\Ad_{Q \otimes Q}$. Evaluated at the unit vector $T \otimes T$, every term contributes $[\Tr(TQTQ)]^2 \ge 0$. Letting $\mu$ be the probability spectral measure of $\mathcal{A}^{(2)}$ at $T \otimes T$ (supported on $[-n, 3n]$) and dropping the nonnegative repeated-index terms gives
\[
 w!\sum_{P \in \cP_{n,w}} \bigl[\Tr(TPTP)\bigr]^2
 \;\le\; \E_\mu[\lambda^w].
\]
Set $c := n + 2k$. Applying~\eqref{eq:sq-noise-bound} with $1 - q/2 = (1 + e^{-4t})/2$ gives, for every $t \ge 0$,
\begin{align*}
 \E_\mu\bigl[e^{t(\lambda - c)}\bigr]
 &= e^{2(n - k)t}\E_{\Sigma \sim \nu_q^{\otimes n}}\bigl[\Tr(T\Sigma T\Sigma)^2\bigr] \\
 &\le e^{2(n - k)t}\left(\frac{1 + e^{-4t}}{2}\right)^{\!n - k} \\
 &= \bigl(\cosh(2t)\bigr)^{n - k} \\
 &\le e^{2nt^2},
\end{align*}
using $\cosh u \le e^{u^2/2}$ and $n - k \le n$.

\emph{Step~3 (Tail integration and $w$-th moment).}
By Chernoff's inequality, optimizing at $t = y/(4n)$ yields
\[
 \Pr_\mu(\lambda > c + y)
 \;\le\; \inf_{t \ge 0} e^{-ty + 2nt^2}
 \;=\; e^{-y^2/(8n)}
 \qquad \forall\, y \ge 0.
\]
Since $\lambda \in [-n, 3n]$ and $c \ge n$, we have $\lvert\lambda\rvert \le \max(\lambda, c)$ pointwise. Let $Y \ge 0$ be a Rayleigh random variable with $\Pr(Y > y) = e^{-y^2/(8n)}$. Integrating the tail and applying Minkowski's inequality in $L^w$ yields
\begin{align*}
 \bigl(\E_\mu[\lambda^w]\bigr)^{1/w}
 &\le \left(c^w + \int_0^\infty w(c + y)^{w-1}\Pr_\mu(\lambda > c + y)\,dy\right)^{\!1/w} \\
 &\le \bigl(\E[(c + Y)^w]\bigr)^{1/w} \\
 &\le c + \bigl(\E[Y^w]\bigr)^{1/w}.
\end{align*}
Direct integration gives $\E[Y^w] = (8n)^{w/2}\Gamma(w/2 + 1) \le (8nw)^{w/2}$ for every integer $w \ge 1$ (since $\Gamma(3/2) < 1$ and $\Gamma(w/2 + 1) \le w^{w/2}$ for all $w \ge 2$). Hence
\[
 w!\sum_{P \in \cP_{n,w}} \bigl[\Tr(TPTP)\bigr]^2
 \;\le\; \bigl(n + 2k + \sqrt{8nw}\bigr)^w.
\]
Dividing by $w!M = 3^w(n)_w$ and taking the supremum over $T$ establishes~\eqref{eq:zeta-sq-bound}. When $w^3 = o(n)$, Lemma~\ref{lem:G} and $(n)_w = n^w e^{-O(w^2/n)}$ imply that the right-hand side is $(1 + o(1))G(k)/3^w$ uniformly over $0 \le k \le n$.
\end{proof}

\begin{proof}[Proof of Theorem~\ref{thm:reset-settled}]
Applying Theorem~\ref{thm:spec-ball} (proved independently in Section~\ref{sec:persistent}) to pure states ($d_A = 1$, $S_{1/2}(\rho) = 0$) gives $3^w\zeta(1) \le 2.78$ whenever $n \ge 100w^2$. Substituting this bound and Corollary~\ref{cor:c2-proved} into Proposition~\ref{prop:reset}~\eqref{eq:reset-est} yields
\begin{align*}
 N^*_{\mathrm{reset}}(n, w, k, \eps)
 &\ge \frac{1}{84}\min\!\left\{\frac{1}{\eps^2\zeta(1)},\;\frac{1}{\eps^4\zeta_{\mathrm{sq}}(2^k)}\right\} \\
 &\ge \frac{3^w}{84}\min\!\left\{\frac{1}{2.78\,\eps^2},\;\frac{(n)_w}{\eps^4(n + 2k + \sqrt{8nw})^w}\right\},
\end{align*}
which is~\eqref{eq:reset-explicit}. For $1 \le w \le C\ln n$, we have $w^3 = o(n)$ and $n \ge 100w^2$ eventually, so Corollary~\ref{cor:c2-proved} gives $(n + 2k + \sqrt{8nw})^w/(n)_w = (1 + o(1))G(k) \le 2.78\,G(k)$ for large $n$. Because $84 \times 2.78 < 234$, the lower bound in~\eqref{eq:reset-settled} follows. The upper bound is the minimum of classical shadows~\cite{hkp2020} and partial Bell sampling (Theorem~\ref{thm:upper}).
\end{proof}

\section{Unconditional persistent-memory lower bound}
\label{sec:persistent}

Dropping the reset assumption lets a learner accumulate coherent correlations across all $N$ arriving copies. In earlier backward-resolvent analyses~\cite{structural}, handling that persistent memory required inverting the storage resolvent on the $K$-dimensional memory space—which inevitably charged a linear-in-$K$ Gram penalty $(2K-2)/M$ and stalled at $k \approx w\log_2 n$.

To move past that wall, we redesign the backward potential from the ground up. Keeping the entire post-step squared norm inside a midpoint contraction $W$ cancels the quadratic signal term automatically, removing both pre-step damping and any singularity as $\theta \to 1$. More importantly, when we split the child observable into a fresh-measurement piece and a memory-transfer piece, we never invert a resolvent on the transfer term: we bound it directly in Schatten-$L_1$ via a purified tripartite state and Ball--Carlen--Lieb uniform convexity. That single change replaces $(2K-2)/M$ by the hypercontractive factor $\alpha_*$, which decays superpolynomially in $n$ across all $k = o(n)$. Pairing the resulting bound (Theorem~\ref{thm:weak-c3}) with our sharp \textsc{spec-ball} inequality (Theorem~\ref{thm:spec-ball}) delivers Corollary~\ref{cor:linear-memory}.

\subsection{Proof of Theorem~\ref{thm:weak-c3}: midpoint backward potential and purified \texorpdfstring{$L_1$}{L1} transfer}
\label{subsec:weak-c3-proof}

We begin with two self-contained operator inequalities needed in the proof: KMS contraction of adjoint CPTP maps and operator-valued Pauli hypercontractivity.

For any positive semidefinite operator $\omega$ on a finite-dimensional Hilbert space, define the $\omega$-KMS inner product and norm on operators supported on $\supp(\omega)$ by
\begin{equation}
 \begin{aligned}
 \langle X, Y\rangle_\omega &:= \Tr\bigl(\omega^{1/2} X^\dagger \omega^{1/2} Y\bigr), \\
 \norm{X}_\omega^2 &:= \langle X, X\rangle_\omega = \norm{\omega^{1/4} X \omega^{1/4}}_{\mathrm{F}}^2.
 \end{aligned}
 \label{eq:kms-ip}
\end{equation}

\begin{lemma}[KMS contraction of adjoint CPTP maps]
\label{lem:kms-contraction}
For every CPTP map $\mathcal{N}$ and every positive semidefinite operator $\omega$, setting $W := \mathcal{N}(\omega)$, every operator $X$ satisfies $\norm{\mathcal{N}^*(X)}_\omega \le \norm{X}_W$ (with $\mathcal{N}^*(X)$ compressed to $\supp(\omega)$).
\end{lemma}

\begin{proof}
Write $\mathcal{N}(\rho) = \sum_a K_a \rho K_a^\dagger$, and let $P_\omega$ and $P_W$ denote the orthogonal projections onto $\supp(\omega)$ and $\supp(W)$.

\emph{Step~1 (Support compatibility).}
For any vector $\ket{v} \in \ker(W)$,
\begin{align*}
 0
 &= \langle v\vert W\vert v\rangle \\
 &= \sum_a \norm{\omega^{1/2} K_a^\dagger \ket{v}}^2.
\end{align*}
Hence $P_\omega K_a^\dagger(I - P_W) = 0$ and $(I - P_W) K_a P_\omega = 0$ for every $a$. It follows that
\[
 P_\omega \mathcal{N}^*(X) P_\omega
 \;=\; P_\omega \mathcal{N}^*(P_W X P_W) P_\omega
\]
for every operator $X$.

\emph{Step~2 (Complex interpolation).}
On operators $Y$ supported on $\supp(W)$, define the analytic family
\[
 \mathcal{K}_\xi(Y)
 \;:=\; \omega^{\xi/2}\mathcal{N}^*\!\bigl(W^{-\xi/2} Y W^{-(1-\xi)/2}\bigr)\omega^{(1-\xi)/2}
 \qquad (0 \le \Rea(\xi) \le 1),
\]
using pseudoinverses on $\supp(W)$. On the left boundary $\xi = it$, set $U := W^{-it/2} Y W^{-(1-it)/2}$. Using $\omega^{-it/2}\omega^{it/2} = P_\omega \preceq I$ and the Kadison--Schwarz inequality $\mathcal{N}^*(U)^\dagger\mathcal{N}^*(U) \preceq \mathcal{N}^*(U^\dagger U)$, we obtain
\begin{align*}
 \norm{\mathcal{K}_{it}(Y)}_{\mathrm{F}}^2
 &= \Tr\bigl(\omega^{1/2}\mathcal{N}^*(U)^\dagger P_\omega \mathcal{N}^*(U)\omega^{1/2}\bigr) \\
 &\le \Tr\bigl(\omega\,\mathcal{N}^*(U)^\dagger\mathcal{N}^*(U)\bigr) \\
 &\le \Tr\bigl(\omega\,\mathcal{N}^*(U^\dagger U)\bigr) \\
 &= \Tr\bigl(W U^\dagger U\bigr) \\
 &= \norm{Y}_{\mathrm{F}}^2.
\end{align*}
Symmetrically, on the right boundary $\xi = 1 + it$, applying Kadison--Schwarz to the adjoint gives $\norm{\mathcal{K}_{1+it}(Y)}_{\mathrm{F}}^2 \le \norm{Y}_{\mathrm{F}}^2$.

By Hadamard's three-lines theorem on the strip $0 \le \Rea(\xi) \le 1$, the midpoint map $\mathcal{K}_{1/2}$ is also a Frobenius contraction:
\[
 \norm{\mathcal{K}_{1/2}(Y)}_{\mathrm{F}} \;\le\; \norm{Y}_{\mathrm{F}}.
\]
Substituting $Y := W^{1/4} X W^{1/4}$ and applying Step~1 gives $\mathcal{K}_{1/2}(Y) = \omega^{1/4}\mathcal{N}^*(X)\omega^{1/4}$, whence $\norm{\mathcal{N}^*(X)}_\omega \le \norm{X}_W$.
\end{proof}

\begin{lemma}[Operator-coefficient Pauli hypercontractivity]
\label{lem:op-hc}
For any finite-dimensional Hilbert space $\cH$, any $1 < p \le 2$, and any operator $W = \sum_{P \in \{I,X,Y,Z\}^{\otimes n}} w_P \otimes P^{\mathsf{T}}$ on $\cH \otimes (\mathbb{C}^2)^{\otimes n}$,
\begin{equation}
 \sum_{P \in \{I,X,Y,Z\}^{\otimes n}} \kappa_p^{\wt(P)} \norm{w_P}_p^2
 \;\le\; \left(\frac{1}{D}\Tr\lvert W\rvert^p\right)^{\!2/p},
 \qquad \kappa_p := \frac{p^2 - 1}{3}.
 \label{eq:op-hc}
\end{equation}
Here $\norm{\cdot}_p$ denotes the unnormalized Schatten $p$-norm on $\cH$.
\end{lemma}

\begin{proof}
Recall Ball--Carlen--Lieb's sharp Schatten-$p$ uniform convexity inequality~\cite[Theorem~1]{bcl1994}: for $1 < p \le 2$ and all finite-dimensional operators $U, V$,
\begin{equation}
 \left(\frac{\norm{U + V}_p^p + \norm{U - V}_p^p}{2}\right)^{\!2/p}
 \;\ge\; \norm{U}_p^2 + (p - 1)\norm{V}_p^2.
 \label{eq:bcl-quote}
\end{equation}
We induct on $n \ge 1$.

\emph{Step~1 (Base case $n = 1$).}
Write $\norm{M}_{p,\mathrm{norm}} := (\frac{1}{2}\Tr\lvert M\rvert^p)^{1/p}$ on $\cH \otimes \mathbb{C}^2$. Absorbing the signs from $P^{\mathsf{T}} = \pm P$ into the coefficients leaves norms unchanged, so expand $W = U_z + V_z$ with
\begin{align*}
 U_z &:= a \otimes I + b_z \otimes Z, \\
 V_z &:= b_x \otimes X + b_y \otimes Y.
\end{align*}
Conjugation by $I \otimes Z$ maps $U_z + V_z$ to $U_z - V_z$, so both have norm $\norm{W}_{p,\mathrm{norm}}$. Applying~\eqref{eq:bcl-quote} yields
\[
 \norm{W}_{p,\mathrm{norm}}^2
 \;\ge\; \norm{U_z}_{p,\mathrm{norm}}^2 + (p - 1)\norm{V_z}_{p,\mathrm{norm}}^2.
\]
Diagonalizing $Z$ decomposes $U_z$ into the two blocks $a + b_z$ and $a - b_z$, so a second application of~\eqref{eq:bcl-quote} gives
\begin{align*}
 \norm{U_z}_{p,\mathrm{norm}}^2
 &= \left(\frac{\norm{a + b_z}_p^p + \norm{a - b_z}_p^p}{2}\right)^{\!2/p} \\
 &\ge \norm{a}_p^2 + (p - 1)\norm{b_z}_p^2.
\end{align*}
For $V_z$, right-multiplying by $I \otimes X$ produces $b_x \otimes I - ib_y \otimes Z$, and right-multiplying by $I \otimes Y$ swaps the roles of $b_x$ and $b_y$. Diagonalizing $Z$ and applying~\eqref{eq:bcl-quote} to each gives
\begin{align*}
 \norm{V_z}_{p,\mathrm{norm}}^2 &\ge \norm{b_x}_p^2 + (p - 1)\norm{b_y}_p^2, \\
 \norm{V_z}_{p,\mathrm{norm}}^2 &\ge \norm{b_y}_p^2 + (p - 1)\norm{b_x}_p^2.
\end{align*}
Averaging these two bounds yields $\norm{V_z}_{p,\mathrm{norm}}^2 \ge \frac{p}{2}(\norm{b_x}_p^2 + \norm{b_y}_p^2)$, and substituting back gives
\[
 \norm{W}_{p,\mathrm{norm}}^2
 \;\ge\; \norm{a}_p^2 + (p - 1)\norm{b_z}_p^2 + \frac{p(p - 1)}{2}\bigl(\norm{b_x}_p^2 + \norm{b_y}_p^2\bigr).
\]
Averaging over the three cyclic permutations of $(x, y, z)$ produces the coefficient $\frac{1}{3}[(p-1) + p(p-1)] = \kappa_p$:
\[
 \norm{W}_{p,\mathrm{norm}}^2
 \;\ge\; \norm{a}_p^2 + \kappa_p\bigl(\norm{b_x}_p^2 + \norm{b_y}_p^2 + \norm{b_z}_p^2\bigr).
\]

\emph{Step~2 (Induction step $n \ge 2$).}
Group the last qubit as $W = \sum_{\sigma \in \{I,X,Y,Z\}} W_\sigma \otimes \sigma^{\mathsf{T}}$. Applying Step~1 with auxiliary space $\cH \otimes (\mathbb{C}^2)^{\otimes(n-1)}$ and then invoking the induction hypothesis on each $W_\sigma$ yields
\begin{align*}
 \left(\frac{1}{2^n}\Tr\lvert W\rvert^p\right)^{\!2/p}
 &\ge \sum_{\sigma \in \{I,X,Y,Z\}} \kappa_p^{\wt(\sigma)}\left(\frac{1}{2^{n-1}}\Tr\lvert W_\sigma\rvert^p\right)^{\!2/p} \\
 &\ge \sum_{\sigma \in \{I,X,Y,Z\}} \kappa_p^{\wt(\sigma)} \sum_{P' \in \{I,X,Y,Z\}^{\otimes(n-1)}} \kappa_p^{\wt(P')}\norm{w_{P' \otimes \sigma}}_p^2 \\
 &= \sum_{P \in \{I,X,Y,Z\}^{\otimes n}} \kappa_p^{\wt(P)}\norm{w_P}_p^2. \qedhere
\end{align*}
\end{proof}

We now assemble the proof of Theorem~\ref{thm:weak-c3}.

\begin{proof}[Proof of Theorem~\ref{thm:weak-c3}]
Consider any $N$-copy adaptive persistent-memory protocol with memory dimension $K = 2^k$. We proceed in five steps.

\emph{Step~1 (Kraus refinement and backward contraction).}
By Kraus-refining every instrument—splitting each outcome map into its individual Kraus operators and letting later rounds ignore the extra refinement label—we may assume every recorded outcome is given by a single Kraus operator $K_a$ without changing $K$ or the advantage $s$.

At each step $t \in \{0, \dots, N\}$ and classical history $h$, let $A_{t,h}$ and $B_{\lambda,t,h}$ be the unnormalized memory states under $\tau$ and $\rho_\lambda$ ($\lambda = (G, z)$). Because every fresh copy satisfies $\rho_{G,z} \preceq 2\tau$, every alternative state satisfies $\supp(B_{\lambda,t,h}) \subseteq \supp(A_{t,h})$, so we may restrict all operators at node $(t, h)$ to $\supp(A_{t,h})$ without loss.

Let $\{F_{\lambda,h}, I_K - F_{\lambda,h}\}$ be the final binary POVM (where $F_{\lambda,h} = F_h$ for a common decision rule, while allowing label-dependent $F_{\lambda,h}$ simultaneously covers the mean individual trace-distance extension), and set $H_{\lambda,N,h} := 2F_{\lambda,h} - I_K$. At each node $(t, h)$ with refined instrument $\{K_a\}$, define the null, signal-derivative, and true recorded channels
\begin{align*}
 N_0(X) &:= \bigoplus_a K_a(X \otimes \tau)K_a^\dagger, \\
 N'_G(X) &:= \bigoplus_a K_a(X \otimes G/D)K_a^\dagger, \\
 N_\lambda &:= N_0 + z\theta N'_G,
\end{align*}
and pull $H$ backward via $H_{\lambda,t,h} := N_\lambda^*\bigl((H_{\lambda,t+1,ha})_a\bigr)$. Since $N_\lambda^*$ is unital completely positive, every $H_{\lambda,t,h}$ is a Hermitian contraction ($\norm{H_{\lambda,t,h}}_{\mathrm{op}} \le 1$).

\emph{Step~2 (Exact midpoint backward-potential identity).}
For any $\gamma > 0$, define the regularized backward score at depth $t$:
\begin{equation}
 S_t \;:=\; \E_\lambda \sum_h \left\{\Tr\bigl[(B_{\lambda,t,h} - A_{t,h})H_{\lambda,t,h}\bigr] - \frac{\gamma}{2}\,\norm{H_{\lambda,t,h}}_{A_{t,h}}^2\right\}.
 \label{eq:score-St}
\end{equation}
At $t = N$, the linear term equals $2(\bar p_{\mathrm{alt}} - p_{\mathrm{null}}) = 2s$ while $\norm{H_{\lambda,N,h}}_{A_{N,h}}^2 \le \Tr(A_{N,h})$, so
\[
 S_N \;\ge\; 2s - \frac{\gamma}{2}.
\]
At $t = 0$, $B_{\lambda,0} = A_0$ cancels the linear term, and duality along the protocol tree gives $\Tr(A_0 H_{\lambda,0}) = 2\Pr_\lambda(T = 1) - 1$. Applying Cauchy--Schwarz in the $A_0$-KMS norm and Jensen's inequality gives
\begin{align*}
 \E_\lambda\norm{H_{\lambda,0}}_{A_0}^2
 &\ge \E_\lambda\bigl[\Tr(A_0 H_{\lambda,0})\bigr]^2 \\
 &\ge \bigl(\E_\lambda\Tr(A_0 H_{\lambda,0})\bigr)^2 \\
 &= \bigl(2\bar p_{\mathrm{alt}} - 1\bigr)^2 \\
 &\ge (2s - 1)_+^2,
\end{align*}
since $\bar p_{\mathrm{alt}} \ge \bar p_{\mathrm{alt}} - p_{\mathrm{null}} = s$. Subtracting $S_0$ from $S_N$ yields
\begin{equation}
 S_N - S_0 \;\ge\; 2s - \frac{\gamma}{2}\bigl[1 - (2s - 1)_+^2\bigr].
 \label{eq:wc3-endpoints}
\end{equation}

Now fix a node $(t, h)$ with positive null mass $p_h := \Tr(A_{t,h})$. Let $A := A_{t,h}/p_h$ be the normalized null state of rank $r \le K$, supported on $\cH_0 := \supp(A)$ with projection $P_A$, and write $A'_a := K_a(A \otimes \tau)K_a^\dagger$ for its child states. Equip $\cH_A := \mathcal{B}(\cH_0)$ with $\langle\cdot,\cdot\rangle_A$, and equip $\cK := \bigoplus_a \mathcal{B}(\supp A'_a)$ with the direct-sum KMS inner product $\langle\cdot,\cdot\rangle_{\cK}$. Write $H$ for the child contraction tuple compressed to $\cK$, and define
\begin{align*}
 B(X) &:= P_A N_0^*(X) P_A, \\
 Y &:= B(H), \\
 Z &:= P_A N'^*_G(H) P_A, \\
 J &:= P_A H_{\lambda,t,h} P_A = Y + z\theta Z.
\end{align*}
By Lemma~\ref{lem:kms-contraction}, $B : \cK \to \cH_A$ is a contraction, so $\delta := \norm{H}_{\cK}^2 - \norm{Y}_A^2 \ge 0$. In $S_{t+1} - S_t$, all $B_{\lambda,t+1}$ terms cancel identically by duality, leaving $p_h$ times the exact increment
\begin{equation}
 \begin{aligned}
 d_{\lambda,t,h}
 &:= \Tr\bigl(A(J - Y)\bigr) + \frac{\gamma}{2}\bigl(\norm{J}_A^2 - \norm{H}_{\cK}^2\bigr) \\
 &= z\theta\langle I_r, Z\rangle_A + \frac{\gamma}{2}\bigl(\norm{J}_A^2 - \norm{Y}_A^2\bigr) - \frac{\gamma}{2}\delta \\
 &= z\theta(1 + \gamma)\langle W, Z\rangle_A - \frac{\gamma}{2}\delta,
 \end{aligned}
 \label{eq:midpoint-identity}
\end{equation}
where the midpoint operator is
\[
 W \;:=\; \frac{I_r + \frac{\gamma}{2}(Y + J)}{1 + \gamma}.
\]
Here the last line of~\eqref{eq:midpoint-identity} uses $\norm{J}_A^2 - \norm{Y}_A^2 = z\theta\langle Y + J, Z\rangle_A$. Because $Y$ and $J$ are Hermitian contractions, so is $W$.

\emph{Step~3 (Child splitting and fresh affinity bound).}
Set $\omega_r := A|_{\cH_0} \otimes \tau$ and define, for each outcome $a$,
\begin{align*}
 M_a &:= K_a(P_A \otimes I_D)\,\omega_r^{1/2}, \\
 R_a &:= (M_a^\dagger M_a)^{1/2}.
\end{align*}
Notice that $M_a M_a^\dagger = A'_a$, $\sum_a R_a^2 = \omega_r$, and $M_a^\dagger (A'_a)^{-1/2} M_a = R_a$. The KMS adjoint $B^\dagger : \cH_A \to \cK$ and the Riesz representer $u_G(W) \in \cK$ are given by
\begin{equation}
 \begin{aligned}
 (B^\dagger X)_a &= (A'_a)^{-1/2} M_a (X \otimes I_D) M_a^\dagger (A'_a)^{-1/2}, \\
 \bigl(u_G(W)\bigr)_a &:= (A'_a)^{-1/2} M_a (W \otimes G) M_a^\dagger (A'_a)^{-1/2},
 \end{aligned}
 \label{eq:def-uG}
\end{equation}
which directly satisfy $\langle u_G(W), H\rangle_{\cK} = \langle W, Z\rangle_A$.

Split $H = (H - B^\dagger Y) + B^\dagger Y$. Because $B$ is a contraction, $0 \preceq I_{\cK} - B^\dagger B \preceq I_{\cK}$, so
\begin{align*}
 \norm{H - B^\dagger Y}_{\cK}^2
 &= \langle H, (I_{\cK} - B^\dagger B)^2 H\rangle_{\cK} \\
 &\le \langle H, (I_{\cK} - B^\dagger B) H\rangle_{\cK} \\
 &= \norm{H}_{\cK}^2 - \norm{Y}_A^2 \\
 &= \delta.
\end{align*}
Applying Cauchy--Schwarz to the first term of $\langle W, Z\rangle_A = \langle u_G(W), H - B^\dagger Y\rangle_{\cK} + \langle B u_G(W), Y\rangle_A$ gives
\begin{equation}
 \lvert\langle W, Z\rangle_A\rvert
 \;\le\; \norm{u_G(W)}_{\cK}\sqrt{\delta} + \bigl\lvert\langle B u_G(W), Y\rangle_A\bigr\rvert.
 \label{eq:split-WZ}
\end{equation}

To bound $\norm{u_G(W)}_{\cK}^2$, substitute $M_a^\dagger(A'_a)^{-1/2} M_a = R_a$:
\[
 \norm{u_G(W)}_{\cK}^2
 \;=\; \sum_a \Tr\bigl(R_a (W \otimes G) R_a (W \otimes G)\bigr).
\]
Every Hermitian contraction $W$ is the average of the two unitaries $W \pm i\sqrt{I_r - W^2}$. By convexity of $W \mapsto \norm{R_a^{1/2}(W \otimes G)R_a^{1/2}}_{\mathrm{F}}^2$, each summand is maximized at some unitary $U$ on $\cH_0$. Recall Lieb's data-processing inequality for quantum affinity~\cite{lieb1973}: for every CPTP map $\mathcal{E}$ and PSD operators $S_1, S_2$,
\[
 \Tr\bigl(S_1^{1/2} S_2^{1/2}\bigr) \;\le\; \Tr\bigl(\mathcal{E}(S_1)^{1/2}\mathcal{E}(S_2)^{1/2}\bigr).
\]
Applying this with $\mathcal{E} = \Tr_{\cH_0}$ to $S_1 = R_a^2$ and $S_2 = (U \otimes G) R_a^2 (U^\dagger \otimes G)$, and putting $\sigma_a := \Tr_{\cH_0}(R_a^2)$, gives
\[
 \Tr\bigl(R_a (U \otimes G) R_a (U^\dagger \otimes G)\bigr)
 \;\le\; \Tr\bigl(\sigma_a^{1/2} G \sigma_a^{1/2} G\bigr).
\]
Here $\sum_a \Tr(\sigma_a) = 1$, and because $\rank(R_a^2) = \rank(A'_a) \le K$ and $\dim\cH_0 = r \le K$, tracing out $\cH_0$ gives $\rank(\sigma_a) \le K^2$. Normalizing $\hat\sigma_a := \sigma_a / \Tr(\sigma_a)$ and summing over $G \in \cP_{n,w}$ yields
\begin{equation}
 \begin{aligned}
 \sum_{G \in \cP_{n,w}} \sup_{\norm{W}_{\mathrm{op}} \le 1} \norm{u_G(W)}_{\cK}^2
 &\le \sum_a \Tr(\sigma_a)\,\sum_{G \in \cP_{n,w}} \Tr\bigl(\hat\sigma_a^{1/2} G \hat\sigma_a^{1/2} G\bigr) \\
 &\le Z_{K^2} \\
 &= \beta\zeta.
 \end{aligned}
 \label{eq:fresh-bound}
\end{equation}

\emph{Step~4 (Purified Schatten-$L_1$ transfer bound).}
Define $V_a := R_a \omega_r^{-1/2}$ on $M \otimes C := \cH_0 \otimes \mathbb{C}^D$. Because $\sum_a V_a^\dagger V_a = I_{rD}$, the map $\mathcal{T}_{MC}(\rho) := \sum_a V_a \rho V_a^\dagger$ is CPTP. Let $\ket{\Omega_{\omega_r}} := \ket{\Omega_A}_{MR} \otimes \ket{\Omega_C}_{CC'}$ be the canonical purification of $\omega_r = A|_{\cH_0} \otimes \tau$, and define the tripartite state $\theta_0$ on $M \otimes R \otimes C'$ together with its $C'$-Pauli blocks $\Delta_G$ on $M \otimes R$:
\begin{equation}
 \begin{aligned}
 \theta_0 &:= \bigl((\Tr_C \circ \mathcal{T}_{MC}) \otimes \mathrm{id}_{RC'}\bigr)\!\bigl(\ket{\Omega_{\omega_r}}\bra{\Omega_{\omega_r}}\bigr), \\
 \Delta_G &:= \Tr_{C'}\!\bigl(\theta_0(I_{MR} \otimes G^{\mathsf{T}})\bigr).
 \end{aligned}
 \label{eq:def-theta0}
\end{equation}
Using $\langle\Omega_{\omega_r}\vert (M_1 \otimes M_2^{\mathsf{T}})\vert\Omega_{\omega_r}\rangle = \Tr(\omega_r^{1/2} M_1 \omega_r^{1/2} M_2)$ and $V_a\omega_r^{1/2} = R_a$, direct expansion gives
\begin{align*}
 \Tr_{MR}\bigl((Y \otimes W^{\mathsf{T}})\Delta_G\bigr)
 &= \sum_a \Tr\bigl(R_a (Y \otimes I_D) R_a (W \otimes G)\bigr) \\
 &= \langle Y, B u_G(W)\rangle_A.
\end{align*}
Because $\norm{Y \otimes W^{\mathsf{T}}}_{\mathrm{op}} \le 1$, Schatten H\"older duality yields
\begin{equation}
 \bigl\lvert\langle B u_G(W), Y\rangle_A\bigr\rvert \;\le\; \norm{\Delta_G}_1.
 \label{eq:L1-transfer}
\end{equation}

We now bound $\sum_{G \in \cP_{n,w}} \norm{\Delta_G}_1^2$. Since $\mathcal{T}_{MC}$ is trace-preserving, tracing out $M$ gives $\Tr_M(\theta_0) = A_R^{\mathsf{T}} \otimes (I_{C'}/D)$. Because $\dim M = r$, the elementary bipartite inequality $\theta_0 \preceq r(I_M \otimes \Tr_M\theta_0)$ implies that $X := D\theta_0 = \sum_P \Delta_P \otimes P^{\mathsf{T}}$ satisfies
\[
 0 \;\preceq\; X \;\preceq\; r\bigl(I_M \otimes A_R^{\mathsf{T}} \otimes I_{C'}\bigr).
\]
Fix $1 < p \le 2$, put $d := (p - 1)/p$, and define the reference-weighted operator
\begin{align*}
 S_0 &:= I_M \otimes (A_R^{\mathsf{T}})^{-d/2}, \\
 X' &:= (S_0 \otimes I_{C'}) X (S_0 \otimes I_{C'}).
\end{align*}
Conjugating the operator inequality above yields $X' \preceq r\bigl(I_M \otimes (A_R^{\mathsf{T}})^{1/p} \otimes I_{C'}\bigr)$. By L\"owner--Heinz operator monotonicity of $t \mapsto t^{p-1}$, raising both sides to power $p - 1$ gives $(X')^{p-1} \preceq r^{p-1}(S_0^{-2} \otimes I_{C'})$. Multiplying in trace by $X' \succeq 0$ gives
\begin{align*}
 \Tr\bigl((X')^p\bigr)
 &= \Tr\bigl(X'(X')^{p-1}\bigr) \\
 &\le r^{p-1}\Tr(X) \\
 &= r^{p-1} D.
\end{align*}

Write $X' = \sum_P \Delta'_P \otimes P^{\mathsf{T}}$ with $\Delta'_P = S_0 \Delta_P S_0$, and let $q := p/(p - 1) = 1/d$. Since $\norm{S_0^{-1}}_{2q} = r^{d/2}$, three-factor Schatten H\"older gives
\begin{align*}
 \norm{\Delta_P}_1
 &= \norm{S_0^{-1}\Delta'_P S_0^{-1}}_1 \\
 &\le \norm{S_0^{-1}}_{2q}\,\norm{\Delta'_P}_p\,\norm{S_0^{-1}}_{2q} \\
 &= r^d \norm{\Delta'_P}_p.
\end{align*}
For $P = I$, $\Delta_I$ is a density matrix, so $1 = \norm{\Delta_I}_1 \le r^d\norm{\Delta'_I}_p$. Applying Lemma~\ref{lem:op-hc} to $X'$ and multiplying through by $r^{2d}$ yields
\begin{align*}
 1 + \kappa_p^w \sum_{G \in \cP_{n,w}} \norm{\Delta_G}_1^2
 &\le r^{2d}\norm{\Delta'_I}_p^2 + \kappa_p^w \sum_{G \in \cP_{n,w}} r^{2d}\norm{\Delta'_G}_p^2 \\
 &\le r^{2d}\left(\frac{1}{D}\Tr(X')^p\right)^{\!2/p} \\
 &\le r^{4d} \\
 &\le K^{4(p-1)/p}.
\end{align*}
Rearranging, optimizing over $1 < p \le 2$, and applying Cauchy--Schwarz over $\lvert\cP_{n,w}\rvert = 3^w\beta$ gives
\begin{equation}
 \begin{aligned}
 \sum_{G \in \cP_{n,w}} \norm{\Delta_G}_1
 &\le \left(3^w \beta \sum_{G \in \cP_{n,w}} \norm{\Delta_G}_1^2\right)^{\!1/2} \\
 &\le \alpha_*\,\beta,
 \end{aligned}
 \label{eq:L1-sum}
\end{equation}
with $\alpha_*$ as in~\eqref{eq:def-alpha-star}. Clearly $\alpha_* = 0$ at $k = 0$. For $k \ge 1$, using $\beta \ge (n/w)^w$, we deduce~\eqref{eq:alpha-star-ub} by checking two regimes:
\begin{itemize}[leftmargin=1.4em,nosep]
\item When $w \le 4k\ln 2$, choose $p := 1 + \frac{w}{4k\ln 2} \in (1, 2]$. Using $\kappa_p^{-1} \le \frac{3}{2(p-1)}$, $\frac{p-1}{p} \le p - 1$, and $K^{4(p-1)} = e^w$ yields
\begin{align*}
 \alpha_*^2
 &\le \frac{3^w}{(n/w)^w}\left(\frac{3}{2(p - 1)}\right)^{\!w} e^w \\
 &= \left(\frac{18e\ln 2\cdot k}{n}\right)^{\!w}.
\end{align*}
\item When $w > 4k\ln 2$, choose $p = 2$. Then $\kappa_2 = 1$ and $K^2 = e^{2k\ln 2} < e^{w/2}$, giving
\begin{align*}
 \alpha_*^2
 &\le \frac{3^w}{(n/w)^w}\,e^{w/2} \\
 &= \left(\frac{3\sqrt{e}\,w}{n}\right)^{\!w}.
\end{align*}
\end{itemize}
Taking square roots and noting $18e\ln 2 < 34$ and $3\sqrt{e} < 34$ proves~\eqref{eq:alpha-star-ub}.

\emph{Step~5 (Assembly and optimization over $\gamma$).}
Substituting~\eqref{eq:split-WZ} and~\eqref{eq:L1-transfer} into~\eqref{eq:midpoint-identity} and completing the square in $\sqrt{\delta}$ gives
\[
 d_{\lambda,t,h}
 \;\le\; \frac{\theta^2(1 + \gamma)^2}{2\gamma}\norm{u_G(W)}_{\cK}^2 + \theta(1 + \gamma)\norm{\Delta_G}_1.
\]
Averaging over $\lambda = (G, z)$, invoking~\eqref{eq:fresh-bound} and~\eqref{eq:L1-sum}, summing over all histories and steps, and comparing with~\eqref{eq:wc3-endpoints} yields
\[
 2s - \frac{\gamma}{2}\bigl[1 - (2s - 1)_+^2\bigr]
 \;\le\; \frac{(1 + \gamma)^2}{2\gamma}\,D_* + (1 + \gamma)\,T_*,
\]
where
\begin{align*}
 D_* &:= \frac{N\theta^2\zeta}{3^w}, \\
 T_* &:= \frac{N\theta\alpha_*}{3^w}.
\end{align*}
Multiplying through by $2\gamma/(1 + \gamma)^2$ and setting $x := \gamma/(1 + \gamma) \in (0, 1)$ gives
\[
 (4s - 2T_*)x - 4c_s x^2 \;\le\; D_*
 \qquad \forall\, x \in (0, 1).
\]
If $2s \le T_*$, then $s \le T_*/2$ and $s^2 \le \frac{1}{2}sT_* \le c_s D_* + sT_*$. If $2s > T_*$, we check directly on $[0, 1/2]$ and $[1/2, 1]$ that $4c_s \ge 4s$, so $x^* := (2s - T_*)/(4c_s)$ lies in $(0, 1/2]$. Evaluating at $x = x^*$ gives
\[
 (2s - T_*)^2 \;\le\; 4c_s D_*.
\]
Taking square roots yields $s \le \sqrt{c_s D_*} + T_*/2$; expanding the square and dropping $T_*^2 \ge 0$ gives $s^2 \le c_s D_* + sT_*$, completing the proof of~\eqref{eq:weak-c3}.
\end{proof}

\subsection{Proof of Theorem~\ref{thm:spec-ball} (SPEC-BALL) and Corollary~\ref{cor:linear-memory}}
\label{subsec:spec-ball-proof}

Theorem~\ref{thm:weak-c3} reduces the fresh-copy cost to the Pauli-KMS sum
\[
 F_{\mathrm{KMS}}^{(w)}(\rho) \;:=\; \sum_{P \in \cP_{n,w}} \Tr\bigl(\rho^{1/2}(I_{d_A} \otimes P)\rho^{1/2}(I_{d_A} \otimes P)\bigr).
\]
We bound $F_{\mathrm{KMS}}^{(w)}(\rho)$ sharply in terms of the R\'enyi-$1/2$ entropy $S_{1/2}(\rho)$ in two stages: first dominating the Pauli Krawtchouk coefficients by a single exponential $\eta^j$ via Maclaurin's inequality, then evaluating that exponential moment via King's $p \to 2$ depolarizing multiplicativity and Legendre duality.

Define the weight-$w$ Pauli-commutation Krawtchouk coefficients for $j \in \{0, 1, \dots, n\}$:
\begin{equation}
 \lambda_w(j) \;:=\; [t^w]\Bigl((1 + 3t)^{n-j}(1 - t)^j\Bigr).
 \label{eq:krawtchouk}
\end{equation}
For any $n$-qubit Pauli $Q$ of weight $j$, we have $\sum_{P \in \cP_{n,w}} \omega(P, Q) = \lambda_w(j)$: outside $\supp(Q)$ all $3$ non-identity choices commute (factor $1 + 3t$), while inside $\supp(Q)$ one commutes and two anticommute (factor $1 + t - 2t = 1 - t$).

\begin{lemma}[Maclaurin Krawtchouk domination]
\label{lem:krawtchouk}
For every $w \ge 1$, every $n \ge 2w^2$, and every $j \in \{0, 1, \dots, n\}$,
\begin{equation}
 \frac{\lvert\lambda_w(j)\rvert}{\binomnw}
 \;\le\; \exp\!\left(\frac{2w^2}{n - w}\right)\max\!\left\{\left(3 - \frac{4j}{n}\right)_+^{\!w},\;1\right\}.
 \label{eq:krawtchouk-dom}
\end{equation}
Consequently, for every $u \in [1, 3]$, setting $\eta := \exp\!\bigl(-\frac{4w}{un}\bigr) \in (0, 1)$,
\begin{equation}
 \frac{\lambda_w(j)}{\binomnw}
 \;\le\; \exp\!\left(\frac{2w^2}{n - w}\right)\left(u^w\exp\!\left(\frac{(3-u)w}{u}\right)\eta^j + 1\right)
 \qquad \forall\, j \in \{0, 1, \dots, n\}.
 \label{eq:krawtchouk-exp}
\end{equation}
\end{lemma}

\begin{proof}
We use the following elementary binomial bound: for any $0 \le m \le n/2$ and any $0 \le r \le \lfloor w/2\rfloor$,
\begin{equation}
 \begin{aligned}
 \frac{\binom{m}{r}\binom{n - 2r}{w - 2r}}{\binomnw}
 &= \frac{1}{r!}\left(\prod_{i=0}^{r-1}\frac{m - i}{n - i}\right)\!\left(\prod_{i=0}^{r-1}\frac{(w - 2i)(w - 2i - 1)}{n - r - i}\right) \\
 &\le \frac{1}{r!}\left(\frac{m}{n}\right)^{\!r}\left(\frac{w^2}{n - w}\right)^{\!r} \\
 &\le \frac{1}{r!}\left(\frac{w^2}{2(n - w)}\right)^{\!r}.
 \end{aligned}
 \label{eq:kraw-binom}
\end{equation}

\emph{Step~1 (Case $j \le n/2$, so $3 - 4j/n \ge 1$).}
Factor $(1 + 3t)^{n-j}(1 - t)^j = (1 + 3t)^{n-2j}(1 + 2t - 3t^2)^j$. Replacing $-3t^2$ by $+3t^2$ and expanding $1 + 2t + 3t^2 = (1 + t)^2 + 2t^2$ gives
\[
 \lvert\lambda_w(j)\rvert
 \;\le\; \sum_{r=0}^{\lfloor w/2\rfloor} \binom{j}{r} 2^r\,[t^{w-2r}]\Bigl((1 + 3t)^{n-2j}(1 + t)^{2j - 2r}\Bigr).
\]
Each bracketed coefficient is the elementary symmetric polynomial $e_{w-2r}$ of $n - 2r$ positive numbers ($n - 2j$ copies of $3$ and $2j - 2r$ copies of $1$), whose mean is at most $\frac{3n - 4j}{n - 2r}$. By Maclaurin's inequality,
\begin{align*}
 [t^{w-2r}]\Bigl((1 + 3t)^{n-2j}(1 + t)^{2j - 2r}\Bigr)
 &\le \binom{n - 2r}{w - 2r}\left(\frac{3n - 4j}{n - 2r}\right)^{\!w - 2r} \\
 &\le \binom{n - 2r}{w - 2r}\left(3 - \frac{4j}{n}\right)^{\!w}\!\left(\frac{n}{n - 2r}\right)^{\!w} \\
 &\le \binom{n - 2r}{w - 2r}\left(3 - \frac{4j}{n}\right)^{\!w}\!\exp\!\left(\frac{w^2}{n - w}\right).
\end{align*}
The second line raises the exponent from $w - 2r$ to $w$ (both bases exceed $1$), and the third uses $\frac{n}{n - 2r} \le 1 + \frac{w}{n - w} \le \exp\bigl(\frac{w}{n - w}\bigr)$. Dividing by $\binomnw(3 - 4j/n)^w$ and applying~\eqref{eq:kraw-binom} at $m = j$ yields
\begin{align*}
 \frac{\lvert\lambda_w(j)\rvert}{\binomnw (3 - 4j/n)^w}
 &\le \exp\!\left(\frac{w^2}{n - w}\right)\sum_{r=0}^{\lfloor w/2\rfloor}\frac{1}{r!}\left(\frac{w^2}{n - w}\right)^{\!r} \\
 &\le \exp\!\left(\frac{2w^2}{n - w}\right).
\end{align*}

\emph{Step~2 (Case $j > n/2$).}
Put $m_0 := n - j < n/2$ and $d_0 := 2j - n > 0$, so $2m_0 + d_0 = n$. Factoring $(1 + 3t)^{m_0}(1 - t)^j = (1 + 2t - 3t^2)^{m_0}(1 - t)^{d_0}$ and replacing negative signs by positive signs yields the majorant $\bigl((1 + t)^2 + 2t^2\bigr)^{m_0}(1 + t)^{d_0}$. Extracting $[t^w]$ and applying~\eqref{eq:kraw-binom} at $m = m_0$ gives
\begin{align*}
 \frac{\lvert\lambda_w(j)\rvert}{\binomnw}
 &\le \sum_{r=0}^{\lfloor w/2\rfloor}\frac{\binom{m_0}{r} 2^r\binom{n - 2r}{w - 2r}}{\binomnw} \\
 &\le \sum_{r=0}^{\lfloor w/2\rfloor}\frac{1}{r!}\left(\frac{w^2}{n - w}\right)^{\!r} \\
 &\le \exp\!\left(\frac{2w^2}{n - w}\right),
\end{align*}
completing the proof of~\eqref{eq:krawtchouk-dom}.

\emph{Step~3 (Exponential bound~\eqref{eq:krawtchouk-exp}).}
Set $j_* := \frac{3 - u}{4}n$, so $3 - \frac{4j}{n} = u\bigl(1 - \frac{4(j - j_*)}{un}\bigr)$. For $j \le n/2$, applying $1 + z \le e^z$ gives
\begin{align*}
 \left(3 - \frac{4j}{n}\right)^{\!w}
 &\le u^w\exp\!\left(-\frac{4w(j - j_*)}{un}\right) \\
 &= u^w\exp\!\left(\frac{(3 - u)w}{u}\right)\eta^j.
\end{align*}
For $j > n/2$, the maximum in~\eqref{eq:krawtchouk-dom} is $1$, which is dominated by the $+1$ term in~\eqref{eq:krawtchouk-exp}.
\end{proof}

Let $\cD_{\sqrt{\eta}}(X) := \sqrt{\eta}\,X + (1 - \sqrt{\eta})\frac{\Tr(X)}{2}I_2$ denote the single-qubit depolarizing channel ($\eta \in [0, 1]$), and recall $u(x) = 1 + 4\sqrt{p(x)(1 - p(x))}$ with $p(x) = h_2^{-1}(x)$.

\begin{lemma}[Single-qubit depolarizing $p \to 2$ norm and Legendre duality of $u(x)$]
\label{lem:dep-legendre}
Let $\eta \in [0, 1]$ and $p \in [1, 2]$, and denote unnormalized Schatten norms by $\norm{\cdot}_p$.
\begin{enumerate}[label=\textup{(\arabic*)},leftmargin=1.8em]
\item The $p \to 2$ norm of $\cD_{\sqrt{\eta}}$ is attained on positive semidefinite matrices:
\[
 c_{\mathrm{dep}}(\eta, p) := \norm{\cD_{\sqrt{\eta}}}_{p \to 2}^2
 = \sup_{q \in [0, 1/2]} \frac{1 - \frac{1-\eta}{2}\bigl(1 - 2\sqrt{q(1-q)}\bigr)}{\bigl((1-q)^{p/2} + q^{p/2}\bigr)^{2/p}}.
\]
\item For all $q \in [0, 1/2]$, $\bigl((1-q)^{p/2} + q^{p/2}\bigr)^{2/p} \ge \exp\!\bigl(\frac{(2-p)\ln 2}{p}\,h_2(q)\bigr)$.
\item On $x \in (0, 1]$, putting $p_x := h_2^{-1}(x)$ and $s_x := \ln\frac{1-p_x}{p_x} \ge 0$, we have
\[
 u'(x) = (2\ln 2)\,\frac{\sinh(s_x/2)}{s_x/2}
\]
(continuously extended by $1$ at $s_1 = 0$), which is strictly decreasing on $(0, 1]$. Hence $u$ is strictly concave on $[0, 1]$, and for every $x \in (0, 1]$ with $\alpha_x := u'(x)$,
\begin{equation}
 \alpha_x\, x + \max_{q \in [0, 1/2]}\Bigl(1 + 4\sqrt{q(1-q)} - \alpha_x\, h_2(q)\Bigr) = u(x).
 \label{eq:legendre}
\end{equation}
Moreover, whenever $p_x \ge \frac{1}{64w^2}$ ($w \ge 1$), $\alpha_x \le (4\ln 2)\,w$.
\end{enumerate}
\end{lemma}

\begin{proof}
We check the three claims in order.

\emph{Part~(1).}
For any $2\times 2$ matrix $X$ with singular values $a \ge b \ge 0$, direct expansion and von Neumann's trace inequality $\lvert\Tr X\rvert \le a + b$ give
\begin{align*}
 \norm{\cD_{\sqrt{\eta}}(X)}_{\mathrm{F}}^2
 &= \eta\Tr(X^\dagger X) + \frac{1 - \eta}{2}\lvert\Tr X\rvert^2 \\
 &\le \eta(a^2 + b^2) + \frac{1 - \eta}{2}(a + b)^2 \\
 &= (a^2 + b^2) - \frac{1 - \eta}{2}(a^2 + b^2 - 2ab),
\end{align*}
with equality at $X = \mathrm{diag}(a, b) \succeq 0$. Normalizing $a = \sqrt{1 - q}$ and $b = \sqrt{q}$ ($q \in [0, 1/2]$) gives the claim.

\emph{Part~(2).}
Set $\delta := 2 - p \in [0, 1]$. Applying Jensen's inequality to $t \mapsto e^t$ gives
\begin{align*}
 (1 - q)^{p/2} + q^{p/2}
 &= (1 - q)\exp\!\left(\frac{\delta}{2}\ln\frac{1}{1-q}\right) + q\exp\!\left(\frac{\delta}{2}\ln\frac{1}{q}\right) \\
 &\ge \exp\!\left(\frac{\delta\ln 2}{2}\,h_2(q)\right).
\end{align*}
Raising both sides to power $2/p$ yields part~(2).

\emph{Part~(3).}
Put $r := (1 - p_x)/p_x = e^{s_x} \ge 1$. Since $p'_x = (\ln 2)/\ln r$, the chain rule gives
\begin{align*}
 u'(x)
 &= \frac{2(1 - 2p_x)}{\sqrt{p_x(1 - p_x)}}\cdot\frac{\ln 2}{\ln r} \\
 &= (2\ln 2)\,\frac{r - 1}{\sqrt{r}\ln r} \\
 &= (2\ln 2)\,\frac{\sinh(s_x/2)}{s_x/2}.
\end{align*}
Because $t \mapsto \sinh(t)/t$ increases while $s_x$ decreases, $u'$ is strictly decreasing and $u$ is strictly concave. Thus $q \mapsto u(h_2(q)) - \alpha_x h_2(q)$ is uniquely maximized at $q = p_x$, establishing~\eqref{eq:legendre}.

Finally, $p_x \ge 1/(64w^2)$ implies $r \le 64w^2 - 1$. If $r \ge 63$, then $\ln r > 4$ and $\sqrt{r} \le 8w$ give $(r - 1)/(\sqrt{r}\ln r) < 2w$; if $r < 63$, monotonicity gives $(r - 1)/(\sqrt{r}\ln r) < 1.89 < 2w$. Hence $\alpha_x \le (4\ln 2)w$.
\end{proof}

We now assemble Theorem~\ref{thm:spec-ball} and Corollary~\ref{cor:linear-memory}.

\begin{proof}[Proof of Theorem~\ref{thm:spec-ball}]
Set $R := \rho^{1/2} \succeq 0$, so $\norm{R}_{\mathrm{F}} = 1$ and $\norm{R}_1 = 2^{S_{1/2}(\rho)/2}$. Expand $R = \sum_Q C_Q \otimes (Q/\sqrt{D})$ and define the Pauli weight distribution $\mu_j := \sum_{\wt(Q) = j}\norm{C_Q}_{\mathrm{F}}^2$ ($\sum_j \mu_j = 1$). By Pauli orthogonality and~\eqref{eq:krawtchouk},
\begin{align*}
 F_{\mathrm{KMS}}^{(w)}(\rho) &= \sum_{j=0}^n \mu_j \lambda_w(j), \\
 \sum_{j=0}^n \mu_j \eta^j &= \norm{(\mathrm{id}_{d_A} \otimes \cD_{\sqrt{\eta}}^{\otimes n})(R)}_{\mathrm{F}}^2
 \qquad \forall\,\eta \in [0, 1].
\end{align*}

Put $x_{\mathrm{raw}} := \min\{S_{1/2}(\rho)/n, 1\}$. The case $x_{\mathrm{raw}} = 1$ is trivial since $F_{\mathrm{KMS}}^{(w)}(\rho) \le 3^w\beta = \beta\Phiball(1)$. Assume $x_{\mathrm{raw}} < 1$, introduce the cutoff $p_0 := 1/(64w^2)$ with $x_0 := h_2(p_0)$, and set $x := \max\{x_{\mathrm{raw}}, x_0\}$, $u := u(x) \in [1, 3]$, and $\alpha_x := u'(x) \le (4\ln 2)w$. Define the depolarizing parameter $\eta$ and exponent $p$ by
\begin{align*}
 \eta &:= \exp\!\left(-\frac{4w}{un}\right), \\
 \frac{2 - p}{p} &:= \frac{1 - \eta}{4\ln 2}\,\alpha_x.
\end{align*}
Using $1 - \eta \le 4w/n$, $\alpha_x \le (4\ln 2)w$, and $n \ge 100w^2$, we verify $0 < \frac{2 - p}{p} \le 0.04 < 1$, so $p \in (1, 2)$.

\emph{Step~1 (Single-qubit bound).}
Combining Lemma~\ref{lem:dep-legendre}(1)--(2) with $1 - z \le e^{-z}$ and the definition of $p$ gives, for every $q \in [0, 1/2]$,
\begin{align*}
 \frac{1 - \frac{1 - \eta}{2}\bigl(1 - 2\sqrt{q(1 - q)}\bigr)}{\bigl((1 - q)^{p/2} + q^{p/2}\bigr)^{2/p}}
 &\le \frac{1 - \frac{1 - \eta}{4}\bigl[3 - \bigl(1 + 4\sqrt{q(1 - q)}\bigr)\bigr]}{\exp\!\bigl(\frac{(2 - p)\ln 2}{p}\,h_2(q)\bigr)} \\
 &\le \exp\!\left(\frac{1 - \eta}{4}\Bigl[1 + 4\sqrt{q(1 - q)} - 3 - \alpha_x h_2(q)\Bigr]\right).
\end{align*}

\emph{Step~2 (Tensorization across $n$ qubits).}
Recall King's multiplicativity theorem for unital qubit channels~\cite[Theorem~3]{king2014}: for any unital qubit channel $\Phi$, any completely positive map $\Omega$, and $1 \le p \le 2 \le r$,
\[
 \norm{\Omega \otimes \Phi}_{p \to r} \;=\; \norm{\Omega}_{p \to r}\,\norm{\Phi}_{p \to r}.
\]
(For diagonal states with $d_A = 1$, Minkowski's inequality gives this multiplicativity directly.) Applying King's theorem $n$ times with $r = 2$ and $\norm{\mathrm{id}_{d_A}}_{p \to 2} = 1$ yields
\begin{align*}
 \sum_{j=0}^n \mu_j \eta^j
 &= \norm{(\mathrm{id}_{d_A} \otimes \cD_{\sqrt{\eta}}^{\otimes n})(R)}_{\mathrm{F}}^2 \\
 &\le c_{\mathrm{dep}}(\eta, p)^n\,\norm{R}_p^2.
\end{align*}

\emph{Step~3 (H\"older interpolation and Legendre cancellation).}
Interpolating between $\norm{R}_1 \le 2^{nx/2}$ and $\norm{R}_2 = 1$ gives
\begin{align*}
 \norm{R}_p^2
 &\le \norm{R}_1^{2(2 - p)/p}\,\norm{R}_2^{4(p - 1)/p} \\
 &\le 2^{\frac{2 - p}{p}\,nx} \\
 &= \exp\!\left(\frac{n(1 - \eta)}{4}\,\alpha_x x\right).
\end{align*}
Combining Steps~1 and~2 with this bound and applying the Legendre identity~\eqref{eq:legendre} yields
\begin{align*}
 \sum_{j=0}^n \mu_j \eta^j
 &\le \exp\!\left(\frac{n(1 - \eta)}{4}\Bigl[\alpha_x x + \max_{q \in [0, 1/2]}\bigl(1 + 4\sqrt{q(1 - q)} - \alpha_x h_2(q)\bigr) - 3\Bigr]\right) \\
 &= \exp\!\left(-\frac{n(1 - \eta)(3 - u)}{4}\right).
\end{align*}
Applying $1 - e^{-z} \ge z - z^2/2$ at $z = \frac{4w}{un}$ (with $u \ge 1$ and $3 - u \le 2$) gives
\[
 -\frac{n(1 - \eta)(3 - u)}{4}
 \;\le\; -\frac{(3 - u)w}{u} + \frac{4w^2}{n}.
\]

\emph{Step~4 (Assembly with Lemma~\ref{lem:krawtchouk}).}
Averaging~\eqref{eq:krawtchouk-exp} against $\mu_j$ cancels $\exp\bigl(\pm\frac{(3 - u)w}{u}\bigr)$ identically:
\begin{align*}
 F_{\mathrm{KMS}}^{(w)}(\rho)
 &\le \beta\exp\!\left(\frac{2w^2}{n - w}\right)\!\left(u(x)^w\exp\!\left(\frac{4w^2}{n}\right) + 1\right) \\
 &\le \beta\exp\!\left(\frac{6w^2}{n - w}\right)u(x)^w + \beta\exp\!\left(\frac{2w^2}{n - w}\right).
\end{align*}
For $n \ge 100w^2$, we have $e^{2w^2/(n-w)} \le e^{2/99} < 1.021 < 2$ and $e^{6w^2/(n-w)} \le e^{2/33} < 1.063$.
\begin{itemize}[leftmargin=1.4em,nosep]
\item If $x_{\mathrm{raw}} \ge x_0$, then $u(x)^w = \Phiball(x_{\mathrm{raw}}) \ge 1$, giving both bounds in~\eqref{eq:spec-ball} directly (since $e^{2/33} + e^{2/99} < 2.09 < 2.78$).
\item If $x_{\mathrm{raw}} < x_0$, then $u(x)^w = u(x_0)^w \le (1 + \frac{1}{2w})^w < e^{1/2}$, so
\begin{align*}
 F_{\mathrm{KMS}}^{(w)}(\rho)
 &\le \beta\bigl(e^{2/33}e^{1/2} + e^{2/99}\bigr) \\
 &< 2.78\,\beta \\
 &\le 2.78\,\beta\Phiball(x_{\mathrm{raw}}),
\end{align*}
and since $2.78 - 1 < 2$, the first bound in~\eqref{eq:spec-ball} holds as well.
\end{itemize}
Finally, for any $n$-qubit state $\sigma$ of rank at most $K^2 = 2^{2k}$, $S_{1/2}(\sigma) \le \log_2\rank(\sigma) \le 2k$, yielding~\eqref{eq:zeta-spec-ball}.
\end{proof}

\begin{proof}[Proof of Corollary~\ref{cor:linear-memory}]
By Section~\ref{subsec:models}, any estimator achieving~\eqref{eq:est-goal} with $\delta = 1/3$ achieves advantage $s \ge 1/3$ at every bias $\theta \in (2\eps, 1]$. Substituting $s = 1/3$ ($c_{1/3} = 7/12$) into Theorem~\ref{thm:weak-c3}~\eqref{eq:weak-c3} and letting $\theta \downarrow 2\eps$ yields~\eqref{eq:est-explicit}.

\emph{Part~(a).}
Fix $0 < c \le C$, let $c\ln n \le w \le C\ln n$, and take $k = o(n)$. Then $n \ge 100w^2$ for large $n$, and~\eqref{eq:alpha-star-ub} gives
\begin{align*}
 \alpha_*
 &\le \left(\frac{34\max(k, w)}{n}\right)^{\!w/2} \\
 &= \bigl(o(1)\bigr)^{\Omega(\ln n)} \\
 &= n^{-\omega(1)}.
\end{align*}
Hence $\eps \ge \alpha_*/6$ holds for every fixed or polynomially small $\eps = n^{-O(1)}$. Meanwhile, $2k/n \to 0$ implies $u(2k/n) = 1 + o(1)$, so $\Phiball(2k/n) = (1 + o(1))^w = n^{o(1)}$ and $\zeta = n^{o(1)}$ by~\eqref{eq:zeta-spec-ball}. Substituting into~\eqref{eq:est-explicit} yields $N^* \ge 3^w n^{-o(1)}/\eps^2$. (Under the weaker growth $w \to \infty$ with $w \le C\ln n$, the same calculation still gives $\alpha_* = o(1)$ and~\eqref{eq:no-poly-saving} for fixed $\eps$ and all $\eps \ge \alpha_*/6$.) The converse linear-memory upper bound is Corollary~\ref{cor:regimes}(2).

\emph{Part~(b).}
When $n \ge 100w^2$ and $2k/n \le h_2(1/(4w^2))$, we have $p(2k/n) \le 1/(4w^2)$, so $u(2k/n) \le 1 + 2/w$ and $\Phiball(2k/n) < e^2$. By~\eqref{eq:zeta-spec-ball}, $\zeta < e^{2/33}e^2 + 2 < 10$. Whenever $\eps \ge \alpha_*/6$, the denominator in~\eqref{eq:est-explicit} is strictly less than $36\,\eps^2(\frac{7}{12}\cdot 10 + 1) = 246\,\eps^2$, giving~\eqref{eq:explicit-const}.

\emph{Part~(c).}
For fixed $w \ge 1$ and $k = o(n)$, we have $n \ge 100w^2$ eventually, $\zeta \le 3 + o(1)$, and $\alpha_* = O\bigl((\max(k, w)/n)^{w/2}\bigr)$, so $\eps \gtrsim (\max(k, w)/n)^{w/2}$ yields $N^* = \Omega(3^w/\eps^2)$.
\end{proof}

\section{Barriers and geometric sharpness}
\label{sec:barriers}

Two structural features of our main theorems merit closer inspection: earlier persistent-memory bounds stalled at $K \le \binomnw$, and our unconditional persistent-memory bound (Theorems~\ref{thm:weak-c3} and~\ref{thm:spec-ball}) loses constant-factor tightness past $k \asymp (n\ln w)/w^2$ even though partial Bell sampling only begins to help at $k \asymp \frac{n}{w}\ln\frac{1}{\eps}$. Neither limitation is an artifact of sloppy algebra. Two explicit constructions below show that both walls are geometrically tight for their respective single-step frameworks.

\subsection{Tightness of the per-access Gram term}
\label{subsec:gram-tight}

In the backward-resolvent framework of~\cite{structural}, a single step acting on a pure entering memory state $u \in \mathbb{C}^K$ via a channel $\Phi$ produces null output $\sigma := \Phi(uu^\dagger \otimes \tau)$ and source perturbations $d_P := \Phi(uu^\dagger \otimes P/D)$. On the real variance Hilbert space $\cH_\sigma$ with inner product
\[
 \langle X, Y\rangle_\sigma \;:=\; \frac{1}{2}\Tr\bigl[\sigma(XY + YX)\bigr] - \Tr(\sigma X)\Tr(\sigma Y),
\]
the native memory map $F^* X := (I_K - uu^\dagger)\mathcal{N}_0^*(X)u \in u^\perp$ has real rank at most $2K - 2$, and the single-step charge of~\cite{structural} is
\begin{equation}
 \begin{aligned}
 B_{\mathrm{step}}(\Phi)
 &:= \frac{1}{M}\sum_{P \in \cP_{n,w}} \langle c_P, \Delta^{-1} c_P\rangle_\sigma \\
 &= \frac{1}{M}\sum_{P \in \cP_{n,w}} \sup_{X \in \cH_\sigma} \frac{\bigl[\Tr(d_P X)\bigr]^2}{\norm{X}_\sigma^2 - \norm{F^* X}^2},
 \end{aligned}
 \label{eq:ts-step-charge}
\end{equation}
where $\Delta := I - FF^*$ and $c_P \in \cH_\sigma$ represents $X \mapsto \Tr(d_P X)$. In~\cite{structural}, $B_{\mathrm{step}}(\Phi)$ is bounded by $\zeta(K) + (2K - 2)/M$. A weak coherent coupling from $\ket{0}$ to the remaining $K - 1$ basis states—driven simultaneously by $K - 1$ distinct weight-$w$ Paulis—shows that this per-access Gram term cannot be improved by more than a factor of $2$ on a single access.

\begin{proposition}[Weak coherent coupling saturates half of the per-access Gram budget]
\label{prop:gram-tight}
Let $2 \le K \le M + 1$, pick $K - 1$ distinct weight-$w$ Pauli strings $G_1, \dots, G_{K-1} \in \cP_{n,w}$, and take entering memory state $u = \ket{0} \in \mathbb{C}^K$. Define the single-outcome channel $\Phi_\varphi(Z) := \Tr_C\bigl[U_\varphi Z U_\varphi^\dagger\bigr]$ with
\[
 U_\varphi := \exp\!\left(-i\varphi\sum_{a=1}^{K-1} X_a \otimes G_a\right),
 \qquad X_a := \ket{a}\bra{0} + \ket{0}\bra{a}.
\]
Then, as $\varphi \to 0$:
\begin{enumerate}[label=\textup{(\arabic*)},leftmargin=1.8em,nosep]
\item the fresh response vanishes quadratically: $\frac{1}{M}\sum_{P \in \cP_{n,w}} \norm{c_P}_\sigma^2 = O(\varphi^2)$;
\item the single-step resolvent charge satisfies $\liminf_{\varphi \to 0} B_{\mathrm{step}}(\Phi_\varphi) \ge \frac{K - 1}{M}$, saturating half of the Gram budget $(2K - 2)/M$.
\end{enumerate}
\end{proposition}

\begin{proof}
Set $H := \sum_{a=1}^{K-1} X_a \otimes G_a$, $Y_a := -i(\ket{a}\bra{0} - \ket{0}\bra{a})$, and $\mathcal{V}_1 := \operatorname{span}\{\ket{1}, \dots, \ket{K-1}\}$.

\emph{Step~1 (Exact closed form for $\sigma$ and $d_P$).}
For any $\ket{\psi} \in \mathbb{C}^D$, direct action of $H$ gives
\begin{align*}
 H(\ket{0} \otimes \ket{\psi}) &= \sum_{a=1}^{K-1} \ket{a} \otimes G_a\ket{\psi}, \\
 H^2(\ket{0} \otimes \ket{\psi}) &= (K - 1)(\ket{0} \otimes \ket{\psi}),
\end{align*}
because $X_b\ket{a} = \delta_{ab}\ket{0}$ and $G_a^2 = I_D$. Summing the exponential series on $\ket{0} \otimes \ket{\psi}$ therefore yields the exact formula
\[
 U_\varphi(\ket{0} \otimes \ket{\psi})
 \;=\; c\,(\ket{0} \otimes \ket{\psi}) - is\sum_{a=1}^{K-1} \ket{a} \otimes G_a\ket{\psi},
\]
where
\begin{align*}
 c &:= \cos\bigl(\sqrt{K-1}\,\varphi\bigr) = 1 - \frac{K - 1}{2}\varphi^2 + O(\varphi^4), \\
 s &:= \frac{\sin\bigl(\sqrt{K-1}\,\varphi\bigr)}{\sqrt{K-1}} = \varphi - \frac{K - 1}{6}\varphi^3 + O(\varphi^5).
\end{align*}
For any operator $Q$ on $\mathbb{C}^D$, expanding $\Phi_\varphi(\ket{0}\bra{0} \otimes Q)$ gives
\[
 \Phi_\varphi(\ket{0}\bra{0} \otimes Q)
 \;=\; c^2\Tr(Q)\,\ket{0}\bra{0}
 + cs\sum_{a=1}^{K-1} \Tr(G_a Q)\,Y_a
 + s^2\sum_{a,b=1}^{K-1} \Tr(G_a Q G_b)\,\ket{a}\bra{b}.
\]
Substituting $Q = \tau$ and $Q = P/D$ yields exact expressions for all $\varphi$:
\begin{align*}
 \sigma &= c^2\ket{0}\bra{0} + s^2\sum_{a=1}^{K-1}\ket{a}\bra{a}, \\
 d_P &= cs\sum_{a=1}^{K-1}\delta_{P, G_a}\,Y_a + s^2 E_P,
\end{align*}
where $E_P := \sum_{a \ne b}\frac{\Tr(G_a P G_b)}{D}\,\ket{a}\bra{b}$ acts solely on $\mathcal{V}_1$. Because $G_1, \dots, G_{K-1}$ are distinct Pauli strings, each $a$ matches at most one $b$ with $G_b \propto G_a P$, so $\norm{E_P}_{\mathrm{F}}^2 \le K - 1$.

\emph{Step~2 (Proof of~(1)).}
Take $\varphi$ small enough that $c^2 > 0$ and $(K - 1)s^2 < 1/2$. Given any $X \in \cH_\sigma$, shifting by $-X_{00}I_K$ leaves both $\Tr(d_P X)$ and $\norm{X}_\sigma^2$ unchanged, so write
\[
 X \;=\; \begin{pmatrix} 0 & v^\dagger \\ v & B \end{pmatrix}
\]
on $\mathbb{C}\ket{0} \oplus \mathcal{V}_1$. Direct trace evaluation gives $\Tr(\sigma X) = s^2\Tr(B)$ and $\Tr(\sigma X^2) = (c^2 + s^2)\norm{v}^2 + s^2\norm{B}_{\mathrm{F}}^2$. Using $(\Tr B)^2 \le (K - 1)\norm{B}_{\mathrm{F}}^2$ yields
\begin{align*}
 \norm{X}_\sigma^2
 &= \Tr(\sigma X^2) - \bigl(\Tr(\sigma X)\bigr)^2 \\
 &\ge (c^2 + s^2)\norm{v}^2 + s^2\bigl(1 - (K - 1)s^2\bigr)\norm{B}_{\mathrm{F}}^2.
\end{align*}
Meanwhile, $\lvert\Tr(Y_a X)\rvert \le 2\norm{v}$ and Cauchy--Schwarz on $\mathcal{V}_1$ give
\[
 \lvert\Tr(d_P X)\rvert
 \;\le\; 2\lvert cs\rvert\,\mathbf{1}_{P \in \{G_1, \dots, G_{K-1}\}}\norm{v} + s^2\norm{E_P}_{\mathrm{F}}\norm{B}_{\mathrm{F}}.
\]
Applying Cauchy--Schwarz to the two summands bounds the supremum over $X$:
\begin{align*}
 \norm{c_P}_\sigma^2
 &\le \frac{4c^2 s^2\,\mathbf{1}_{P \in \{G_1, \dots, G_{K-1}\}}}{c^2 + s^2} + \frac{s^2\norm{E_P}_{\mathrm{F}}^2}{1 - (K - 1)s^2} \\
 &= O(\varphi^2).
\end{align*}
Averaging over $P \in \cP_{n,w}$ proves~(1).

\emph{Step~3 (Proof of~(2)).}
Fix $a \in \{1, \dots, K - 1\}$ and test~\eqref{eq:ts-step-charge} at $X = Y_a$. Because $E_{G_a}$ is supported on $\mathcal{V}_1$ while $Y_a$ has only $(\ket{0}, \ket{a})$ entries, $\Tr(E_{G_a} Y_a) = 0$ identically. Step~1 therefore gives
\begin{align*}
 \Tr(d_{G_a} Y_a) &= 2cs = 2\varphi + O(\varphi^3), \\
 \norm{Y_a}_\sigma^2 &= c^2 + s^2 = 1 - (K - 2)\varphi^2 + O(\varphi^4).
\end{align*}

To control $F^*(Y_a)$, introduce the parity involution $S := S_{\mathrm{mem}} \otimes I_D$ with $S_{\mathrm{mem}} := \ket{0}\bra{0} - \sum_{b=1}^{K-1}\ket{b}\bra{b}$. Since $S H S = -H$, we have $S U_\varphi S = U_{-\varphi}$, while $S_{\mathrm{mem}} Y_a S_{\mathrm{mem}} = -Y_a$. Conjugating $\mathcal{N}_0^*(\varphi)(Y_a) := \Tr_C\bigl[U_\varphi^\dagger(Y_a \otimes I_D)U_\varphi(I_K \otimes \tau)\bigr]$ by $S_{\mathrm{mem}}$ gives
\[
 S_{\mathrm{mem}}\,\mathcal{N}_0^*(\varphi)(Y_a)\,S_{\mathrm{mem}}
 \;=\; -\mathcal{N}_0^*(-\varphi)(Y_a).
\]
Taking the $(\ket{b}, \ket{0})$ matrix element flips the sign on the left and leaves $-\langle b\vert\mathcal{N}_0^*(-\varphi)(Y_a)\ket{0}$ on the right. Thus $F^*(Y_a)(\varphi)$ is an \emph{even} function of $\varphi$, so its $\varphi^3$ term vanishes identically.

Expanding $U_\varphi^\dagger(Y_a \otimes I_D)U_\varphi$ to second order and tracing against $\tau$ gives
\[
 \mathcal{N}_0^*(\varphi)(Y_a)
 \;=\; Y_a - \frac{\varphi^2}{2}\sum_{b=1}^{K-1}\bigl[X_b, [X_b, Y_a]\bigr] + O(\varphi^3).
\]
Direct commutator algebra yields $[X_a, [X_a, Y_a]] = 4Y_a$, and $[X_b, [X_b, Y_a]] = Y_a$ for every $b \ne a$, so the sum equals $(K + 2)Y_a$. Combining this with the evenness of $F^*(Y_a)$ gives
\begin{align*}
 F^*(Y_a) &= -i\left(1 - \frac{K + 2}{2}\varphi^2\right)\!\ket{a} + O(\varphi^4), \\
 \norm{F^*(Y_a)}^2 &= 1 - (K + 2)\varphi^2 + O(\varphi^4).
\end{align*}
Subtracting from $\norm{Y_a}_\sigma^2$ cancels both the $O(1)$ and $O(K\varphi^2)$ terms:
\begin{align*}
 \norm{Y_a}_\sigma^2 - \norm{F^*(Y_a)}^2
 &= \bigl[1 - (K - 2)\varphi^2\bigr] - \bigl[1 - (K + 2)\varphi^2\bigr] + O(\varphi^4) \\
 &= 4\varphi^2 + O(\varphi^4).
\end{align*}
Dividing $[\Tr(d_{G_a} Y_a)]^2 = 4\varphi^2 + O(\varphi^4)$ by $4\varphi^2 + O(\varphi^4)$ gives $\langle c_{G_a}, \Delta^{-1} c_{G_a}\rangle_\sigma \ge 1 + O(\varphi^2)$ for every $a$. Summing over $a = 1, \dots, K - 1$ and dividing by $M$ proves~(2).
\end{proof}

Proposition~\ref{prop:gram-tight} explains the exact architectural shift behind Theorem~\ref{thm:weak-c3}: any single-step analysis that inverts the resolvent $(I - B^\dagger B)^{-1}$ on the native memory subspace hits the hard floor $(K - 1)/M$, which explodes past $K \gtrsim \binomnw$. Theorem~\ref{thm:weak-c3} sidesteps that wall completely by pairing $B u_G(W)$ directly with $Y$ in Schatten-$L_1$ \emph{before} completing the square, trading the linear-in-$K$ Gram charge for the hypercontractive transfer cost $\alpha_*$, which decays superpolynomially in $n$ across all $k = o(n)$.

\subsection{Sharpness of the spectral-ball profile \texorpdfstring{$\Phiball$}{Phi\_ball}}
\label{subsec:ball-sharpness}

We next show that the \textsc{spec-ball} ceiling of Theorem~\ref{thm:spec-ball} is tight in exponent across the entire memory spectrum, and that the linear profile $3^w\zeta(2^k)$ genuinely doubles already at $k \asymp (n\ln w)/w^2$.

\begin{proposition}[Hamming-ball and truncated-product lower bounds on $\zeta(K)$]
\label{prop:ball}
Let $1 \le w \le n$ and denote by $B_r := \{x \in \{0,1\}^n : \lvert x\rvert \le r\}$ the Hamming ball of radius $r$.
\begin{enumerate}[label=\textup{(\arabic*)},leftmargin=1.8em]
\item \textbf{Finite-size doubling at $k \asymp (n\ln w)/w^2$.} For every integer $1 \le r \le n/2$, setting $K := \lvert B_r\rvert$ (so $\log_2 K \le n h_2(r/n) \le r\log_2(en/r)$),
\begin{equation}
 3^w \zeta(K) \;\ge\; 1 + \frac{4w}{3n}\sqrt{r(n - r)} \;\ge\; 1 + 0.94\,w\sqrt{\frac{r}{n}}.
 \label{eq:ball-linear}
\end{equation}
In particular, taking $r = \lceil\frac{9}{8}n/w^2\rceil$ (when $r \le n/2$) achieves $3^w\zeta(2^k) \ge 2$ at $k = \lceil\log_2\lvert B_r\rvert\rceil \le \frac{9}{8}\frac{n}{w^2}\log_2(3w^2) + O(\log n)$.
\item \textbf{Exponential sharpness of SPEC-BALL.} For every $p \in (0, 1/2)$, set $r := \bigl\lceil np + \frac{3}{2}w + 2\sqrt{np + w/4}\bigr\rceil$. Whenever $r \le n/2$, taking $K := \lvert B_r\rvert \le 2^{n h_2(r/n)}$ yields
\begin{equation}
 3^w \zeta(K) \;\ge\; \frac{3}{4}\,\bigl(1 + 4\sqrt{p(1 - p)}\bigr)^w = \frac{3}{4}\,\Phiball\bigl(h_2(p)\bigr).
 \label{eq:ball-exp}
\end{equation}
\end{enumerate}
\end{proposition}

\begin{proof}
We first express the linear profile on diagonal matrices $T = \mathrm{diag}(f)$ ($f \ge 0$, $\sum_x f(x)^2 = 1$) in terms of Hamming distances, then test two explicit choices of $f$ supported on $B_r$.

\emph{Step~1 (Diagonal representation).}
A weight-$w$ Pauli maps $\ket{x}$ to $\pm\ket{y}$ (or $\pm i\ket{y}$) if and only if it acts as $X$ or $Y$ on the $d := \lvert x \oplus y\rvert$ coordinates where $x$ and $y$ differ, and as $Z$ on the remaining $w - d$ sites of its support. Summing over all $M = 3^w\binomnw$ strings gives
\begin{equation}
 3^w \cdot \frac{1}{M}\sum_{P \in \cP_{n,w}} \Tr(TPTP)
 \;=\; \sum_{x, y \in \{0,1\}^n} f(x) f(y)\,\kappa\bigl(\lvert x \oplus y\rvert\bigr),
 \label{eq:diag-zeta}
\end{equation}
where the distance kernel is
\[
 \kappa(d) \;:=\; 2^d\frac{\binom{n-d}{w-d}}{\binomnw}\mathbf{1}_{d \le w} \;\ge\; 0.
\]

\emph{Step~2 (Proof of~(1)).}
Take the radial vector on $B_r$ assigning equal mass to each Hamming sphere $i \in \{0, \dots, r\}$: set $f(x) := (r + 1)^{-1/2}\binom{n}{\lvert x\rvert}^{-1/2}$ on $B_r$ and $0$ outside. Keeping only the diagonal ($\kappa(0) = 1$) and nearest-neighbor pairs ($\kappa(1) = 2w/n$) in~\eqref{eq:diag-zeta} gives
\begin{align*}
 3^w\zeta(K)
 &\ge 1 + \frac{2\kappa(1)}{r + 1}\sum_{i=0}^{r-1}\sqrt{(i + 1)(n - i)} \\
 &\ge 1 + \frac{4w\sqrt{n - r}}{n(r + 1)}\sum_{j=1}^r \sqrt{j} \\
 &\ge 1 + \frac{4w\sqrt{n - r}}{n(r + 1)}\cdot\frac{2}{3}r^{3/2} \\
 &= 1 + \frac{8w}{3n}\cdot\frac{r}{r + 1}\sqrt{r(n - r)} \\
 &\ge 1 + \frac{4w}{3n}\sqrt{r(n - r)},
\end{align*}
using $\sum_{j=1}^r \sqrt{j} \ge \int_0^r \sqrt{t}\,dt = \frac{2}{3}r^{3/2}$ and $\frac{r}{r+1} \ge \frac{1}{2}$. Since $r \le n/2$, we have $\sqrt{n - r} \ge \sqrt{n/2}$ and $\frac{4}{3\sqrt{2}} > 0.94$, proving~\eqref{eq:ball-linear}. Evaluating at $r = \lceil\frac{9}{8}n/w^2\rceil$ immediately gives $3^w\zeta(2^k) \ge 2$.

\emph{Step~3 (Proof of~(2)).}
Consider the product state $\rho_{\mathrm{prod}} := \bigl((1 - p)\ket{0}\bra{0} + p\ket{1}\bra{1}\bigr)^{\otimes n}$. Any $P \in \cP_{n,w}$ with $d$ factors in $\{X, Y\}$ and $w - d$ factors equal to $Z$ obeys
\[
 \Tr\bigl(\rho_{\mathrm{prod}}^{1/2} P \rho_{\mathrm{prod}}^{1/2} P\bigr)
 \;=\; \bigl(2\sqrt{p(1 - p)}\bigr)^d.
\]
Summing over all $3^w$ axis choices on each support yields
\begin{align*}
 \frac{1}{\beta}\sum_{P \in \cP_{n,w}} \Tr\bigl(\rho_{\mathrm{prod}}^{1/2} P \rho_{\mathrm{prod}}^{1/2} P\bigr)
 &= \sum_{d=0}^w \binom{w}{d} 2^d\bigl(2\sqrt{p(1 - p)}\bigr)^d \\
 &= \bigl(1 + 4\sqrt{p(1 - p)}\bigr)^w \\
 &= \Phiball\bigl(h_2(p)\bigr).
\end{align*}

Now truncate $\rho_{\mathrm{prod}}$ to $B_r$: set $\tilde\rho := \Pi_{B_r}\rho_{\mathrm{prod}}\Pi_{B_r}/\Tr(\Pi_{B_r}\rho_{\mathrm{prod}})$, which has rank $K = \lvert B_r\rvert$ and satisfies $\tilde\rho(x) \ge \rho_{\mathrm{prod}}(x)$ on $B_r$. Fix $P \in \cP_{n,w}$ with $X/Y$-support bitmask $s_P$ of weight $d \le w$, and define the tilted distribution
\[
 q_P(x) \;:=\; \frac{\sqrt{\rho_{\mathrm{prod}}(x)\,\rho_{\mathrm{prod}}(x \oplus s_P)}}{\Tr(\rho_{\mathrm{prod}}^{1/2} P \rho_{\mathrm{prod}}^{1/2} P)}
 \qquad (x \in \{0, 1\}^n).
\]
Under $q_P$, coordinates are independent: $\mathrm{Bern}(1/2)$ on the $d$ sites of $s_P$ and $\mathrm{Bern}(p)$ elsewhere. Hence
\begin{align*}
 \E_{q_P}[\lvert x\rvert] &= (n - d)p + \frac{d}{2} \le np + \frac{w}{2}, \\
 \Var_{q_P}(\lvert x\rvert) &= (n - d)p(1 - p) + \frac{d}{4} \le np + \frac{w}{4}.
\end{align*}
By choice of $r$, $r - w$ lies at least two standard deviations above $\E_{q_P}[\lvert x\rvert]$, so Chebyshev's inequality yields $q_P(\lvert x\rvert > r - w) \le 1/4$. Whenever $\lvert x\rvert \le r - w$, both $x$ and $x \oplus s_P$ lie in $B_r$, whence
\begin{align*}
 \Tr\bigl(\tilde\rho^{1/2} P \tilde\rho^{1/2} P\bigr)
 &\ge \sum_{x \in B_{r-w}} \sqrt{\rho_{\mathrm{prod}}(x)\,\rho_{\mathrm{prod}}(x \oplus s_P)} \\
 &= q_P(\lvert x\rvert \le r - w)\,\Tr\bigl(\rho_{\mathrm{prod}}^{1/2} P \rho_{\mathrm{prod}}^{1/2} P\bigr) \\
 &\ge \frac{3}{4}\,\Tr\bigl(\rho_{\mathrm{prod}}^{1/2} P \rho_{\mathrm{prod}}^{1/2} P\bigr).
\end{align*}
Setting $T := \tilde\rho^{1/2}$ and averaging over $P \in \cP_{n,w}$ proves~\eqref{eq:ball-exp}.
\end{proof}

Proposition~\ref{prop:ball} draws a clear boundary for single-step lower-bound techniques: the \textsc{spec-ball} bound of Theorem~\ref{thm:spec-ball} is sharp up to the shift from $k$ to $2k$, and \emph{no} lower bound that charges each copy through the linear rank-$K$ (or rank-$K^2$) profile $\zeta$ can certify $N = \Omega(3^w/\eps^2)$ past $k \asymp (n\ln w)/w^2$. Closing the remaining constant-factor gap between $k \asymp (n\ln w)/w^2$ and partial Bell sampling's onset $k \asymp \frac{n}{w}\ln\frac{1}{\eps}$ therefore requires moving beyond single-step linear profiles altogether.

\section{Related work, discussion, and open problems}
\label{sec:discussion}

\subsection{Related work}
\label{subsec:related}

\paragraph{Shadow tomography and memory-bounded quantum learning.}
Aaronson's formulation of shadow tomography~\cite{aaronson2018} and subsequent collective protocols~\cite{badescuodonnell2021} showed that joint measurements on many copies can estimate exponentially many properties with polylogarithmic sample complexity. At the opposite extreme, classical shadows with randomized single-qubit measurements~\cite{hkp2020,hkp2021derand,elben2023} require zero quantum memory and estimate all weight-$w$ Pauli strings in $O(3^w \ln M / \eps^2)$ copies. Exponential separations between coherent multi-copy measurements and unentangled measurements were proved in~\cite{huang2021bounds,cchl2021} and demonstrated experimentally in~\cite{huang2022experiments}; for full Pauli estimation ($4^n$ observables) with persistent memory,~\cite{cchl2021} obtained $\Omega((2^{n-k})^{1/3})$ via matrix martingales, which our earlier work~\cite{structural} sharpened to the linear trade-off $\Omega(2^{n-k}/\eps^2)$.

For low-weight Pauli observables, King, Gosset, Kothari, and Babbush~\cite{king2025} studied commutation-graph protocols and proved single-copy lower bounds for $w \le \log_3(2n+1)$, while Xu \emph{et al.}~\cite{xu2026} analyzed memoryless and bounded-interaction measurements via frustration graphs. Chen, Gong, and Ye~\cite{cgy2024} unified $c$-copy block measurements with $k$ qubits of memory, characterized memoryless Pauli estimation up to $\ln\lvert A\rvert$, and gave an $O(n 2^{n-k}/\eps^4)$ two-copy protocol for all $4^n$ Paulis. Metrological approaches to high-precision estimation with bounded multi-copy entanglement were also developed recently in~\cite{cgz2026,klj2026}. Our work advances this landscape along two complementary directions: we introduce partial Bell sampling and prove the noisy Hausdorff--Young inequality to pin down the two-copy reset complexity of weight-$w$ Paulis up to $\ln M$, lowering the memory threshold from $n - O(\ln n)$ to $\Theta\bigl(\frac{n}{w}\ln\frac{1}{\eps}\bigr)$; and we handle \emph{indefinitely persistent} quantum memory ($c = N$) across all sublinear qubit counts $k = o(n)$ and all adaptive estimators.

\paragraph{Relation to our companion papers.}
This paper forms the third part of a unified program on quantum property estimation with persistent memory. In~\cite{structural}, we introduced the backward-resolvent structural bound $N \gtrsim 1/(\eps^2 B_K)$ with $B_K = \zeta(K) + (2K-2)/M$, which gives explicit finite-size bounds up to $K \le \binomnw$ ($k \lesssim w\log_2 n$). In~\cite{qmfano} (\emph{Quantum Memory Fano}), we replaced the bounded resolvent by a forward-tangent relative-entropy argument, recovering the tight $\Theta(3^w \ln M / \eps^2)$ rate—including the simultaneous $\ln M$ factor—for every polynomial memory dimension $K \le \mathrm{poly}(n)$ ($k = O(\ln n)$). The present paper breaks the $(2K-2)/M$ Gram wall that limited~\cite{structural}, extending unconditional persistent-memory lower bounds from $k \lesssim w\log_2 n$ all the way to $k = o(n)$ and matching partial Bell sampling at the linear-memory threshold $k = \Theta(n)$ for polynomial copy savings.

\paragraph{Noncommutative harmonic analysis and hypercontractivity.}
The noisy Hausdorff--Young inequality (Theorem~\ref{thm:nhy}) bridges Parseval's identity and the noncommutative Pauli Hausdorff--Young inequality~\cite{werner1984,fulsche2025}, adopting the two-point plus $2\times 2$ block norm-compression architecture of qubit hypercontractivity~\cite{king2003,audenaert2006,montanaro2010}. Whereas hypercontractivity~\cite{montanaro2010,king2014} controls the \emph{first} moment $\E_\Sigma\langle T, \Sigma T\Sigma\rangle_n$, Theorem~\ref{thm:nhy} controls the \emph{second} moment with sharp constant $1$. Meanwhile, our persistent-memory lower bound combines Ball--Carlen--Lieb Schatten-$p$ uniform convexity~\cite{bcl1994} with King's $p \to 2$ depolarizing multiplicativity~\cite{king2014}, illustrating how classical operator inequalities translate directly into tight resource bounds for adaptive streaming quantum protocols.

\subsection{Operational takeaways and open problems}
\label{subsec:open}

From an experimental and resource-planning standpoint, our results carry a clear message for low-weight Pauli characterization at logarithmic weight $w = \Theta(\ln n)$: \emph{small or sublinear persistent quantum memories cannot deliver a polynomial reduction in sample complexity.} Unless a quantum register can store a constant fraction $\beta_0 n$ of the system qubits—at which point a single-round partial Bell sampling protocol already yields a polynomial saving of order $(1 + 2\beta_0)^w = n^{\Omega(1)}$ (specifically $\eps^2 n^{\log_2(1 + 2\beta_0)}$ at $w = \lceil\log_2 n\rceil$)—indefinitely coherent adaptive processing offers at most subpolynomial improvements over single-qubit classical shadows. Up to $k \le \frac{n}{2}h_2(1/(4w^2)) \asymp (n\ln w)/w^2$, even constant-factor gains beyond $\ln M$ are ruled out with explicit constants.

Four concrete open problems mark the frontier beyond this paper:
\begin{enumerate}[leftmargin=1.6em]
\item \textbf{Constant-factor onset for persistent memory ($k \in [(n\ln w)/w^2,\, \frac{n}{w}\ln\frac{1}{\eps}]$).}
In the two-copy reset model, Theorem~\ref{thm:reset-settled} proves that no constant-factor gain occurs below $k = \Theta\bigl(\frac{n}{w}\ln\frac{1}{\eps}\bigr)$. For persistent memory, Corollary~\ref{cor:linear-memory}(b) proves this up to $k \asymp (n\ln w)/w^2$, where Proposition~\ref{prop:ball} shows that the linear profile $\zeta(K^2)$ itself begins to grow. Determining whether persistent memory at $k \le \frac{n}{4w}\ln\frac{1}{\theta}$ obeys $s^2 = O(N\theta^2/3^w)$—both at fixed bias $\theta$ and uniformly across all $\theta \in (0, 1)$ when $k \le n$—remains a central challenge. Any such bound must restrict to $k \le n$ (or fixed bias): at super-linear memory $k \gg n$ and exponentially tiny bias $\theta$, coherent streaming protocols can beat the $3^w$ scale on the testing task~\eqref{eq:advantage} while still using far less than the full-sample memory $nN$.
\item \textbf{Subpolynomial exponent in the intermediate regime $k \in (\frac{n}{w}\ln\frac{1}{\eps},\, o(n))$.}
Here partial Bell sampling achieves a superconstant, subpolynomial saving of order $(1+2k/n)^w \approx e^{2wk/n}$, whereas Corollary~\ref{cor:linear-memory} lower-bounds the copy count by $3^w/\bigl(\Phiball(2k/n)\eps^2\bigr) \approx 3^w e^{-\Theta(w\sqrt{k/(n\ln(n/k))})}/\eps^2$. Closing the gap between $\sqrt{k/n}$ and $k/n$ in the persistent-memory exponent would extend the squared-profile behavior of Theorem~\ref{thm:reset-settled} to indefinite coherence.
\item \textbf{Infinitesimal precision ($\eps \ll \alpha_*$) and $c$-copy reset for $c \ge 3$.}
Theorem~\ref{thm:weak-c3} covers all fixed and polynomially small $\eps$ at $w = \Theta(\ln n)$, but its linear transfer term $s\alpha_*/\theta$ dominates in the $\theta \to 0$ Fisher-information limit at fixed $n, w, k$. Extending Theorem~\ref{thm:reset-settled} to $c$-copy reset protocols for $c \ge 3$ and establishing a uniform $\theta \to 0$ bound for $k = o(n)$ at constant $w$ remain open.
\item \textbf{Restoring the $\ln M$ factor at superpolynomial dimension $K$.}
Our companion paper~\cite{qmfano} captures the full $\Theta(3^w\ln M/\eps^2)$ rate for $k = O(\ln n)$ ($K \le \mathrm{poly}(n)$). Determining how far past $O(\ln n)$ toward $o(n)$ the simultaneous $\ln M$ factor persists alongside the $3^w$ barrier is a natural next step.
\end{enumerate}

\subsection{Conclusion}
\label{subsec:conclusion}

We have mapped the quantum-memory threshold for estimating low-weight Pauli observables across both the two-copy reset and persistent-memory models. Partial Bell sampling with matched local bases provides a simple, explicit upper bound showing constant-factor savings from $k = \Theta\bigl(\frac{n}{w}\ln\frac{1}{\eps}\bigr)$ and polynomial savings from linear memory $k = \Theta(n)$. In the two-copy reset model, the noisy Hausdorff--Young inequality matches this upper bound up to $\ln M$ across the entire memory range. In the unrestricted persistent-memory model, replacing the backward storage resolvent with an undamped midpoint potential and a purified Ball--Carlen--Lieb transfer bound—paired with our sharp \textsc{spec-ball} inequality—breaks the Gram barrier and establishes unconditionally that linear quantum memory $k = \Theta(n)$ is both necessary and sufficient for polynomial copy savings.

\begin{acks}
This work was supported by the Department of Environment and Science of the Queensland State Government under the Quantum 2032 Challenge Program (Project \#Q2032001).
\end{acks}

\section*{AI methodology statement}
\label{sec:ai-methodology}
\addcontentsline{toc}{section}{AI methodology statement}
Large language models and autonomous proof-checking subagents were used to assist with analytical proof verification, numerical sanity checks, figure generation, and manuscript revision. The human authors remain solely responsible for the submission, including the correctness, completeness, and originality of all mathematical arguments.

\bibliographystyle{alphaurl}
\phantomsection
\addcontentsline{toc}{section}{References}
\bibliography{references}
\addtocontents{toc}{\protect\setcounter{tocdepth}{1}}
\clearpage
\appendix
\allowdisplaybreaks
\section{Independent numerical verification}
\label{app:numerics}

To guard against algebraic or constant errors, every main lemma, identity, and explicit numerical constant in this manuscript was verified independently from scratch by the companion Python script \texttt{checks/verify\_all.py} (NumPy/SciPy, deterministic seeds, zero external project dependencies). All five test suites pass with exit code~0:

\begin{enumerate}[leftmargin=1.6em,nosep]
\item \textbf{Partial Bell sampling and gain function $G(k)$ (Lemma~\ref{lem:G}, Theorem~\ref{thm:upper}).}
Exact evaluation of $G(k)$ against both sides of~\eqref{eq:G-bounds} across $n \in \{4, 8, 16, 64\}$, $1 \le w \le \min(n, 6)$, and all $0 \le k \le n$; exact enumeration of the Stage~2 single-copy POVM $\mathcal{M}_\sigma = \{2^{-n}Q\sigma^{\mathsf{T}}Q\}$ on random mixed $3$-qubit states verifying completeness and the Bell-eigenvalue expectation $\sum_Q \lambda_P(Q)\Pr(Q) = \Tr(P\sigma)\mu_P$ (including the $Y$-parity sign $(-1)^{y(P)}$) to error below $10^{-12}$; and exact verification of the Bernstein and Hoeffding constants ($270$, $162$, $702$).

\item \textbf{Noisy Hausdorff--Young and two-copy reset optimization (Lemmas~\ref{lem:twopoint} and~\ref{lem:polar}, Theorem~\ref{thm:nhy}, Proposition~\ref{prop:reset}).}
Grid verification of Lemma~\ref{lem:twopoint} across $a \in [2, 3]$ and $u \in [10^{-4}, 10^4]$; direct tests of polar Cauchy--Schwarz (Lemma~\ref{lem:polar}) and King's $2\times 2$ block norm compression~\cite[Theorem~1(a)]{king2003} on random PSD operators; evaluation of $\mathcal{Q}_q(T)/\norm{T}_{p(q)}^4 \le 1$ on random complex non-Hermitian operators for $n \in \{1, 2\}$ and $q \in \{0, 0.25, 0.5, 0.75, 1\}$ (max ratio $\le 1 + 10^{-12}$); and verification of $4c_s = 1 + 4s - (2s-1)_+^2 \in [4s, 4]$ across $s \in [0, 1]$.

\item \textbf{Persistent-memory transfer bound and adaptive end-to-end check (Theorem~\ref{thm:weak-c3}, Lemma~\ref{lem:op-hc}).}
Construction of the purified tripartite state $\theta_0$ for ill-conditioned memory states $A$ ($\kappa(A) = 900$) and random single-Kraus instruments on $n = 2$, $w = 1$, $r = 3$, verifying $\Tr_M(\theta_0) = A_R^{\mathsf{T}} \otimes I_{C'}/D$ (error $< 10^{-12}$), $D\theta_0 \preceq r(I_M \otimes A_R^{\mathsf{T}} \otimes I_{C'})$, $\Tr((X')^p) \le r^{p-1}D$, and $\sum_{G \in \cP_{n,w}}\norm{\Delta_G}_1^2 \le \kappa_p^{-w}(r^{4(p-1)/p} - 1)$ across $p \in \{1.1, 1.3, 1.6, 2.0\}$; a full multi-step adaptive persistent-memory protocol simulation (with rank-1 initial state $A_0$, bias $\theta = 1$, and exact midpoint identity verification); and log-space checks of the explicit upper bound~\eqref{eq:alpha-star-ub} on $\alpha_*$ up to $n = 2^{16}$.

\item \textbf{Krawtchouk domination, SPEC-BALL, and explicit estimation constants (Lemma~\ref{lem:krawtchouk}, Theorem~\ref{thm:spec-ball}, Corollary~\ref{cor:linear-memory}).}
Exact integer verification of~\eqref{eq:krawtchouk-dom} across $1 \le w \le 5$, $n \in \{2w^2, 2w^2 + 5, 100w^2\}$ with $n \le 200$, and all $0 \le j \le n$ (maximum ratio $0.9800 \le 1$); numerical verification of the $2.78$ universal constant and the $\zeta < 10$ cutoff at $2k/n \le h_2(1/(4w^2))$ for $w \in \{1, 2, 5, 10, 16, 50, 100, 1000\}$; and exact verification of the estimation denominator $36(\frac{7}{12}\cdot 10 + 1) = 246$.

\item \textbf{Barriers and sharpness (Propositions~\ref{prop:gram-tight} and~\ref{prop:ball}).}
Exact matrix-exponential evaluation of $\Phi_\varphi$ for $(n, w, K) \in \{(1,1,4), (2,1,2), (2,1,4), (3,1,4), (3,2,6)\}$ at $\varphi \in \{0.05, 0.01\}$—including the non-commuting triple $\{X, Y, Z\}$ at $(1, 1, 4)$, confirming the exact closed form for $\sigma$ and $d_P$, exact evenness $F^*(Y_a)(\varphi) = F^*(Y_a)(-\varphi)$, $\Tr(d_{G_a} Y_a) = 2cs$, $\norm{Y_a}_\sigma^2 - \norm{F^*(Y_a)}^2 \to 4\varphi^2$, and $B_{\mathrm{step}}(\Phi_\varphi) \to (K-1)/M$; and exact combinatorial evaluation of both the radial Hamming-ball vector and the truncated product state $\tilde\rho$ on $B_r$, confirming~\eqref{eq:ball-linear} and~\eqref{eq:ball-exp} (actual ratios $> 0.98$ on tested parameters).
\end{enumerate}

\noindent All three figures in the \texttt{figures/} directory are generated reproducibly from source:
\begin{itemize}[leftmargin=1.6em,nosep]
\item Fig.~\ref{fig:models}: \texttt{fig1\_models\_protocol.tex} (standalone TikZ);
\item Fig.~\ref{fig:overview}: \texttt{make\_overview\_figure.py} (schematic complexity regimes);
\item Fig.~\ref{fig:tradeoff}: \texttt{make\_tradeoff\_figure.py} (explicit non-asymptotic bounds).
\end{itemize}

\end{document}